\documentclass[acmsmall,11pt,screen,nonacm,natbib=false]{acmart}
\setcopyright{none}
\usepackage{amsmath,mathtools,array,booktabs}
\usepackage{microtype}
\microtypesetup{protrusion=false}
\usepackage{xurl,bookmark}
\hypersetup{pdftitle={Quantum Memory Fano: Many-Observable Lower Bounds for Quantum Property Estimation with Persistent Memory}}
\makeatletter
\patchcmd{\@mkabstract}
 {\phantomsection\addcontentsline{toc}{section}{\abstractname}}
 {}{}{\errmessage{Could not suppress the title-page contents entry}}
\renewcommand{\l@section}{\@tocline{1}{1pt}{1pc}{2pc}{\normalsize\sffamily\bfseries}}
\renewcommand{\l@subsection}{\@tocline{2}{0pt}{1pc}{3pc}{\normalsize}}
\renewcommand{\l@paragraph}[2]{}
\makeatother
\newtheorem{theorem}{Theorem}[section]
\newtheorem{lemma}[theorem]{Lemma}
\newtheorem{proposition}[theorem]{Proposition}
\newtheorem{corollary}[theorem]{Corollary}
\theoremstyle{definition}

\DeclareMathOperator{\Tr}{Tr}
\DeclareMathOperator{\rank}{rank}
\DeclareMathOperator{\supp}{supp}
\DeclareMathOperator{\Var}{Var}

\newcommand{\E}{\mathbb{E}}

\newcommand{\ket}[1]{\lvert#1\rangle}
\newcommand{\bra}[1]{\langle#1\rvert}

\newcommand{\Rea}{\operatorname{Re}}
\title[Quantum Memory Fano]{Quantum Memory Fano: Many-Observable Lower Bounds for Quantum Property Estimation with Persistent Memory}
\author{Ye Tao}
\email{y.tao@cqu.edu.au}
\affiliation{%
  \institution{Central Queensland University}
  \country{Australia}}
\author{Hong Shen}
\email{h.shen@cqu.edu.au}
\affiliation{%
  \institution{Central Queensland University}
  \country{Australia}}

\date{}
\begin{abstract}
Quantum memories are being built for networks, repeaters and sensors, yet it is not well understood when a small memory actually helps an experimenter learn about a quantum system. We answer this question for quantum property estimation, where $M$ expectation values $\Tr(\rho G_j)$ of an unknown state $\rho$ must all be estimated to additive error $\epsilon$ from independent copies, by a receiver that keeps a $K$-dimensional quantum register coherent throughout an adaptive experiment. Earlier single-event bounds for this model matched memoryless protocols only up to polylogarithmic factors and missed the $\ln M$ cost of estimating many observables at once. We recover this factor with a many-label Fano argument for persistent memory, which we call \emph{Quantum Memory Fano}. Its core is a forward-tangent inequality that passes the actual and the reference memory through the same signal channel, so that data processing removes the nonlinear entropy term and each copy is still charged at the rank-$K$ profile of the observables. For weight-$w$ Pauli observables with $w\le C\ln n$ and memory $K\le c_0n^c$, the copy complexity is $\Theta(3^w\ln M/\epsilon^2)$ once $n$ is large enough. For bipartite quadratic Majorana correlations with $K\le c_0\sqrt n$, it is $\Theta(n^2\ln n/\epsilon^2)$; this proof uses a new spectral bound on the four-particle reduced density matrix of every fermionic state. Both rates are achieved by known memoryless protocols, classical shadows and commuting matching schedules, so a small coherent register saves at most a constant factor on these tasks. Because the bounds limit any observer whose quantum storage is small, they also bear on quantum communication protocols whose security rests on an eavesdropper's limited quantum memory.
\end{abstract}

\begin{document}
\raggedbottom
\hypersetup{pageanchor=false}
\maketitle
\thispagestyle{empty}
\clearpage
\hypersetup{pageanchor=true}
\pagenumbering{roman}
\setcounter{tocdepth}{2}
\pdfbookmark[1]{Contents}{contents}
\begingroup
\hypersetup{linkcolor=black}
\renewcommand{\addcontentsline}[3]{}
\tableofcontents
\endgroup
\clearpage
\pagenumbering{arabic}
\section{Introduction}
\label{sec:intro}
Quantum memory is a central resource of quantum technology. It stores and synchronizes entanglement in quantum repeaters~\cite{briegel1998} and quantum networks~\cite{kimble2008,weh2018}, and it is the working space of any coherent quantum processor. Memories that stay coherent for a long time are expensive to build, so it matters which tasks actually profit from them. Learning about an unknown quantum state is a natural test case. It underlies the benchmarking and certification of quantum devices~\cite{eisert2020}, the readout of quantum simulations, and the parameter-estimation step of quantum key distribution~\cite{tlgr2012}. It is also the task an eavesdropper faces. This paper asks how much a small but long-lived quantum memory is worth for learning.

We study this question for quantum property estimation, where the goal is to predict many physical properties of an unknown quantum state $\rho$~\cite{aaronson2018,hkp2020,elben2023}. The experimenter rarely needs the full density matrix~\cite{haah2017,odonnellwright2016}. Instead, the goal is a list of $M$ expectation values $\Tr(\rho G_j)$, such as local Pauli strings or the fermionic correlation functions of quantum chemistry~\cite{mcardle2020}, each to additive error $\epsilon$. Copies of $\rho$ arrive one at a time, and the cost of the experiment is its copy complexity: the number of copies needed to estimate all $M$ values simultaneously with high probability.

Two regimes are well understood. In the memoryless regime each copy is measured as it arrives and only a classical record is kept. Random local Pauli measurements (classical shadows) estimate all weight-$w$ Pauli strings with $O(3^w\epsilon^{-2}\ln M)$ copies~\cite{hkp2020}, and commuting matching schedules estimate all bipartite products of quadratic Majorana operators on two $n$-mode systems with $O(n^2\epsilon^{-2}\ln n)$ copies~\cite{bonet2020,zhao2021}. In the opposite regime the experimenter stores several full copies of $\rho$ and measures them jointly. Two stored copies already reduce the cost of predicting all $4^n$ Pauli expectations from $\Omega(2^n/\epsilon^2)$ to $O(n/\epsilon^4)$~\cite{cchl2021,huang2021bounds,huang2022experiments}.

Between these regimes sits the case that near-term hardware is most likely to offer: a small quantum register, say $O(\log n)$ qubits, that cannot hold a copy of $\rho$ but can stay coherent for the whole experiment. Each fresh copy interacts with this register through an arbitrary joint instrument, and each instrument may depend on all earlier outcomes. In earlier work~\cite{structural} we gave a structural lower bound for this setting. It charges each copy a rank-constrained budget computed directly from the observable matrices, and for logarithmic-weight Paulis and Majorana cross correlations at memory $K=\lfloor\sqrt n\rfloor$ it matches the memoryless protocols above up to polylogarithmic factors.

This paper closes the remaining gap for these two families. The missing factor is the $\ln M$ cost of estimating many observables at once. That bound is a single-event bound: it lower-bounds the copies needed to tell the maximally mixed state from one hidden perturbation. Such a bound is blind to the number of possible perturbations. Recovering $\ln M$ requires a Fano-type argument, which tracks an unbounded logarithmic potential such as relative entropy. With persistent memory, two difficulties arise.
\begin{enumerate}
\item \textbf{Bounded potentials cannot see $\ln M$.} The earlier proof pulls a terminal test backward through the adjoint channels with a bounded operator resolvent. This cancels the unknown alternative memory states, but every bounded resolvent has terminal score $O(1)$ (Appendix~\ref{app:subsec-resolvent}). A test that accepts the true label with probability $1-\delta$ and a wrong label with probability about $1/M$ produces $\ln M$ only through a logarithm.
\item \textbf{One-sided expansions enlarge the receiving space.} The natural way to bound one step of relative entropy expands the instrument around the flat source. When the entering memory $B$ differs from the reference memory $A$, such an expansion merges the input and output memories into one receiving subspace of rank $K^2$. For weight-$w$ Paulis at $K^2=\Theta(n)$, this subspace can hold the computational vacuum and all its single-qubit flips. The per-copy charge then grows from $O(3^{-w})$ to $\Omega(w3^{-w})$, and the $\ln n$ factor we want is lost (Section~\ref{subsec:obstructions-overview}).
\end{enumerate}

Our main tool, which we call \emph{Quantum Memory Fano}, avoids both problems. It is a forward relative-entropy method that keeps the logarithmic terminal score of Fano's inequality and still charges each copy at the same rank-$K$ profile $\zeta(K)$ of the observables. The key step (Lemma~\ref{lem:forward-tangent}) is to push the actual memory $B$ and the reference memory $A$ through the same signal channel $N_t=N_0+tT$. Data processing on $N_t$ then cancels the nonlinear entropy term, and concavity of the matrix logarithm gives
\begin{equation}
 D(N_tB\,\|\,N_0A)-D(B\,\|\,A)\le tF(B)+t^2U(B),
 \label{eq:intro-forward-tangent}
\end{equation}
where $F$ and $U$ are linear in $B$. The logarithmic divided difference in $U$ cancels small output eigenvalues, which brings the charge back to the rank-$K$ profile.

Our contributions are as follows.
\begin{itemize}
\item \textbf{A forward-tangent budget for persistent memory.} Inequality~\eqref{eq:intro-forward-tangent} holds for arbitrary unequal and noncommuting memories. On a hypothesis that has stopped receiving signal, the linear term cancels exactly and the same signed quadratic charge $t^2U(B)$ remains. Combined with a directed-comparison form of Fano's inequality (Proposition~\ref{prop:forward-edge-master}), this gives a many-label lower-bound method for adaptive protocols with persistent memory.
\item \textbf{Growing-weight Pauli observables.} For all weight-$w$ Pauli strings with $1\le w\le C\ln n$ and any memory $K\le c_0n^c$, the copy complexity is $\Theta(3^w\ln M/\epsilon^2)$ for all $n$ beyond a threshold $n_0(c,c_0,C)$ (Theorem~\ref{thm:sharp-persistent-pauli} and Corollary~\ref{cor:forward-other-weights}). The upper bound is the classical-shadow protocol~\cite{hkp2020}. The lower bound uses an address-sign packing in which fresh random parities hide the data Pauli from the memory.
\item \textbf{Majorana cross correlations and a universal 4-RDM bound.} For all bipartite quadratic Majorana correlations and memory $K\le c_0\sqrt n$, the copy complexity is $\Theta(n^2\ln n/\epsilon^2)$, with the explicit lower bound $n^2\ln n/(395995392\,\epsilon^2)$ at $K\le\sqrt n$ (Theorem~\ref{thm:full-cross-memory}). The upper bound is the commuting matching schedule~\cite{bonet2020,zhao2021}. The proof uses a bound that holds for every fermionic state on $N$ modes: the $k$ largest eigenvalues of the four-particle reduced density matrix sum to at most $6N^2+\frac{315}{4}Nk$ (Theorem~\ref{thm:universal-quartic-rank}).
\end{itemize}
The message is that \emph{on these two families, a persistent coherent register of $O(\log n)$ qubits cannot reduce the copy complexity of memoryless measurements by more than a constant factor once $n$ is large.}

This message matters beyond learning theory, in two ways.
\begin{itemize}
\item \emph{Resource planning.} For these families, simple single-qubit measurements are already optimal unless the register is far larger than $O(\log n)$ qubits. An experiment gains more from additional copies than from a small coherent register, and a large advantage needs memory that can hold a substantial part of a copy (Proposition~\ref{prop:sign-two-copy-obstruction}).
\item \emph{Security.} The bounds limit what any observer with small quantum storage can learn about many hidden parameters from an adaptive stream of quantum signals, even with unlimited classical memory. Guarantees of this kind are the basis of cryptography in the bounded- and noisy-quantum-storage models~\cite{dfss2008,wst2008,kww2012} and of quantum data locking~\cite{divincenzo2004,lupolloyd2014}, where the eavesdropper is assumed unable to keep all signals coherent.
\end{itemize}
Section~\ref{sec:discussion} develops these connections.

Section~\ref{subsec:scope} states what these results do and do not cover. The Pauli constant is tiny and the threshold $n_0$ is not explicit, and the explicit Majorana constant is large. At practical sizes the explicit single-event bounds of Ref.~\cite{structural} are the numbers to use; the present results fix the order of growth. Together they give the full picture for these two families.

The rest of the paper is organized as follows. Section~\ref{sec:results} defines the model and states the main results and their scope. Section~\ref{sec:overview} explains the proof ideas, including why four natural approaches fail. Section~\ref{sec:related} discusses related work. Sections~\ref{sec:forward-tangent-fano} and~\ref{sec:universal-pair-overlap} give the proofs for Pauli and Majorana observables. Section~\ref{sec:discussion} discusses open problems. Appendix~\ref{app:address-sign} proves the transport and stopping lemmas, Appendix~\ref{app:grouped-pauli} gives the Pauli moment bound and the grouped multi-copy estimate, and Appendix~\ref{app:obstructions} proves the obstructions used in Section~\ref{sec:overview}.

\section{Main results}
\label{sec:results}
Our goal is to determine how many copies an adaptive receiver with a persistent quantum register needs to estimate many observables at once. In this section we fix the model, set up the information accounting that both of our proofs use, and state the results for Pauli and Majorana observables. We close the section with a precise statement of the scope of the results, including the size of the constants. Throughout, $\log$ is the natural logarithm, $S(\rho)=-\Tr(\rho\log\rho)$ is the von Neumann entropy, and $D(\rho\|\sigma)=\Tr[\rho(\log\rho-\log\sigma)]$ is the quantum relative entropy~\cite{watrous}.

\subsection{The adaptive persistent-memory model}
\label{subsec:model}
\begin{figure*}[t]
\centering
\includegraphics[width=\textwidth]{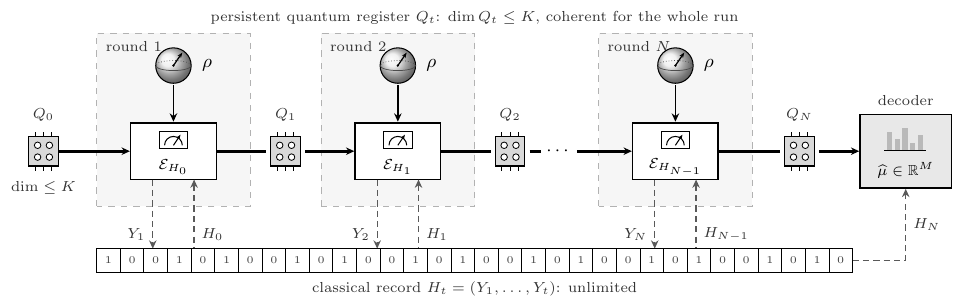}
\caption{The persistent-memory model. In each round (dashed box) a fresh copy of $\rho$ meets the retained register in an arbitrary joint instrument $\mathcal E_{H_{t-1}}$ chosen from the classical record. Thick lines carry the quantum register $Q_t$, which may stay coherent for the whole run and is limited only by $\dim Q_t\le K$. Dashed lines carry classical data: each outcome $Y_t$ is appended to the record, which is unlimited and steers every later round. The final decoder may measure the register.}
\label{fig:model}
\end{figure*}

Let $\rho$ be an unknown state of dimension $D$, and let $G_1,\ldots,G_M$ be traceless Hermitian reflections ($G_j^2=I_D$). The receiver must output estimates $\widehat\mu_j$ such that, for every density matrix $\rho$,
\begin{equation}
 \Pr_\rho\Bigl\{\max_{1\le j\le M}\bigl|\widehat\mu_j-\Tr(\rho G_j)\bigr|\le\epsilon\Bigr\}\ge\frac23,
 \qquad 0<\epsilon\le\frac16.
 \label{eq:estimation-goal}
\end{equation}
The receiver may use the most general sequential protocol in which at most $K$ quantum dimensions survive between copies (Fig.~\ref{fig:model}).
\begin{enumerate}
\item \textbf{Initialization.} Before the first copy arrives, the receiver prepares a register $Q_0$ of dimension at most $K$ in a state that does not depend on $\rho$. The classical record $H_0$ is empty.
\item \textbf{Adaptive joint access.} In round $t\in\{1,\ldots,N\}$, the receiver holds the record $H_{t-1}=(Y_1,\ldots,Y_{t-1})=h$ and the register $Q_{t-1}$. One fresh copy of $\rho$ arrives on the source system $S$. The receiver applies a quantum instrument $\mathcal E_h:\mathcal L(Q_{t-1}\otimes S)\to\mathcal L(Y_t\otimes Q_t)$ chosen from $h$, producing an outcome $Y_t$ and a new register $Q_t$ of dimension at most $K$.
\item \textbf{No other limits.} The number of outcomes, the number of Kraus operators, the classical computation and the coherence time of the register are all unbounded. Every quantum degree of freedom carried from one round to the next counts toward $K$. On $n$ qubits, $K\le c_0n^c$ means $O(\log n)$ memory qubits, and $K=\lfloor\sqrt n\rfloor$ means about $\frac12\log_2n$ memory qubits.
\item \textbf{Decoding.} After $N$ copies, or at a stopping time bounded by $N$, the receiver measures $Q_N$ using $H_N$ and outputs $\widehat\mu\in\mathbb R^M$.
\end{enumerate}
We write $N^*$ for the least worst-case number of copies for which some protocol achieves~\eqref{eq:estimation-goal}.

\subsection{Information balance and the directed-comparison budget}
\label{subsec:balance}
Lower bounds start from a hidden label. Draw $J\in\{1,\ldots,M_{\rm pack}\}$ from a prior $p$ and feed the source $\rho_J$ in every round. At a record $H_t=h$, let $q_j=\Pr(J=j\mid H_t=h)$ be the posterior and let $\sigma_j$ be the conditional state of the register $Q_t$ given $J=j$. Because the next copy is independent of the past given $J$, the instrument acts on $\sigma_j\otimes\rho_j$ and produces the classical-quantum output $\omega_j=\mathcal E_h(\sigma_j\otimes\rho_j)$ on $Y_{t+1}Q_{t+1}$.

How much does round $t+1$ reveal? The classical increment $I(J;Y_{t+1}\mid H_t)$ alone can be misleading: the instrument may read out information that earlier copies stored in the register. Such a release must be charged against the drop in the information held privately by the register,
\[
 L_t:=I(J;Q_t\mid H_t)=\E_{H_t}\bigl[\chi(q_{H_t};\sigma_{H_t})\bigr],
\]
where $\chi(q;\sigma)=\sum_jq_jD(\sigma_j\|\bar\sigma)$ and $\bar\sigma=\sum_jq_j\sigma_j$.

\begin{theorem}[Information balance with quantum memory]
\label{thm:balance}
Consider any protocol with label-independent initialization, so that $L_0=0$. At record $h$, define the one-step gain and its worst case,
\[
 g(q,\sigma,\mathcal E_h):=\chi(q;\omega)-\chi(q;\sigma),\qquad
 \Gamma_K(q):=\sup_{\sigma,\mathcal E}g(q,\sigma,\mathcal E),
\]
where the supremum runs over ensembles on a $K$-dimensional register and instruments with output register of dimension at most $K$. Then for every round $t$,
\begin{align}
 I(J;H_NQ_N)&=\sum_{t=0}^{N-1}\E_{H_t}\bigl[g(q_{H_t},\sigma_{H_t},\mathcal E_{H_t})\bigr],
 \label{eq:exact-balance}\\
 0\le L_t&\le\log K,
 \label{eq:memory-cap}\\
 I(J;Y_{t+1}\mid H_t)&\le\E_{H_t}\bigl[\Gamma_K(q_{H_t})\bigr]+L_t-L_{t+1}.
 \label{eq:classical-increment}
\end{align}
If a decoder of $(H_N,Q_N)$ identifies a uniform label $J\in[M_{\rm pack}]$ with error probability at most $\delta$, then
\begin{equation}
 (1-\delta)\log M_{\rm pack}-h_2(\delta)\le\sum_{t=0}^{N-1}\E_{H_t}\bigl[\Gamma_K(q_{H_t})\bigr],
 \label{eq:master}
\end{equation}
where $h_2$ is the binary entropy in nats.
\end{theorem}

By~\eqref{eq:classical-increment}, information that the register releases into the classical record lowers $L_{t+1}$ by the same amount, so it is never counted twice. The envelope $\Gamma_K(q)$ is still awkward to bound because the barycenter $\bar\sigma$ moves with the posterior. Both of our proofs therefore use a more flexible form of the same accounting. It compares pairs of output states along a weighted set of directed edges, using the identity $\sum_jp_jD(\sigma_{j,t}\|\tau_t)=I(J;H_tQ_t)+D(\sum_jp_j\sigma_{j,t}\|\tau_t)$ for any reference $\tau_t$.

\begin{proposition}[Directed-comparison budget]
\label{prop:forward-edge-master}
Draw a directed edge $e$ with probability $\pi_e$, and let $P_{e,t}$ and $Q_{e,t}$ be the two classical-quantum states of record and register after $t$ copies. At record $h$, write $B_{e,h}$ and $A_{e,h}$ for the two normalized register states and $\mathcal N_{e,h}$, $\mathcal M_{e,h}$ for the two one-round channels to the next record and register. Assume all divergences are finite and set $\mathcal D_t=\sum_e\pi_eD(P_{e,t}\|Q_{e,t})$. If tests $E_e$ accept with mean probability at least $s_0$ under $P_{e,N}$ and at most $e^{-h_0}$ under $Q_{e,N}$, then
\begin{equation}
 s_0h_0-\log2\le\mathcal D_N
 =\mathcal D_0+\sum_{t=0}^{N-1}\sum_{e,h}\pi_eP_{e,t}(h)
 \Bigl[D\bigl(\mathcal N_{e,h}(B_{e,h})\,\big\|\,\mathcal M_{e,h}(A_{e,h})\bigr)-D(B_{e,h}\|A_{e,h})\Bigr].
 \label{eq:directed-budget}
\end{equation}
\end{proposition}

Proposition~\ref{prop:forward-edge-master} splits a lower bound into two tasks: choose edges with a large terminal separation $h_0$, and bound the bracket, which is the one-copy drift at the actual register states. Two quantities of the observable family control this drift. The first is the positive profile introduced in Ref.~\cite{structural}; the second is the profile that one-sided expansions produce:
\begin{align}
 \zeta_p(K)&:=\sup_{\substack{V\succeq0,\ \Tr(V^2)=1\\ \rank V\le\min(K,D)}}\sum_jp_j\Tr(VG_jVG_j),
 \label{eq:def-zeta}\\
 \mathcal R_p(k)&:=\sup_{\substack{\|v\|=1,\ \Pi v=v\\ \Pi=\Pi^*=\Pi^2,\ \rank\Pi\le k}}\sum_jp_j\|\Pi G_jv\|^2.
 \label{eq:def-receiving}
\end{align}
At $K=1$ both equal the memoryless uncertainty functional $\sup_{\|v\|=1}\sum_jp_j\langle v,G_jv\rangle^2$. For larger memory they differ. The profile $\zeta_p(K)$ tests a symmetric compression of rank $K$, while $\mathcal R_p(K^2)$ tests a one-sided projection of rank $K^2$. On weight-$w$ Pauli strings with $K^2=\Theta(n)$, the second exceeds the first by a factor of order $w$ (Section~\ref{subsec:obstructions-overview}).

\subsection{Pauli observables of growing weight}
\label{subsec:pauli-results}
Let $\mathcal P_{n,w}$ be the $M=3^w\binom nw$ Pauli strings of weight $w$ on $n$ qubits. To stop an adaptive receiver from aligning its register with a fixed perturbation, the lower bound uses an \emph{address-sign packing} (Section~\ref{subsec:address-sign-overview}). The qubits are split into $b$ address pools of $d=\lfloor n/(2b)\rfloor$ qubits each and a data register of $m=\lfloor n^{3/4}\rfloor$ qubits. A hypothesis picks one address qubit per pool, a data Pauli $P_j$ of weight $v=w-b$, and a sign. There are $A_0=d^b$ addresses and $L=3^v\binom mv$ data words, and the packing entropy is $H=\log(2A_0L)=\Theta(\log M)$. The finite bound below charges the quadratic drift at the rank-$K$ profile $\zeta_{\rm data}(K)$ of the data Paulis.

\begin{theorem}[Finite stopped Fano bound]
\label{thm:forward-tangent-fano}
On the address-sign packing with signal strength $\theta=3\epsilon\in(0,1/2]$, stop an individual label when its classical likelihood ratio against the flat protocol reaches $D_*>1$, and stop all labels when an address-mixture likelihood reaches $2$ (Lemma~\ref{lem:sign-address-cap}). Let $0<\gamma<1$ and $\lambda=\gamma/K$. In a separate flat comparison experiment, replace the register by $I_K/K$ with probability $\gamma$ at the start and after every copy, keeping the classical record. Let $D_N$ be the mean relative entropy of the stopped outputs, register included, to this comparison output. For an even integer $p\ge2$ put
\[
 \Delta_1=CK(2\cdot4^m+1)^{1/p}N\theta(p/d)^{b/2},\qquad
 u=CN\theta^2KD_*/L,\qquad
 e=D_*^{-1}+(N+1)\gamma,
\]
where $C>0$ is an absolute constant. If $e<1$, then
\begin{align}
 D_N&\le(N+1)\bigl[-\log(1-\gamma)\bigr]+N\theta\,\frac{2KD_*}{\sqrt{\lambda L}}
 +N\theta^2\bigl\{\zeta_{\rm data}(K)+4(N+1)\gamma+2K^3\Delta_1\bigr\},
 \label{eq:finite-fano-drift}\\
 \Pr_{\rm true}(\text{decode})&\le(D_N+\log2)\Bigl\{\frac1H+\frac1{\log(1/e)}\Bigr\}
 +\frac{A_0u}{2\log2-1}+\sqrt{u/2}.
 \label{eq:finite-fano-decode}
\end{align}
\end{theorem}

Theorem~\ref{thm:forward-tangent-fano} handles inverse precision up to a polynomial in $n$. A grouped multi-copy estimate (Theorem~\ref{thm:sign-grouped-drift}) handles smaller $\epsilon$. Together they give the rate.

\begin{theorem}[Pauli estimation with polynomial persistent memory]
\label{thm:sharp-persistent-pauli}
Fix $c\ge0$ and $c_0\ge1$. There are $n_0$ and $c_1>0$, depending only on $(c,c_0)$, such that the following holds for every $n\ge n_0$. Let $w=\lceil\log_2n\rceil$, $M=3^w\binom nw$, $K\le c_0n^c$ and $0<\epsilon\le1/6$. Then
\begin{equation}
 c_1\,\frac{3^w\log M}{\epsilon^2}\ \le\ N^*\ \le\ \Bigl\lceil\frac{13}{6}\,3^w\epsilon^{-2}\log(6M)\Bigr\rceil.
 \label{eq:sharp-pauli-rate}
\end{equation}
The lower bound holds against every protocol of Section~\ref{subsec:model}. The upper bound is the memoryless classical-shadow protocol of Huang, Kueng and Preskill~\cite{hkp2020}, with the constant computed in~\cite{structural}.
\end{theorem}

The same rate holds throughout the logarithmic-weight range. At full weight it fails, even without memory.

\begin{corollary}[Other logarithmic weights, and failure at $w=n$]
\label{cor:forward-other-weights}
For each fixed $C>0$, the conclusion of Theorem~\ref{thm:sharp-persistent-pauli} holds uniformly over $1\le w\le C\log n$, with $n_0$ and $c_1$ depending on $(c,c_0,C)$. No such bound holds up to $w=n$: random $n$-qubit Clifford measurements (classical shadows in the Clifford ensemble~\cite{hkp2020}) estimate all $3^n$ weight-$n$ Pauli means with $O(2^n\log M/\epsilon^2)$ copies and $K=1$.
\end{corollary}

\subsection{Majorana cross correlations and fermionic reduced density matrices}
\label{subsec:majorana-results}
Consider two $n$-mode fermionic systems with Majorana operators $a_1,\ldots,a_{2n}$ and $b_1,\ldots,b_{2n}$, satisfying $\{a_i,a_j\}=\{b_i,b_j\}=2\delta_{ij}I$. We estimate all $M=[n(2n-1)]^2$ products of local quadratic Majorana operators,
\begin{equation}
 C_{ab,cd}=(ia_aa_b)\otimes(ib_cb_d),\qquad 1\le a<b\le2n,\quad1\le c<d\le2n.
 \label{eq:cross-family-def}
\end{equation}
These are quartic reflections on $2n$ modes, $D=2^{2n}$. The state may be entangled across the two systems, and the register may store superpositions that span both.

The lower bound runs Proposition~\ref{prop:forward-edge-master} on a mode-deletion graph. There the drift is controlled by the receiving profile $\mathcal R_{{\rm cross},r}(K^2)$ on $N_f=2r$ free modes, which in turn reduces to the sum $s_k(\Gamma_4(\rho))$ of the $k$ largest eigenvalues of the four-particle reduced density matrix (4-RDM). For sorted $q$-tuples $I,J$ of modes, with $a_I$ the product of annihilators,
\[
 \Gamma_q(\rho)_{I,J}=\Tr(\rho\,a_J^*a_I).
\]
We prove two spectral bounds on fermionic RDMs that hold for every state on $N$ modes. For a subspace $H$ of pair vectors in $\Lambda^2\mathbb C^N$ with orthonormal basis $\{u_a\}$ and skew coefficient matrices $\{U_a\}$, define its one-particle overlap
\[
 \eta(H):=\Bigl\|\sum_aU_aU_a^*\Bigr\|_{\rm op}.
\]

\begin{theorem}[High-pair overlap]
\label{thm:universal-pair-overlap}
Let $\rho$ be any state on $N$ fermionic modes, possibly with particle-number coherence. Let $H$ be the spectral subspace of $\Gamma_2(\rho)$ for eigenvalues larger than $t$. For every $t>\sqrt2$,
\begin{equation}
 \eta(H)\le\frac{t+4}{t^2-2}.
 \label{eq:universal-pair-overlap}
\end{equation}
At $t=8$ this gives $\eta(H)\le6/31<1/4$.
\end{theorem}

Below $1/2$, the overlap $\eta(H)$ makes the wedge map from $H$ into four-particle space well conditioned. This gives a bound on $\Gamma_4$ that is linear in the rank.

\begin{theorem}[Quartic RDM rank bound]
\label{thm:universal-quartic-rank}
For every $\ell$-particle state $\rho$ on $N\ge4$ modes and every integer $k\ge1$,
\begin{align}
 s_k\bigl(\Gamma_4(\rho)\bigr)&\le6N^2+\frac{315}{4}Nk,
 \label{eq:universal-quartic-rank}\\
 \Tr\Bigl(\Gamma_4(\rho)-\frac{315}{4}NI\Bigr)_+&\le6N^2.
 \label{eq:universal-quartic-excess}
\end{align}
In particular $s_N(\Gamma_4(\rho))\le\frac{339}{4}N^2$.
\end{theorem}

\begin{theorem}[Majorana cross correlations with persistent memory]
\label{thm:full-cross-memory}
Let $n\ge8$, $0<\epsilon\le1/6$ and $K\le\sqrt n$. Every protocol of Section~\ref{subsec:model} that estimates all $M=[n(2n-1)]^2$ means of~\eqref{eq:cross-family-def} to error $\epsilon$ with probability at least $2/3$ on every state uses
\begin{equation}
 N^*\ge\frac{n^2\log n}{395995392\,\epsilon^2}
 \label{eq:full-cross-memory}
\end{equation}
copies. For $K\le c_0\sqrt n$ with $c_0\ge1$, the same holds with the constant $395995392$ replaced by $4672512\bigl(6+\frac{315}{4}c_0^2\bigr)$. The memoryless product-matching schedule~\cite{bonet2020,zhao2021} uses at most
\begin{equation}
 (2n-1)^2\bigl\lceil2\epsilon^{-2}\log(6M)\bigr\rceil=O\Bigl(\frac{n^2\log n}{\epsilon^2}\Bigr)
\end{equation}
copies on every state, so $N^*=\Theta_{c_0}(n^2\log n/\epsilon^2)$.
\end{theorem}

\subsection{Scope of the results}
\label{subsec:scope}
\begin{figure*}[t]
\centering
\includegraphics[width=\textwidth]{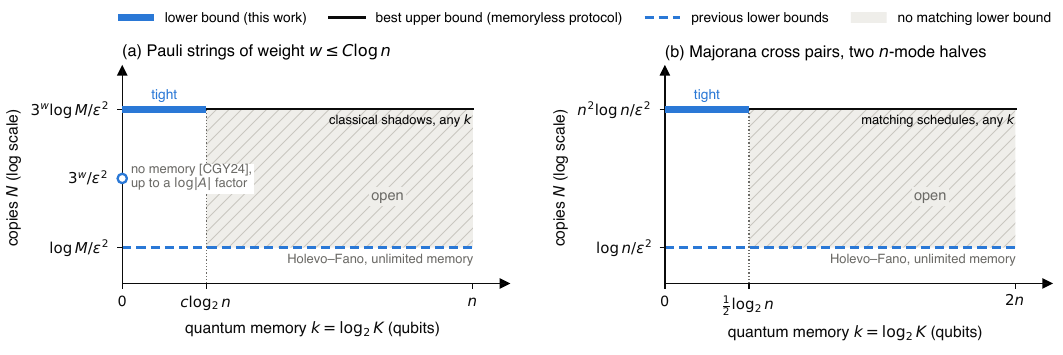}
\caption{Copy complexity versus persistent quantum memory, at fixed accuracy $\epsilon$. The diagram is schematic: vertical positions are ordered but not to scale. The black line is the best upper bound, achieved by a memoryless protocol and therefore valid for every memory size: classical shadows~\cite{hkp2020} in (a) and commuting matching schedules~\cite{bonet2020,zhao2021} in (b). Dashed lines are earlier lower bounds: the Holevo--Fano bound $\Omega(\log M/\epsilon^2)$, which holds even with unlimited quantum memory, and in (a) the memoryless characterization of Ref.~\cite{cgy2024}, which is $\Omega(3^w/\epsilon^2)$ for these Paulis and is tight up to a $\log|A|$ factor. The thick blue segment is the lower bound of this work, which meets the upper bound for every memory $K\le c_0n^c$ in (a) (Theorem~\ref{thm:sharp-persistent-pauli} and Corollary~\ref{cor:forward-other-weights}) and $K\le c_0\sqrt n$ in (b) (Theorem~\ref{thm:full-cross-memory}). For larger memory no matching lower bound is known (hatched).}
\label{fig:bounds}
\end{figure*}

Table~\ref{tab:main-results} collects the rates, and Fig.~\ref{fig:bounds} places them against earlier bounds as a function of memory. We now state their limits and their dependence on other work.

\begin{table*}[t]
\caption{Copy complexities with persistent memory of dimension $K$, for $0<\epsilon\le1/6$ and success probability $2/3$ on every state. The receiver gets one fresh copy per round, applies adaptive joint instruments to the copy and the register, and keeps unlimited classical records. Rates hold up to constant factors. For Majorana cross pairs $M=[n(2n-1)]^2$. In both rows the upper bound is a known memoryless protocol.}
\label{tab:main-results}
\renewcommand{\arraystretch}{1.4}
\begin{tabular*}{\textwidth}{@{\extracolsep{\fill}}lllll@{}}
\toprule
Observables & Memory & Copies $N^*$ & Lower bound & Upper bound\\
\midrule
Paulis, $w\le C\log n$ & $K\le c_0n^c$ &
$\Theta\bigl(3^w\log M/\epsilon^2\bigr)$ &
Thm.~\ref{thm:sharp-persistent-pauli}, $n\ge n_0$ & shadows~\cite{hkp2020}\\
Majorana cross pairs & $K\le c_0\sqrt n$ &
$\Theta\bigl(n^2\log n/\epsilon^2\bigr)$ &
Thm.~\ref{thm:full-cross-memory}, $n\ge8$ & matchings~\cite{bonet2020,zhao2021}\\
\bottomrule
\end{tabular*}
\end{table*}

\paragraph*{Constants and thresholds.} Theorem~\ref{thm:sharp-persistent-pauli} is asymptotic. Its proof uses $b=\lceil72c\rceil+66$ address pools, so that the transport error, which decays like $n^{-b/8}$ times a polynomial in $n$, beats every other polynomial. It gives $c_1=10^{-4}\,3^{-b}/12$ and needs at least $n\ge2^{b+1}$, so that the data weight $w-b$ is positive; beyond that, $n_0$ is where several $o(1)$ terms become small, and we do not compute it. Both constants deteriorate exponentially in $c$. At a concrete system size, the explicit single-event bound $N^*\ge3^w/(60\epsilon^2)$ for $n\ge8192$ and $K=\lfloor\sqrt n\rfloor$ of Ref.~\cite{structural} is the one to use. Theorem~\ref{thm:full-cross-memory} is explicit for all $n\ge8$, but its constant is large. It exceeds the explicit single-event bound $n^2/(2500\epsilon^2(1+\log n)^2)$ only when $\log n\,(1+\log n)^2\ge395995392/2500$, that is, for $n\gtrsim1.6\times10^{23}$. So the explicit single-event bounds remain the stronger numbers at every practical size, and the present results determine the order of growth.

\paragraph*{Memory and precision ranges.} The Pauli result covers every polynomial memory. The Majorana result covers $K=O(\sqrt n)$, because the drift is charged at rank $K^2$ and Theorem~\ref{thm:universal-quartic-rank} is linear in the rank only up to $k=O(N)$. Both results cover every $0<\epsilon\le1/6$ with success probability $2/3$.

\paragraph*{What is proved here, and what is used from other work.} The information balance, the directed-comparison budget, the forward-tangent inequality, the address-sign transport and the grouped estimate are proved in this paper, as are the deletion-graph endpoint, the matrix-logarithm drift and the Majorana twirl. The Pauli lower bounds are self-contained: the one estimate taken from our earlier preprint~\cite{structural}, a moment bound on the positive profile, is restated with its proof in Appendix~\ref{app:pauli-moments}. The Majorana results use two estimates from Parekh's preprint~\cite{parekh}: the Gaussian-mixture moment comparison~\cite[Proposition~3.3]{parekh} and a quadratic positive-semidefinite bound~\cite[Eq.~(4.5)]{parekh}. At the time of writing, neither preprint has been refereed. Theorems~\ref{thm:universal-pair-overlap}, \ref{thm:universal-quartic-rank} and~\ref{thm:full-cross-memory} therefore depend on~\cite{parekh}; everything else stands on the proofs given here and on textbook results.

\section{Proof ideas}
\label{sec:overview}
The proofs proceed in two phases. First we need a potential that grows like $\log M$ at the end of the experiment and whose one-copy drift can be bounded at the actual, label-dependent register states. Second we need to evaluate that drift for the two families. In this section we explain the choices behind each phase: what one tries first, why four natural approaches fail on concrete examples, and how the failures point to the forward-tangent inequality for Paulis and to the mixed cubic identity for Majoranas. Complete proofs follow in Sections~\ref{sec:forward-tangent-fano} and~\ref{sec:universal-pair-overlap}.

\subsection{Four natural approaches and why they fail}
\label{subsec:obstructions-overview}
Any estimator with simultaneous error $\epsilon$ must identify a hidden label in a packing of perturbed states, each displaced from the maximally mixed state along one observable $G_\ell$ with amplitude $\theta=3\epsilon$. We need a potential to track across the $N$ adaptive rounds. Four candidates come to mind; each fails for a reason that shapes the final proof (formal statements are in Appendix~\ref{app:obstructions}).

\paragraph*{1. Sums of bounded backward resolvents.}
The single-event bound of Ref.~\cite{structural} pulls a terminal test effect $H$ backward through the adjoint channels with the resolvent $f_\alpha(H)=\alpha H(\alpha I-H)^{-1}$, $\alpha>1$. The alternative register states cancel by duality, and the operator inverse supplies a negative quadratic term. It is tempting to sum this score over the $M$ outcomes of a decoding measurement $\{F_j\}$. But $f_\alpha(F_j)$ has norm $O_\alpha(1)$, so under a uniform prior the terminal score is $O(1)$: the decoder accepts the true label with probability about $1$ and each wrong label with probability about $1/M$, and a bounded function turns this into a constant, not into $\log M$. Rescaling the potential changes the terminal score and the drift by the same factor (Proposition~\ref{prop:resolvent-obstruction}). Extracting $\log M$ from probabilities of size $1/M$ requires an unbounded logarithm.

\paragraph*{2. Per-round classical mutual information.}
Fano's inequality points to mutual information. For fixed memoryless measurements, the outcomes are conditionally independent given the label, so each copy contributes at most $\frac{\theta^2}{2(1-\theta)}\zeta_p(1)$. With adaptivity this per-round bound fails, for two reasons. Even at $K=1$, a receiver that keeps measuring $G_1$ reaches, with positive probability, a record where the posterior on $J=1$ is about $1/2$; the next copy then reveals $\Omega(\theta^2)$ nats instead of $O(\theta^2/M)$ (Proposition~\ref{prop:posterior}). At $K\ge2$, the receiver can also store information in the register and read it out later, even from a flat copy. Theorem~\ref{thm:balance} shows that such a release is paid for by a drop in $L_t$. Moreover, the conditional register states $\sigma_j$ need not commute: storing one copy of $(I+\theta X)/2$ versus $(I+\theta Z)/2$ in a qubit register already gives $[\sigma_1,\sigma_2]=-i\theta^2Y/2$, so they cannot be diagonalized together (Appendix~\ref{app:subsec-posterior}).

\paragraph*{3. Dense hypercubes.}
In classical statistics, Assouad's lemma handles adaptive posterior concentration by perturbing $s$ coordinates at once. Here positivity limits this. For orthogonal reflections, a signed sum of $s$ of them has normalized Hilbert--Schmidt norm $\sqrt s$, hence operator norm at least $\sqrt s$, so positivity at both $\pm$ vertices forces the per-coordinate amplitude below $s^{-1/2}$. Decoding requires amplitude above $\epsilon$, so $s<\epsilon^{-2}=O(1)$. In fact, no general $\Omega(\log M/(\epsilon^2B_K))$ law exists: for $M$ pairwise anticommuting reflections, an adaptive elimination protocol, in the spirit of action elimination for bandits~\cite{evendar} and adaptive sensing of sparse signals~\cite{castro-support}, estimates all means with $O_\epsilon(M)$ copies (Theorem~\ref{thm:screening}). A proof of the $\log M$ factor must use the structure of Pauli strings or Majorana modes.

\paragraph*{4. One-sided Choi expansions and grouped $\chi^2$ bounds.}
Suppose we track ordinary relative entropy on the classical-quantum output. Bounding the one-step drift by a one-sided Choi expansion (Lemma~\ref{lem:choi-likelihood}), or by pulling the matrix logarithm backward through the operator Jensen inequality (Theorem~\ref{thm:compressed-log}), merges the entering and exiting registers into one receiving subspace of rank $K^2$. The drift is then controlled by $\mathcal R_p(K^2)$ of~\eqref{eq:def-receiving}. This is enough for Majorana correlations, but not for Paulis. At $K=\lfloor\sqrt n\rfloor$, a receiving subspace of rank $K^2\approx n$ can contain the vacuum $\ket{0^m}$ and all $m$ single bit flips. Every weight-$v$ Pauli with at most one $X$ or $Y$ maps the vacuum into this subspace, which raises the receiving profile to $\Omega(w3^{-w})$ and loses a factor $w=\Theta(\log n)$. Grouping $q$ copies and using the $\chi^2$ divergence does not help either. In a fixed $Z$ frame on the packing below, the label-averaged $\chi^2$ divergence of $q$ copies is $3^{-v}[(1+\theta^2)^q-1]$, which grows exponentially once $q\theta^2\gg1$, whereas the relative entropy is $3^{-v}q\,d_\theta$ with $d_\theta=\Theta(\theta^2)$, linear in $q$.

\subsection{Pushing both memories through the signal channel}
\label{subsec:forward-tangent-overview}
The four failures tell us what is needed. We must track ordinary forward relative entropy $D(N_tB\|N_0A)$, so that the terminal score is $\log M$ and increments add over rounds. And we must avoid one-sided expansions around $N_0$, so that the quadratic drift is charged at $\zeta(K)=O(3^{-w})$ rather than $\mathcal R(K^2)=\Omega(w3^{-w})$.

The difficulty is that two things differ at once: the channel ($N_t=N_0+tT$ versus $N_0$) and the entering register ($B$ versus $A$). Our key step (Lemma~\ref{lem:forward-tangent}) applies data processing to the signal channel $N_t$ itself, $D(N_tB\|N_tA)\le D(B\|A)$. Subtracting this from $D(N_tB\|N_0A)$ cancels the nonlinear term $\Tr(N_tB\log N_tB)$. For two channels $N_1,N_2$, differences of the form $D(N_1B\|N_2A)-D(B\|A)$ are amortized channel divergences~\cite{amortized,fang-fawzi-geometric}, and the chain rule of Ref.~\cite{fang-chain} bounds them by a regularized channel divergence. Here we need a bound that is linear in $B$ and charges each copy at the rank-$K$ profile. With $S=N_0A$ and $X=TA$,
\begin{equation}
 D(N_tB\|S)-D(B\|A)\le D(N_tB\|S)-D(N_tB\|S+tX)=\Tr\bigl[N_tB\bigl(\log(S+tX)-\log S\bigr)\bigr].
\end{equation}
The matrix logarithm is operator concave, so it lies below its tangent at $S$:
\[
 \log(S+tX)-\log S\preceq t\mathcal L_S(X),\qquad
 \mathcal L_S(X):=\int_0^\infty(S+uI)^{-1}X(S+uI)^{-1}\,du.
\]
Pairing with the positive output $N_tB=N_0B+tTB$ gives
\begin{equation}
 D(N_tB\|S)-D(B\|A)\le t\underbrace{\Tr\bigl[(N_0B)\mathcal L_S(X)\bigr]}_{F(B)}
 +t^2\underbrace{\Tr\bigl[(TB)\mathcal L_S(X)\bigr]}_{U(B)}.
 \label{eq:overview-tangent}
\end{equation}
Three features of~\eqref{eq:overview-tangent} carry the proof.

\paragraph*{1. The same signed charge on stopped paths.}
Both $F(B)$ and $U(B)$ are linear in $B$. At $B=A$, $U(A)=\Tr[X\mathcal L_S(X)]\ge0$ is the Bogoliubov--Kubo--Mori metric. At $B\ne A$, $U(B)$ can be negative, which is paid for by the contraction of $D(B\|A)$. For example, measuring the $Z$-parity of one register qubit and one fresh qubit gives $F(B)=0$ and $U(B)=-0.64$ when $A$ and $B$ have opposite polarizations $\pm0.8$.

Now consider a hypothesis that has been stopped, so that it receives flat copies ($t=0$). The flat output is the equal mixture of the $+t$ and $-t$ outputs, so convexity of $D(\cdot\|S)$ averages the two bounds in~\eqref{eq:overview-tangent}. The terms $\pm tF(B)$ cancel and
\[
 D(N_0B\|S)-D(B\|A)\le t^2U(B).
\]
Active and stopped hypotheses therefore obey the same signed quadratic bound. If we replaced $U(B)$ by $|U(B)|$ or by an operator norm, the two would carry different bounds, and the decoder would have to be told which hypotheses were stopped. That flag depends on the label and would break Fano's inequality.

\paragraph*{2. Divided differences cancel small output eigenvalues.}
Why is $U(A)$ charged at $\zeta(K)$ and not at $\mathcal R(K^2)$? Represent one pure component of $A$ together with one Kraus operator as a matrix $J$ from the $m$-qubit data space to the $K$-dimensional output register, with squared singular values $s_i$. In this basis, $\mathcal L_S$ multiplies the $(i,k)$ entry by the logarithmic divided difference
\[
 l(s_i,s_k)=\frac{\log s_i-\log s_k}{s_i-s_k}\le\frac1{\sqrt{s_is_k}},
\]
because the logarithmic mean dominates the geometric mean. Each entry of $X=TA$ carries a factor $\sqrt{s_is_k}$, which cancels these inverse square roots, however small the eigenvalues are. With $V=\sqrt{J^*J}/\sqrt{\Tr(J^*J)}$, a positive matrix of rank at most $K$, the quadratic sum becomes $\Tr(VP_jVP_j)\le\zeta_{\rm data}(K)$ (Lemma~\ref{lem:forward-tangent-geometry}).

\paragraph*{3. A Pauli character expansion at arbitrary memories.}
The same cancellation works for $U_j$ at a reached register $B\ne A$. Expanding the quadratic trace in the $4^m$ Pauli commutation characters $\omega_g(j)\in\{\pm1\}$, defined by $P_gP_jP_g=\omega_g(j)P_j$, gives
\begin{equation}
 U_j=\sum_{g\in\{I,X,Y,Z\}^m}\omega_g(j)O_g,\qquad\sum_g\|O_g\|_{\rm op}\le2K^3,
\end{equation}
for every instrument and without any lower bound on the spectrum of $S$ (Lemma~\ref{lem:forward-tangent-geometry}).

\subsection{Hiding the data Pauli: fresh address parities and two precision regimes}
\label{subsec:address-sign-overview}
On a label-independent reference register $A$, the mean quadratic drift is at most $\theta^2\zeta_{\rm data}(K)=O(\theta^23^{-w})$. In an adaptive protocol, however, the actual register $B_\ell$ depends on the hidden label $\ell$. We must stop the receiver from steering $B_\ell$ to enlarge $\Tr(B_\ell U_j)$ or $\Tr(B_\ell F_j)$.

\paragraph*{1. Address-sign packing and Schatten-norm transport.}
Split the $n$ qubits into $b$ address pools of size $d=\lfloor n/(2b)\rfloor$ and a data register of $m=\lfloor n^{3/4}\rfloor$ qubits. A hypothesis $\ell=(a,j,z)$ picks one qubit per pool, which defines a weight-$b$ operator $Z_a$, a weight-$v$ data Pauli $P_j$ with $v=w-b$, and a sign $z\in\{\pm1\}$:
\[
 \rho_{a,j,z}=\frac{I+z\theta Z_a\otimes P_j}{2^n}.
\]
Measure the address pools in the $Z$ basis before each copy reaches the receiver, and give the outcome $x$ to the receiver for free. Since $Z_a$ and $P_j$ are traceless, $x$ is uniform under every hypothesis. Given $x$, the data register carries the perturbation $z\theta\chi_a(x)P_j$, where $\chi_a(x)\in\{\pm1\}$ is the parity of $x$ on the hidden address.

Unless the receiver already knows $a$, the sign $\chi_a(x)$ is a fresh fair coin in every round. Two stopping rules keep the receiver from learning $a$ (Lemma~\ref{lem:sign-address-cap}): stop a label when its likelihood ratio against the flat protocol reaches a large cap $D_*$, and stop all labels when an address-mixture likelihood reaches $2$. Under these rules, the difference between the actual protocol and a flat reference with an independent label is a matrix martingale in the fair signs $x$. A Schatten moment of order $p\approx m$ absorbs the $4^m$ character tests into a constant factor, while the $b$ address pools supply polynomial decay. The adaptive quadratic drift then equals $\zeta_{\rm data}(K)$ up to an error $o(3^{-w})$ (Lemma~\ref{lem:sign-block-transport} and Theorem~\ref{thm:forward-tangent-fano}).

\paragraph*{2. Rare comparison resets and two precision regimes.}
The linear charge $t\Tr(B_\ell F_j)$ in~\eqref{eq:overview-tangent} is controlled by Hilbert--Schmidt orthogonality of the data Paulis, which bounds $\sum_j\|F_j\|_{\rm op}^2$ by $4K^2/\lambda$, where $\lambda$ is the smallest eigenvalue of the reference register. To create this eigenvalue floor without changing the actual protocol, the comparison reference resets its register to $I_K/K$ with a tiny probability $\gamma$ in every round. This adds $o(1)$ to the budget and keeps the linear charge below $\theta^23^{-w}$ whenever $\theta^{-1}$ is at most polynomial in $n$, specifically $\theta\ge n^{-5(c+1)}$.

For smaller $\theta$, the linear term could eventually dominate. There we group $q=\lceil n^{2c+1}\rceil$ copies into one step (Theorem~\ref{thm:sign-grouped-drift}). Grouping spreads the first-order perturbation over $q$ disjoint data packets, which dilutes the rank-$K^2$ single-flip overhead by $1/q$, while the higher-order terms stay negligible because $q\theta$ is small. Joining the two regimes at $\theta=n^{-5(c+1)}$ proves Theorem~\ref{thm:sharp-persistent-pauli} for all $0<\epsilon\le1/6$.

\subsection{Majoranas: deletion graphs and a mixed cubic identity}
\label{subsec:majorana-overview}
For Majorana cross correlations with $K\le c_0\sqrt n$, the fermionic algebra allows a more direct use of Proposition~\ref{prop:forward-edge-master}.

\paragraph*{1. A mode-deletion graph and the reverse drift.}
Disjoint quadratic Majorana pairs commute, so we can build a two-layer \emph{deletion graph} (Section~\ref{sec:universal-pair-overlap}). Each base state $\rho_U$ fixes $q=\lfloor n/2\rfloor$ signed cross correlations on disjoint Majorana pairs and leaves $r=\lceil n/2\rceil$ modes per subsystem maximally mixed. Each extension state $\rho_V$ adds one signed cross correlation on the free modes. Every extension has $q+1=\Theta(n)$ base neighbors, so any simultaneous decoder forces a mean reverse divergence of order $\log n$ (Lemma~\ref{lem:deletion-graph}):
\[
 \frac1{|E|}\sum_{U\sim V}D(P_U\|P_V)\ge\frac23\log(q+1)\ge\frac13\log n.
\]
In this reverse orientation, all extensions of one base share the same first argument $\rho_U$. Pulling the terminal tests backward through the operator Jensen inequality (Theorem~\ref{thm:compressed-log}) bounds the drift per copy by $\frac{\theta^2}{2(1-\theta)}\mathcal R_{{\rm cross},r}(K^2)$ on the $N_f=2r$ free modes, with no condition on the register.

\paragraph*{2. From the receiving profile to the 4-RDM.}
The bound $\Omega(n^2\log n/\epsilon^2)$ needs $\mathcal R_{{\rm cross},r}(k)=O(1/r^2)$ at $k=\Theta(r)$. Reference~\cite{structural} used scalar moments on the Fock vacuum, which cost a factor $(\log K)^2$. Instead, an average over signed Majorana permutations reduces the receiving profile to the 4-RDM on $N=2r$ modes (Lemma~\ref{lem:majorana-twirl}):
\[
 \mathcal R_{{\rm cross},r}(k)\le\frac{16\alpha_N^{-2}\sup_\rho s_k(\Gamma_4(\rho))}{r^2(2r-1)^2},
 \qquad\alpha_N=\binom N4\Big/\binom{2N}4\ge\frac1{26}\quad(N\ge8).
\]
It remains to prove $s_k(\Gamma_4(\rho))=O(N^2+Nk)$ for every state.

To avoid fractional powers of $N$, split the pair space into the high-pair subspace $H$, where $\Gamma_2(\rho)$ exceeds a constant threshold $t$, and its complement. If the overlap $\eta(H)$ is below $1/2$, the wedge map into four-particle space is well conditioned, and every quartic vector splits into high--high, high--low and low--low parts with total response $O(N^2+tNk)$ (Lemma~\ref{lem:one-high-transfer}).

\paragraph*{3. The overlap bound.}
The last step is $\eta(H)<1/4$ at $t=8$ for every state (Theorem~\ref{thm:universal-pair-overlap}). For a unit mode vector $v$, form the cubic operator $C_v=\sum_ab_a^*B_a$, which pairs each high-pair annihilator $B_a$ with its contraction $b_a=[B_a,a(v)^*]$. In the anticommutator $\{C_v,C_v^*\}$ the six-fermion terms cancel, and the rest can be written with a row of quadratic operators $R_l$:
\[
 \{C_v,C_v^*\}=Z_K-d\Gamma(S_v)+\sum_{l=1}^NR_lR_l^*.
\]
Because the $R_l$ are quadratic, Parekh's Gaussian-mixture theorem~\cite[Proposition~3.3]{parekh} bounds $\sum_lR_lR_l^*$ on every state: it matches the quadratic moments of any state by a mixture of Gaussian states up to operator norm $2$, and on Gaussian states Wick's theorem applies. This gives $\sum_lR_lR_l^*\preceq(2\eta^2+4\eta)I$ (Lemma~\ref{lem:overlap-quadratic-row}). Cauchy--Schwarz in the state then forces $(t^2-2)\eta\le t+4$, which is $\eta(H)\le6/31$ at $t=8$.

\section{Related work}
\label{sec:related}

\paragraph*{Shadow tomography and learning with quantum memory.}
Since Aaronson introduced shadow tomography~\cite{aaronson2018}, and later work sharpened its copy complexity~\cite{aaronsonrothblum2019,badescuodonnell2021,jhl2026}, a central question in quantum learning theory has been where collective multi-copy measurements outperform restricted single-copy or few-copy protocols~\cite{hkp2020,huang2021bounds,cchl2021,huang2022experiments,chen2023tight,acharya-limited-readout}. For sequential experiments with a persistent $k$-qubit memory ($K=2^k$), Chen, Cotler, Huang and Li~\cite{cchl2021} introduced learning trees and controlled them with matrix martingales. Because the entering memory and the incoming measurement need not commute, their decoupling step loses a cubic exponent and gives $\Omega((D/K)^{1/3})$ for complete Pauli estimation. Chen, Gong and Ye~\cite{cgy2024} characterized memoryless Pauli estimation for every set $A$ of Pauli strings up to a $\log|A|$ factor, and placed $c$-copy block measurements with $k$ qubits of memory in one tree framework; under indefinite coherence ($c=N$) their bound becomes an optimization over $N$-copy adaptive trees.

In earlier work~\cite{structural} we replaced this optimization by a certificate computed from the observables. Its backward-resolvent induction cancels the alternative memory states, gives the linear trade-off $\Omega(D/(K\epsilon^2))$ for complete Paulis, and gives $\Omega(3^w/\epsilon^2)$ and $\Omega(n^2/(\epsilon^2\log^2n))$ for logarithmic-weight Paulis and Majorana cross correlations at $K=\lfloor\sqrt n\rfloor$, all with explicit constants. As explained in Section~\ref{sec:overview}, a bounded resolvent cannot capture the $\log M$ factor of simultaneous estimation. The present paper supplies that factor with a forward relative-entropy argument, at the price of constants that are not explicit (Paulis) or large (Majoranas).

\paragraph*{Local Pauli shadows, commutation graphs and Fisher information.}
In the memoryless setting, classical shadows~\cite{hkp2020} and their derandomized versions~\cite{hkp2021derand} estimate weight-$w$ Paulis with $O(3^w\epsilon^{-2}\log M)$ copies, and commuting schedules~\cite{bonet2020,zhao2021} estimate bipartite quadratic Majorana correlations with $O(n^2\epsilon^{-2}\log n)$ copies. King \emph{et al.}~\cite{king2025} studied commutation-graph procedures and proved a lower bound for local Paulis at small weight $w\le\log_3(2n+1)$. Xu \emph{et al.}~\cite{xu2026} gave frustration-graph bounds for memoryless strategies and strategies with bounded interaction. Theorem~\ref{thm:sharp-persistent-pauli} and Corollary~\ref{cor:forward-other-weights} extend the $\Omega(3^w\log M/\epsilon^2)$ bound to all weights $w\le C\log n$ and to adaptive receivers with polynomial persistent memory.

Other recent work connects property estimation to metrology. Chen, Gong and Zhou~\cite{cgz2026} proved instance-optimal bounds at high precision under $c$-copy measurements, showing that $c$-copy entanglement lowers the Fisher-information bound by at most $O(1/c)$. Kwon, Lie and Jiang~\cite{klj2026} derived asymptotic bounds for unbiased estimators from the quantum Fisher information matrix, and Keskin \emph{et al.}~\cite{limited-fisher} studied tomography with limited entanglement. Our bounds differ in two respects: they apply to arbitrary biased and adaptive estimators at fixed precision $0<\epsilon\le1/6$, and they allow one $K$-dimensional register to stay coherent across all $N$ rounds instead of resetting after blocks of $c$ copies.

\paragraph*{Fermionic observables and reduced density matrices.}
Fermionic classical shadows~\cite{zhao2021,wan2023,ogorman2022} and fermionic linear optics~\cite{bravyi-flo} give efficient single-copy protocols for local fermionic correlations. On the analytic side, Hastings and O'Donnell~\cite{ho} and Parekh~\cite{parekh} compared moments of arbitrary states with those of Gaussian mixtures to bound ground energies of fermionic Hamiltonians, and Leone and Bittel~\cite{leone} proved squared-mean bounds for quadratic Majorana words on all states. Section~\ref{sec:universal-pair-overlap} combines Parekh's moment comparison~\cite[Proposition~3.3]{parekh} with a new mixed cubic anticommutator identity to obtain the overlap bound (Theorem~\ref{thm:universal-pair-overlap}) and the 4-RDM rank bound (Theorem~\ref{thm:universal-quartic-rank}). These hold for every state on $N$ modes and remove the $(\log K)^2$ loss of the vacuum moment argument in~\cite{structural}.

\section{Proofs for Pauli observables}
\label{sec:forward-tangent-fano}
This section proves the accounting identities of Section~\ref{subsec:balance}, the forward-tangent inequality, and the Pauli results: Theorems~\ref{thm:forward-tangent-fano} and~\ref{thm:sharp-persistent-pauli} and Corollary~\ref{cor:forward-other-weights}. The logic is simple. Each copy can raise the information held in the transcript and the register only by a small amount. We bound that amount with a first-order expansion of the matrix logarithm, add up the copies, and compare the total with Fano's inequality.

\subsection{The information-balance identities}
\label{subsec:proof-balance}

\begin{proof}[Proof of Theorem~\ref{thm:balance}]
Fix a record $H_t=h$, with posterior $q$ over labels and register states $\sigma_j$. The instrument $\mathcal E_h$ sends $\sigma_j\otimes\rho_j$ to a state that is block diagonal in the outcome $y$,
\[
 \omega_j=\sum_y\Pr(y\mid j,h)\,\ket y\bra y\otimes\sigma'_{h,y,j}.
\]
The chain rule for the Holevo quantity splits the information in $\omega$ into a classical part and the part left in the new register:
\[
 \chi(q;\omega)=I(J;Y_{t+1}\mid H_t=h)+\sum_y\Pr(y\mid h)\,\chi(q_{h,y};\sigma'_{h,y}),
\]
where $q_{h,y}$ is the updated posterior. Now subtract the information $\chi(q;\sigma)=I(J;Q_t\mid H_t=h)$ that the register already held, and average over $H_t$. The last sum averages to $L_{t+1}$, and we obtain
\begin{equation}
 \E_{H_t}\bigl[g(q_{H_t},\sigma_{H_t},\mathcal E_{H_t})\bigr]=I(J;Y_{t+1}\mid H_t)+L_{t+1}-L_t.
 \label{eq:one-step-balance}
\end{equation}

The other claims follow by summing~\eqref{eq:one-step-balance} over $t=0,\ldots,N-1$.
\begin{itemize}
\item The classical increments add up to $I(J;H_N)$ by the chain rule. Since $L_0=0$ and $I(J;H_N)+L_N=I(J;H_NQ_N)$, this is~\eqref{eq:exact-balance}.
\item A Holevo quantity on a $K$-dimensional system lies between $0$ and $\log K$, which is~\eqref{eq:memory-cap}.
\item Replacing $g$ by its supremum $\Gamma_K$ gives~\eqref{eq:classical-increment}.
\end{itemize}
Finally, for a decoder $\widehat J$ of $(H_N,Q_N)$, Fano's inequality~\cite{coverthomas2006} and data processing give
\[
 (1-\delta)\log M_{\rm pack}-h_2(\delta)\le I(J;\widehat J)\le I(J;H_NQ_N),
\]
and~\eqref{eq:exact-balance} with $g\le\Gamma_K$ proves~\eqref{eq:master}. For standard Borel outcome spaces, the sums over $y$ become integrals against a dominating trace measure.
\end{proof}

\begin{proof}[Proof of Proposition~\ref{prop:forward-edge-master}]
\emph{Terminal step.} Collect the edges into two classical-quantum states,
\[
 \bigoplus_e\pi_e\ket e\bra e\otimes P_{e,N}
 \qquad\text{and}\qquad
 \bigoplus_e\pi_e\ket e\bra e\otimes Q_{e,N}.
\]
Consider the binary test that applies $E_e$ in block $e$. It accepts with probability
\[
 a=\sum_e\pi_eP_{e,N}(E_e)\ge s_0
\]
under the first state, and with probability
\[
 b=\sum_e\pi_eQ_{e,N}(E_e)\le e^{-h_0}
\]
under the second. Therefore
\[
\begin{aligned}
 \mathcal D_N
 &\overset{\text{(a)}}{\ge}a\log\frac ab+(1-a)\log\frac{1-a}{1-b}\\
 &\overset{\text{(b)}}{\ge}a\log\frac1b-h_2(a)\\
 &\overset{\text{(c)}}{\ge}s_0h_0-\log2.
\end{aligned}
\]
Step~(a) is data processing under the test. Step~(b) drops the nonnegative term $-(1-a)\log(1-b)$. Step~(c) uses $a\ge s_0$, $b\le e^{-h_0}$ and $h_2\le\log2$.

\emph{Telescoping.} After $t$ copies the two states are block diagonal in the record,
\[
\begin{aligned}
 P_{e,t}&=\sum_hP_{e,t}(h)\ket h\bra h\otimes B_{e,h},\\
 Q_{e,t}&=\sum_hQ_{e,t}(h)\ket h\bra h\otimes A_{e,h}.
\end{aligned}
\]
The relative entropy of such states is the classical relative entropy of the records plus the average of the blockwise quantum relative entropies. The round-$(t+1)$ channels act block by block, and the classical part of the new record is part of the outputs $\mathcal N_{e,h}(B_{e,h})$ and $\mathcal M_{e,h}(A_{e,h})$. The old classical term $\log(P_{e,t}(h)/Q_{e,t}(h))$ appears in both $\mathcal D_{t+1}$ and $\mathcal D_t$ and cancels, so
\[
 \mathcal D_{t+1}-\mathcal D_t=\sum_{e,h}\pi_eP_{e,t}(h)\Bigl[D\bigl(\mathcal N_{e,h}(B_{e,h})\,\big\|\,\mathcal M_{e,h}(A_{e,h})\bigr)-D(B_{e,h}\|A_{e,h})\Bigr].
\]
Summing from $t=0$ to $N-1$ gives~\eqref{eq:directed-budget}.
\end{proof}

\subsection{The forward-tangent inequality}
\label{subsec:one-access-tangent}
The core step bounds the relative-entropy drift caused by one copy. The copy enters through an affine family of channels $N_t=N_0+tT$, and the two registers being compared, $B$ and $A$, need not be equal or commute.

\begin{lemma}[Forward-tangent inequality]
\label{lem:forward-tangent}
Let $N_t=N_0+tT$, $-1\le t\le1$, be an affine family of quantum channels whose output contains the new classical record and the new register. Let $A$ be a faithful register state and $B$ any register state. Write $S=N_0A$ and $X=TA$, and let
\begin{equation}
 \mathcal L_S(X):=\int_0^\infty(S+uI)^{-1}X(S+uI)^{-1}\,du
 \label{eq:frechet-log}
\end{equation}
be the derivative of the matrix logarithm at $S$, on the support of $S$. Then for every $|t|<1$,
\begin{equation}
 D(N_tB\|S)-D(B\|A)\le tF(B)+t^2U(B),
 \label{eq:forward-tangent-bound}
\end{equation}
where the linear and quadratic charges are
\[
\begin{aligned}
 F(B)&:=\Tr\bigl[(N_0B)\,\mathcal L_S(X)\bigr],\\
 U(B)&:=\Tr\bigl[(TB)\,\mathcal L_S(X)\bigr].
\end{aligned}
\]
For the flat channel the linear charge drops out:
\[
 D(N_0B\|S)-D(B\|A)\le t^2U(B)\qquad\text{for every }|t|<1.
\]
Both charges are linear in $B$. The quadratic charge is nonnegative at the reference, $U(A)=\Tr[X\mathcal L_S(X)]\ge0$, but it may be negative when $B\ne A$.
\end{lemma}

\begin{proof}
The idea is to compare the actual output $N_tB$ with the output $N_tA$ of the reference register, which is close to $S$, rather than with $S$ directly.

We first check that all logarithms make sense. Since $N_{\pm1}=N_0\pm T$ are positive maps,
\[
 -S\preceq X\preceq S,
\]
so $N_tA=S+tX$ has the same support as $S$ when $|t|<1$. Since $A$ is faithful, $B\preceq\|A^{-1}\|_{\rm op}A$, and hence $N_tB$ is supported inside the support of $S$. All logarithms below are taken on this support.

The bound follows from the chain
\begin{equation}
\begin{aligned}
 D(N_tB\|S)-D(B\|A)
 &\overset{\text{(a)}}{\le}D(N_tB\|S)-D(N_tB\|N_tA)\\
 &\overset{\text{(b)}}{=}\Tr\bigl[N_tB\bigl(\log(S+tX)-\log S\bigr)\bigr]\\
 &\overset{\text{(c)}}{=}\int_0^\infty\Tr\Bigl[N_tB\Bigl((S+uI)^{-1}-(S+tX+uI)^{-1}\Bigr)\Bigr]\,du\\
 &\overset{\text{(d)}}{\le}t\int_0^\infty\Tr\bigl[N_tB\,(S+uI)^{-1}X(S+uI)^{-1}\bigr]\,du\\
 &\overset{\text{(e)}}{=}t\Tr\bigl[(N_0B)\mathcal L_S(X)\bigr]+t^2\Tr\bigl[(TB)\mathcal L_S(X)\bigr].
\end{aligned}
\label{eq:tangent-chain}
\end{equation}
The steps are as follows.
\begin{itemize}
\item[(a)] Data processing for the channel $N_t$ gives $D(N_tB\|N_tA)\le D(B\|A)$. This is where both registers are pushed through the same signal channel.
\item[(b)] The entropy term $\Tr(N_tB\log N_tB)$ appears in both relative entropies and cancels. This is why the bound is linear in $N_tB$.
\item[(c)] We use the integral formula $\log x=\int_0^\infty[(1+u)^{-1}-(x+u)^{-1}]\,du$ for both logarithms. Integral representations of this kind also give short proofs of data processing~\cite{frenkel,hirtom}.
\item[(d)] The map $Y\mapsto(Y+uI)^{-1}$ is operator convex, so it lies above its tangent:
\[
 (S+tX+uI)^{-1}\succeq(S+uI)^{-1}-t(S+uI)^{-1}X(S+uI)^{-1}.
\]
Pairing with the positive operator $N_tB$ preserves the inequality.
\item[(e)] We use the definition~\eqref{eq:frechet-log} and insert $N_tB=N_0B+tTB$.
\end{itemize}
This proves~\eqref{eq:forward-tangent-bound}.

For the flat channel, write $N_0B$ as the average of $N_tB$ and $N_{-t}B$. The relative entropy $D(\cdot\|S)$ is convex in its first argument, so~\eqref{eq:forward-tangent-bound} at $+t$ and at $-t$ gives
\[
\begin{aligned}
 D(N_0B\|S)-D(B\|A)
 &\le\tfrac12\bigl[tF(B)+t^2U(B)\bigr]+\tfrac12\bigl[-tF(B)+t^2U(B)\bigr]\\
 &=t^2U(B).
\end{aligned}
\]
Linearity of $F$ and $U$ in $B$ is clear from their definitions. The bound $U(A)=\Tr[X\mathcal L_S(X)]\ge0$ holds because $\mathcal L_S$ is a positive operator on the Hilbert--Schmidt space. For classical-quantum outputs, all logarithms and derivatives act block by block on the classical outcome.
\end{proof}

\paragraph*{A negative quadratic charge.}
The quadratic charge can be negative, as this small example shows. One register qubit and one fresh qubit are both measured in the $Z$ basis, the measurement outputs only their parity $y\in\{+,-\}$, and both qubits are discarded. Take
\[
 A=\tfrac12(I+aZ),\qquad B=\tfrac12(I+bZ),\qquad \rho_t=\tfrac12(I+tZ),
\]
with $a=0.8$ and $b=-0.8$. For a register with $Z$-polarization $p$, the flat channel outputs a fair coin, and $T$ shifts the parity law by $\frac12(p,-p)$. So $S$ is the uniform law on the two outcomes, $X=\operatorname{diag}(\frac a2,-\frac a2)$, and $\mathcal L_S$ is multiplication by $S^{-1}=2$. This gives
\[
\begin{aligned}
 F(B)&=\tfrac a2-\tfrac a2=0,\\
 U(B)&=\tfrac b2\cdot a+\bigl(-\tfrac b2\bigr)(-a)=ab=-0.64.
\end{aligned}
\]
Here $D(N_0B\|S)=0$ while $D(B\|A)>0$. The contraction of the old divergence pays for the negative charge $-0.64\,t^2$ on the stopped path.

\paragraph*{Connection with posterior information.}
Take the reference to be the posterior average $A=\bar B=\sum_jq_jB_j$ at record $h$, and average~\eqref{eq:forward-tangent-bound} over $q_j$ with signals $t_j$. Since
\[
 \sum_jq_jD(N_{t_j}B_j\|N_0\bar B)\ge\chi(q;\omega)
 \qquad\text{and}\qquad
 \sum_jq_jD(B_j\|\bar B)=I(J;Q\mid h),
\]
the lemma bounds the classical information gained in one round:
\[
 I(J;Y\mid h)\le I(J;Q\mid h)-I(J;Q'\mid h,Y)+\sum_jq_j\bigl[t_jF_j(B_j)+t_j^2U_j(B_j)\bigr].
\]

\subsection{Divided differences and Pauli characters}
\label{subsec:pauli-geometry-lemma}
We now specialize Lemma~\ref{lem:forward-tangent} to an instrument acting on a $K$-dimensional register together with an $m$-qubit data register that carries a Pauli perturbation $P_j$.

\begin{lemma}[Charges for a joint Pauli instrument]
\label{lem:forward-tangent-geometry}
Let $\Phi$ be an instrument from a $K$-dimensional register and $m$ data qubits ($D=2^m$) to a classical outcome and a register of dimension at most $K$. Put
\[
 N_0(B)=\Phi(B\otimes I_D/D),\qquad T_j(B)=\Phi(B\otimes P_j/D).
\]
Let $A\succeq\lambda I_K$ with $\lambda>0$. Let $F_j$ and $U_j$ be the Hermitian operators with $F(B)=\Tr(BF_j)$ and $U(B)=\Tr(BU_j)$ in~\eqref{eq:forward-tangent-bound} for $T=T_j$. For any list of distinct data Paulis with uniform average $\E_j$,
\begin{equation}
\begin{gathered}
 \sum_j\|F_j\|_{\rm op}^2\le\frac{4K^2}{\lambda},\\
 \E_j\Tr(AU_j)\le\zeta_{\rm data}(K),\\
 \|U_j\|_{\rm op}\le1,
\end{gathered}
 \label{eq:geometry-three-bounds}
\end{equation}
where $\zeta_{\rm data}(K)$ is the profile~\eqref{eq:def-zeta} of the list. Moreover, over all $4^m$ data Paulis, the quadratic charges have a short Fourier expansion: there are Hermitian operators $O_g$ on the register, indexed by $g\in\{I,X,Y,Z\}^m$ and independent of $j$, with
\begin{equation}
 U_j=\sum_g\omega_g(j)\,O_g
 \qquad\text{and}\qquad
 \sum_g\|O_g\|_{\rm op}\le2K^3,
 \label{eq:geometry-fourier-bound}
\end{equation}
where the characters are defined by $P_gP_jP_g=\omega_g(j)P_j$. These bounds hold for any number of outcomes and Kraus operators, and for instruments chosen from the record and the fresh address outcomes.
\end{lemma}

\begin{proof}
We prove the three bounds of~\eqref{eq:geometry-three-bounds} in Steps~1 and~2, and the Fourier bound~\eqref{eq:geometry-fourier-bound} in Step~3.

\emph{Step 1: the linear charges.} We work with the Bogoliubov--Kubo--Mori (BKM) inner product at $S=N_0A$,
\[
 m_S(V,W):=\Tr\bigl[V\mathcal L_S(W)\bigr],\qquad m_S(V):=m_S(V,V).
\]
For a Hermitian $G$ in the real span of the traceless data Paulis, put $X_G=\Phi(A\otimes G/D)$ and let $F_G$ be the corresponding linear charge. Then
\[
\begin{aligned}
 |\Tr(BF_G)|
 &\overset{\text{(a)}}{=}|m_S(N_0B,X_G)|\\
 &\overset{\text{(b)}}{\le}m_S(N_0B)^{1/2}\,m_S(X_G)^{1/2}\\
 &\overset{\text{(c)}}{\le}\lambda^{-1/2}\,m_S(X_G)^{1/2}\\
 &\overset{\text{(d)}}{\le}\lambda^{-1/2}\,\|G\|_2,
\end{aligned}
\]
where $\|G\|_2=(\Tr G^2/D)^{1/2}$ is the normalized Hilbert--Schmidt norm. Step~(a) is the definition of $F$, and step~(b) is Cauchy--Schwarz. For step~(c), $A\succeq\lambda I$ and $B\preceq I$ give $N_0B\preceq S/\lambda$. Since $\mathcal L_S$ is positive with $\mathcal L_S(S)=I$, it follows that $m_S(N_0B)\le\lambda^{-1}\Tr(N_0B)=\lambda^{-1}$. For step~(d), the BKM metric contracts under the channel $\Phi$. At the commuting pair $A\otimes G/D$ and $A\otimes I/D$ it equals $\Tr(G^2)/D$.

So for each density matrix $B$, the map $G\mapsto\Tr(BF_G)$ is a linear functional of norm at most $\lambda^{-1/2}$. Distinct Paulis are orthonormal in the normalized Hilbert--Schmidt norm, and Bessel's inequality gives
\[
 \sum_j\Tr(BF_j)^2\le\frac1\lambda.
\]
To pass from expectation values to operator norms, we polarize. Each matrix entry $(F_j)_{ik}$ is a combination, with coefficients of modulus $\frac12$, of the values of $\Tr(BF_j)$ at the four pure states
\[
 \frac{e_i\pm e_k}{\sqrt2},\qquad\frac{e_i\pm ie_k}{\sqrt2}.
\]
Its $\ell_2$ norm over $j$ is therefore at most $2\lambda^{-1/2}$. Summing over the $K^2$ entries gives
\[
 \sum_j\|F_j\|_{\rm op}^2\le\sum_j\|F_j\|_F^2\le\frac{4K^2}\lambda.
\]

\emph{Step 2: the quadratic charge at $A$.} Here $\Tr(AU_j)=m_S(T_jA)$. The quadratic form $(V,S)\mapsto m_S(V)$ is jointly convex, so splitting $A$ into pure components and $\Phi$ into Kraus operators can only increase it. It is therefore enough to treat one pure input and one Kraus operator. Reshaping this map from the data space into the output register gives a matrix $J$ of rank at most $K$. Let $s_i>0$ be the positive eigenvalues of $JJ^*$, and $\ket{u_i}$ the corresponding right singular vectors in the data space. In the eigenbasis of $JJ^*$, $\mathcal L_S$ multiplies the $(i,k)$ entry by the logarithmic divided difference
\[
 l(a,b)=\frac{\log a-\log b}{a-b},\qquad l(a,a)=\frac1a.
\]
With the normalization $1/D$, the contribution of $J$ is
\begin{equation}
\begin{aligned}
 \frac1D\sum_{i,k}s_is_k\,l(s_i,s_k)\,|\langle u_i|P_j|u_k\rangle|^2
 &\overset{\text{(a)}}{\le}\frac1D\sum_{i,k}\sqrt{s_is_k}\,|\langle u_i|P_j|u_k\rangle|^2\\
 &\overset{\text{(b)}}{=}\frac1D\Tr\bigl(\sqrt{J^*J}\,P_j\sqrt{J^*J}\,P_j\bigr)\\
 &\overset{\text{(c)}}{=}\frac{\Tr(J^*J)}D\,\Tr(VP_jVP_j).
\end{aligned}
 \label{eq:divided-diff-sum}
\end{equation}
Step~(a) uses $l(a,b)\le1/\sqrt{ab}$, which says that the logarithmic mean dominates the geometric mean. This is the step that cancels the small eigenvalues. Step~(b) uses $\sqrt{J^*J}=\sum_i\sqrt{s_i}\ket{u_i}\bra{u_i}$. In step~(c), $V=\sqrt{J^*J}/\sqrt{\Tr(J^*J)}$ is positive with $\Tr(V^2)=1$ and rank at most $K$.

Averaging over $j$ bounds~\eqref{eq:divided-diff-sum} by $\Tr(J^*J)\,\zeta_{\rm data}(K)/D$. By trace preservation, the weights $\Tr(J^*J)/D$ sum to one over pure components and Kraus operators, so $\E_j\Tr(AU_j)\le\zeta_{\rm data}(K)$.

For the norm bound, $-S\preceq T_jA\preceq S$ and positivity of $\mathcal L_S$ give
\[
 \|\mathcal L_S(T_jA)\|_{\rm op}\le\|\mathcal L_S(S)\|_{\rm op}=1.
\]
Since $\Phi$ contracts the trace norm, $\|T_jB\|_1\le\|B\otimes P_j/D\|_1=1$. Together, $|\Tr(BU_j)|\le1$ for every density matrix $B$, that is, $\|U_j\|_{\rm op}\le1$.

\emph{Step 3: Pauli characters at an arbitrary register.} We now expand $U_j$ over all $4^m$ data Paulis, this time without any lower bound on the spectrum of $S$. In each outcome block $y$, work in an eigenbasis of $S_y$ with eigenvalues $s_k>0$; zero eigenvalues carry no mass under $B$ either, since $A$ is faithful. Decompose $B$ into pure components and $\Phi$ into Kraus operators. This produces data row vectors $\ket{b_{k\mu}}$, with square-root weights and the factor $D^{-1/2}$ absorbed, such that
\[
\begin{aligned}
 (T_jB)_{y,kl}&=\sum_\mu\langle b_{k\mu}|P_j|b_{l\mu}\rangle,\\
 s_k^B:=(N_0B)_{y,kk}&=\sum_\mu\|b_{k\mu}\|^2.
\end{aligned}
\]
The same construction for $A$ gives vectors $\ket{a_{k\nu}}$ with $\sum_\nu\|a_{k\nu}\|^2=s_k$.

Each $(y,k,l)$ term of $\Tr(BU_j)$ is $l(s_k,s_l)$ times a sum of traces $\Tr(MP_jNP_j)$, where
\[
 M=\ket{b_{l\mu}}\bra{b_{k\mu}},\qquad N=\ket{a_{k\nu}}\bra{a_{l\nu}}.
\]
Expand $N=\sum_gc_gP_g$ in the Pauli basis. Conjugation by $P_j$ then only multiplies each coefficient by a character, $P_jNP_j=\sum_g\omega_g(j)c_gP_g$, so all the $j$-dependence sits in the characters. The coefficients are controlled by Cauchy--Schwarz in Hilbert--Schmidt space:
\[
 \sum_g\bigl|c_g\Tr(MP_g)\bigr|\le\|M\|_2\|N\|_2=\|b_{k\mu}\|\,\|b_{l\mu}\|\,\|a_{k\nu}\|\,\|a_{l\nu}\|.
\]
Summing over $\mu$ and $\nu$ with Cauchy--Schwarz, the total $\ell_1$ norm of the Fourier coefficients of $\Tr(BU_j)$ is at most
\[
\begin{aligned}
 \sum_{y,k,l}l(s_k,s_l)\sqrt{s_k^Bs_l^Bs_ks_l}
 &\overset{\text{(a)}}{\le}\sum_y\Bigl(\sum_{k=1}^K\sqrt{s_k^B}\Bigr)^2\\
 &\overset{\text{(b)}}{\le}K\sum_y\Tr\bigl[(N_0B)_y\bigr]=K.
\end{aligned}
\]
Step~(a) is again $l(s_k,s_l)\le1/\sqrt{s_ks_l}$, and step~(b) is Cauchy--Schwarz over the at most $K$ eigenvalues of each block. Since $\Tr(BU_j)$ and the characters are real, we may keep real parts. Polarizing in a basis of the register as in Step~1 costs a factor $2$ per entry, and summing over the $K^2$ entries gives $\sum_g\|O_g\|_{\rm op}\le2K\cdot K^2=2K^3$.
\end{proof}

\subsection{Proof of the finite stopped Fano bound}
\label{subsec:proof-pauli-theorems}
We now combine Lemmas~\ref{lem:forward-tangent} and~\ref{lem:forward-tangent-geometry} with two tools from Appendix~\ref{app:address-sign}: the transport lemma (Lemma~\ref{lem:sign-block-transport}) and the stopping lemma (Lemma~\ref{lem:sign-address-cap}).

\begin{proof}[Proof of Theorem~\ref{thm:forward-tangent-fano}]
Fix a cut $t\in\{0,\ldots,N-1\}$ and a record $h$. Let $p_h$ be the probability of $h$ in the original flat protocol and $A_h$ its normalized register. The comparison experiment resets the register to $I_K/K$ with probability $\gamma$ at the start and after each copy; let $\widehat A_h$ be its normalized register. The resets keep this reference faithful:
\[
 \widehat A_h\succeq\lambda I_K,\qquad\lambda=\gamma/K.
\]

Condition on the fresh address outcomes $x$ of round $t+1$ and apply Lemma~\ref{lem:forward-tangent} with reference $A=\widehat A_h$. An active label $\ell=(a,j,z)$ has data signal $t_\ell=z\theta\chi_a(x)$, and its drift is at most
\[
 t_\ell\Tr(B_{\ell,h}F_j)+\theta^2\Tr(B_{\ell,h}U_j).
\]
A stopped label receives a flat copy. By the second part of Lemma~\ref{lem:forward-tangent}, its drift is at most the quadratic term $\theta^2\Tr(B_{\ell,h}U_j)$ alone. We bound the two terms in turn.

\emph{Step 1: the linear charge.} Let $R_{\ell,h}$ be the subnormalized register of label $\ell$ at $h$. An active label has not yet crossed its threshold, so $\Tr R_{\ell,h}\le D_*p_h$. For fixed $(h,x)$, the average absolute linear charge over $\ell=(a,j,z)$ is
\begin{align*}
 \E_\ell\bigl[\mathbf 1_{\{\ell\text{ active}\}}\,\theta\Tr(R_{\ell,h})\,|\Tr(B_{\ell,h}F_j)|\bigr]
 &\overset{\text{(a)}}{\le}\theta p_hD_*\,\frac1L\sum_{j=1}^L\|F_j\|_{\rm op}\\
 &\overset{\text{(b)}}{\le}\theta p_hD_*\Bigl(\frac1L\sum_{j=1}^L\|F_j\|_{\rm op}^2\Bigr)^{1/2}\\
 &\overset{\text{(c)}}{\le}\theta p_h\,\frac{2KD_*}{\sqrt{\lambda L}}.
\end{align*}
Step~(a) uses $\Tr R_{\ell,h}\le D_*p_h$ and $|\Tr(BF_j)|\le\|F_j\|_{\rm op}$, step~(b) is Cauchy--Schwarz, and step~(c) is the first bound of~\eqref{eq:geometry-three-bounds}.

\emph{Step 2: the quadratic charge.} Active and stopped labels share the bound $\theta^2\Tr(B_{\ell,h}U_j)$. We compare its stopped average with the flat protocol in two moves.

First, we turn the charge into a measurement. Expand $U_j=\sum_g\omega_g(j)O_g$ by~\eqref{eq:geometry-fourier-bound}. The positive and negative parts of $O_g/(2K^3)$, together with one remainder effect, form a measurement on the register with $2\cdot4^m+1$ outcomes. Give outcome $(g,\pm)$ the payoff $\pm\omega_g(j)$ and the remainder the payoff $0$. Then
\[
 \Tr(B_{\ell,h}U_j)=2K^3\times\bigl(\text{mean payoff}\bigr).
\]
Lemma~\ref{lem:sign-block-transport} with block length $k=1$, which applies under the address cap of Lemma~\ref{lem:sign-address-cap}, compares the stopped mean of this payoff with its mean in the original flat protocol with an independent label. The two differ by at most $\Delta_1$, so the charges differ by at most $2K^3\Delta_1$.

Second, we replace the flat register by the reset reference. In the flat protocol with an independent label the register is $A_h$. Coupling the flat protocol with the reset comparison until the first reset bounds their trace distance after $t\le N$ copies by $2(N+1)\gamma$, so
\[
 \sum_hp_h\|A_h-\widehat A_h\|_1\le4(N+1)\gamma.
\]
Since $\|U_j\|_{\rm op}\le1$, this replacement costs at most $4(N+1)\gamma$. After it, Lemma~\ref{lem:forward-tangent-geometry} gives $\E_j\Tr(\widehat A_hU_j)\le\zeta_{\rm data}(K)$.

\emph{Step 3: resets, summation and decoding.} A reset with probability $\gamma$ leaves the comparison state at least $(1-\gamma)$ times the state before it. By operator monotonicity of the logarithm, each reset therefore adds at most $-\log(1-\gamma)$ to the relative entropy. Adding the $N+1$ resets to the drifts of the $N$ copies proves~\eqref{eq:finite-fano-drift}.

For decoding we use three facts.
\begin{itemize}
\item In the flat comparison with an independent label, any decoder succeeds with probability $e^{-H}$, since the label is uniform over $e^H=2A_0L$ values.
\item A label's likelihood ratio against the flat law is a nonnegative martingale. By Doob's inequality it reaches $D_*$ with flat probability at most $D_*^{-1}$, and hence with probability at most $e=D_*^{-1}+(N+1)\gamma$ in the reset comparison.
\item The true and stopped processes agree until the first threshold is reached. By Lemma~\ref{lem:sign-address-cap}, the global address threshold is reached with probability at most $\frac{A_0u}{2\log2-1}+\sqrt{u/2}$.
\end{itemize}
Binary data processing, as in step~(c) of Proposition~\ref{prop:forward-edge-master}, turns the first two facts into bounds for the stopped process. Its success probability is at most $(D_N+\log2)/H$, and its crossing probability is at most $(D_N+\log2)/\log(1/e)$. Together with the third fact, this proves~\eqref{eq:finite-fano-decode}.
\end{proof}

\subsection{Proof of the Pauli rate}

\begin{proof}[Proof of Theorem~\ref{thm:sharp-persistent-pauli}]
\emph{Parameters.} Let $s=3^{-w}$ and $\theta=3\epsilon$. Since $w\le\log_2n+1$, we have $s\ge n^{-\log_23}/3$. We use the address-sign packing with
\[
\begin{aligned}
 &b\ge72c+66 &&\text{address pools (an integer)},\\
 &d=\lfloor n/(2b)\rfloor &&\text{qubits per pool},\\
 &m=\lfloor n^{3/4}\rfloor &&\text{data qubits},\\
 &v=w-b &&\text{data weight},
\end{aligned}
\]
and an even transport exponent $p\in[m,m+2]$. For $n\ge2^{b+1}$ we have $v\ge1$, and for large $n$ the pools and the data register fit in $n$ qubits. The packing entropy is
\[
 H=\log(2A_0L)=\bigl(\tfrac34+o(1)\bigr)\log M=\Theta(\log^2n),
\]
because $\log L=v\log m+O(v)$ dominates $\log(2A_0)=O(b\log n)$. In particular $\log L=(1-o(1))H$.

Each witness $\rho_{a,j,z}$ has exactly one nonzero weight-$w$ Pauli mean, equal to $\pm\theta$ with $\theta>2\epsilon$. Any estimator satisfying~\eqref{eq:estimation-goal} therefore identifies $(a,j,z)$ with probability at least $2/3$. We show that this is impossible when
\begin{equation}
 N\theta^2\le c_2\frac Hs,\qquad c_2=c_*3^{-b},
 \label{eq:pauli-contradiction}
\end{equation}
with $c_*=10^{-4}$. This gives, for large $n$,
\[
 N^*\ge\frac{c_2H}{s\theta^2}\ge\frac{c_2}{12}\cdot\frac{3^w\log M}{\epsilon^2},
\]
so the theorem holds with $c_1=c_2/12$. The argument splits into two precision regimes.

\emph{Regime 1: $\theta\ge n^{-5(c+1)}$.} Apply Theorem~\ref{thm:forward-tangent-fano} with
\[
 D_*=e^{H/16},\qquad\gamma=e^{-H/8}.
\]
Under~\eqref{eq:pauli-contradiction} the number of copies is polynomial in $n$,
\[
 N\le\frac{c_2H}{s\theta^2}\le n^{\log_23+10c+11},
\]
while $H=\Theta(\log^2n)$. So any factor $e^{-\Omega(H)}$ beats any polynomial in $n$. We compare each term of~\eqref{eq:finite-fano-drift} with $N\theta^2s$.
\begin{itemize}
\item \emph{Resets.} The terms $(N+1)[-\log(1-\gamma)]\le2(N+1)\gamma$ and $4(N+1)\gamma\cdot N\theta^2$ are polynomials times $e^{-H/8}$, hence $o(1)$.
\item \emph{Linear charge.} This term is $N\theta^2$ times
\[
 \frac{2KD_*}{\theta\sqrt{\lambda L}}=\frac{2K^{3/2}e^{H/8}}{\theta\sqrt L}.
\]
Since $\log L=(1-o(1))H$, this is a polynomial in $n$ times $e^{-(3/8-o(1))H}$, which is $o(s)$.
\item \emph{Transport.} For large $n$ we have $(2\cdot4^m+1)^{1/p}\le12$ and $p/d\le4bn^{-1/4}$. Together with
\[
 N\theta\le\frac{c_2H}{s\theta}\le3c_2Hn^{\log_23+5(c+1)},
\]
this gives
\[
\begin{aligned}
 2K^3\Delta_1
 &\le C'K^4\,N\theta\,(4b)^{b/2}n^{-b/8}\\
 &\le3C'c_0^4\,c_2H\,(4b)^{b/2}\,n^{4c+\log_23+5(c+1)-b/8}.
\end{aligned}
\]
Since $b/8\ge9c+8.25>9c+5+2\log_23$, this is $o(s)$.
\item \emph{Profile.} Apply the moment bound of Lemma~\ref{lem:pauli-rank} (Appendix~\ref{app:pauli-moments}) on the $m$ data qubits at weight $v$, with an integer $h$ satisfying $2h\ge v$:
\[
 \zeta_{\rm data}(K)\le3^{-v}K^{v/(2h)}\,\frac{(m+\sqrt{8mh})^v}{m(m-1)\cdots(m-v+1)}.
\]
Take $h=\lceil w^4\rceil$. The logarithm of the factor after $3^{-v}$ is then at most
\[
 \frac{v\log K}{2h}+v\sqrt{\frac{8h}m}+\frac{v^2}{m-v}=o(1).
\]
Hence $\zeta_{\rm data}(K)\le(1+o(1))3^{-v}=(1+o(1))3^bs$.
\end{itemize}
Adding up, the drift is
\[
 D_N\le(1+o(1))3^bN\theta^2s+o(1)\le2c_*H+o(1).
\]
The crossing terms are also small. Both $u=CN\theta^2KD_*/L$ and $A_0u$ are polynomials times $e^{-(15/16-o(1))H}$, hence $o(1)$, and $\log(1/e)\ge(\frac1{16}-o(1))H$. By~\eqref{eq:finite-fano-decode}, the success probability is at most
\[
 (2c_*H+1)\,\frac{1+17}H+o(1)\le36c_*+o(1),
\]
which is below $2/3$ for large $n$.

\emph{Regime 2: $0<\theta<n^{-5(c+1)}$.} When $\theta$ is this small, the factors $1/\theta$ in the linear and transport terms of Regime~1 are no longer harmless. We therefore group copies and use the grouped estimate, Theorem~\ref{thm:sign-grouped-drift}, with the same $m$, $p$, $d$, $b$ and
\[
 q=\lceil n^{2c+1}\rceil,\qquad r=K^2,\qquad D_*=e^{H/4}.
\]
Its hypotheses hold, since both
\[
 q\theta\le2n^{-3c-4}
 \qquad\text{and}\qquad
 pq\theta^2\le2(n^{3/4}+2)\,n^{-8c-9}
\]
tend to zero, so $q\le\lfloor1/(p\theta^2)\rfloor$. We check the terms of~\eqref{eq:grouped-drift-bound}.
\begin{itemize}
\item \emph{Grouping errors.} As $n\to\infty$,
\[
\begin{gathered}
 qd^{-b/2}\to0,\\
 \frac{rv^3}{qm}\le\frac{c_0^2n^{2c}w^3}{n^{2c+1}\lfloor n^{3/4}\rfloor}\to0,\\
 q^3\theta^2\le8n^{-4c-7}=o(s).
\end{gathered}
\]
\item \emph{Transport.} Here $|\mathcal F|^{1/p}=(2q^24^m+1)^{1/p}=O(1)$ and $1+N'\theta^2\le1+2c_2H/s$. Hence $K^2\sqrt r\,q\,\Delta(2q^24^m+1)$ is at most a constant times
\[
 n^{6c+1+9/8+\log_23-b/8}\log^2n,
\]
which is $o(s)$ because $b/8>6c+2.13+2\log_23$.
\item \emph{Profile.} For large $n$ we have $m\ge12v^3$, so Lemma~\ref{lem:time-pauli-receiving} gives
\[
 \mathcal R^{(q)}_{m,v}(r)\le(300+o(1))\,3^{-v}=(300+o(1))\,3^bs.
\]
\end{itemize}
Since $N'\theta^2\le N\theta^2+q\theta^2$ and $q\theta^2=o(1)$, these bounds combine to
\[
 D_{\rm stop}\le600(1+o(1))\,3^bN\theta^2s+o(1)\le601c_*H
\]
for large $n$. The crossing terms are $o(1)$ as before, now with $\log D_*=H/4$. By~\eqref{eq:receiving-fano-decode}, the success probability is at most
\[
 \frac{5(601c_*H+\log2)}H+o(1)\le3005c_*+o(1),
\]
which is below $2/3$.

Both regimes contradict the success requirement under~\eqref{eq:pauli-contradiction}. This proves the lower bound for all $n\ge n_0(c,c_0)$.

\emph{Upper bound.} Take $K=1$, and measure every qubit of every copy in an independent, uniformly random basis $X$, $Y$ or $Z$. For a weight-$w$ Pauli $P$ and outcomes $y_i\in\{\pm1\}$, define
\[
 X_P=\begin{cases}
 3^w\prod_{i\in\supp P}y_i, & \text{if the bases on }\supp P\text{ match }P,\\
 0, & \text{otherwise.}
 \end{cases}
\]
The bases match with probability $3^{-w}$, so $X_P$ is unbiased, $\E X_P=\Tr(\rho P)$. It also satisfies $|X_P|\le3^w$ and $\E X_P^2=3^w$. For the mean $\bar X_P$ of $N$ independent copies, Bernstein's inequality gives
\[
\begin{aligned}
 \Pr\bigl\{|\bar X_P-\Tr(\rho P)|\ge\epsilon\bigr\}
 &\le2\exp\Bigl(-\frac{N\epsilon^2}{2\cdot3^w+\frac23(3^w+1)\epsilon}\Bigr)\\
 &\le2\exp\Bigl(-\frac{N\epsilon^2}{\frac{13}6\,3^w}\Bigr).
\end{aligned}
\]
The second step uses $\epsilon\le1/6$ and $w\ge1$, which give $\frac23(3^w+1)\epsilon\le\frac4{27}3^w\le\frac16\,3^w$. A union bound over the $M$ strings succeeds with probability $2/3$ when
\[
 N\ge\frac{13}6\cdot\frac{3^w\log(6M)}{\epsilon^2}.
\]
This is the classical-shadow protocol of~\cite{hkp2020}.
\end{proof}

\begin{proof}[Proof of Corollary~\ref{cor:forward-other-weights}]
\emph{Logarithmic weights.} For $1\le w\le C\log n$ we repeat the proof above with the same choices of $m$, $p$ and $q$, and split the precision regimes at $\theta=n^{-5(c+C+1)}$. Since $3^w\le n^{C\log3}$, every polynomial degree in the proof depends only on $(c,c_0,C)$, and $q^3\theta^2=o(3^{-w})$ in the small-$\theta$ regime. Fix $b$ large enough for these degrees, and a constant $w_0>10b$. For $w_0\le w\le C\log n$,
\[
 \log L\ge\tfrac23(w-b)\log n\ge\tfrac34H,
\]
which dominates every fixed multiple of $\log n$ in the reset and threshold estimates. Taking $h=\lceil(1+\log n)^3\rceil$ in Lemma~\ref{lem:pauli-rank} gives $\zeta_{\rm data}(K)=O(3^{-v})$ uniformly, and the argument goes through.

\emph{Bounded weights.} For $1\le w<w_0$ we use the single-word packing without addresses, that is, the $2M$ states $(I\pm\theta P)/2^n$. Its entropy is $\log(2M)$, and one copy of any state in the family has relative entropy at most $\theta^2$ to the maximally mixed state. By data processing, the information that $N$ copies and any register carry about the label is at most $N\theta^2$. Fano's inequality then gives
\[
 N=\Omega\Bigl(\frac{\log M}{\epsilon^2}\Bigr)=\Omega_{w_0}\Bigl(\frac{3^w\log M}{\epsilon^2}\Bigr).
\]

\emph{Full weight.} For $w=n$, take $K=1$ and measure each copy in a uniformly random stabilizer basis, that is, a uniformly random Clifford rotation of the computational basis. The Clifford group acts transitively on the $4^n-1$ nonidentity Paulis up to sign, and the measured stabilizer group has $2^n-1$ nonidentity elements. So a fixed nonidentity $P$ lies, up to sign, in the measured group with probability
\[
 \frac{2^n-1}{4^n-1}=\frac1{2^n+1}.
\]
Output $(2^n+1)$ times the observed eigenvalue of $P$ when $P$ is stabilized, and $0$ otherwise. This is an unbiased estimator of $\Tr(\rho P)$ with magnitude and second moment $2^n+1$. Bernstein's inequality and a union bound over the $3^n$ weight-$n$ Paulis give $O(2^n\log M/\epsilon^2)$ copies, which is exponentially below $3^n\log M/\epsilon^2$.
\end{proof}

\section{Proofs for Majorana observables}
\label{sec:universal-pair-overlap}
This section proves the spectral bounds for fermionic reduced density matrices (Theorems~\ref{thm:universal-pair-overlap} and~\ref{thm:universal-quartic-rank}) and Theorem~\ref{thm:full-cross-memory}. The proof has four steps:
\begin{enumerate}
\item a terminal bound from a deletion graph (Lemma~\ref{lem:deletion-graph});
\item a per-copy drift that only sees a receiving space of rank $K^2$ (Theorem~\ref{thm:compressed-log});
\item a reduction of that drift to the four-particle reduced density matrix, or 4-RDM (Lemma~\ref{lem:majorana-twirl});
\item a bound on the 4-RDM itself (Sections~\ref{subsec:wedge-transfer} and~\ref{subsec:mixed-cubic-proof}).
\end{enumerate}

\subsection{The mode-deletion graph and the reverse drift}
\label{subsec:deletion-and-compressed-log}
The Pauli proof used Proposition~\ref{prop:forward-edge-master} in the forward orientation, against a flat reference. Disjoint quadratic Majorana pairs commute, and this allows a different geometry: a two-layer \emph{deletion graph}, used in the \emph{reverse} orientation, from each base $u$ to its one-edge extensions $v$.

\begin{lemma}[Terminal bound on a deletion graph]
\label{lem:deletion-graph}
Consider a finite bipartite graph between base labels $u\in\mathcal U$, each of degree $b$, and extension labels $v\in\mathcal V$, each of degree $d$. Suppose one decoder identifies every label in $\mathcal U\cup\mathcal V$ with error probability at most $\delta<1/2$. Then the terminal transcript laws satisfy
\begin{equation}
 \frac1{|E|}\sum_{u\sim v}D(P_u\|P_v)\ge(1-\delta)\log\frac d\delta-h_2(\delta).
 \label{eq:deletion-endpoint}
\end{equation}
At $\delta=1/3$ the right side is at least $\frac23\log d$.
\end{lemma}

\begin{proof}
Let $E_u$ be the event that the decoder outputs $u$, and put
\[
 p_u=P_u(E_u)\ge1-\delta,\qquad a_{u,v}=P_v(E_u).
\]
For each edge,
\[
\begin{aligned}
 D(P_u\|P_v)
 &\overset{\text{(a)}}{\ge}p_u\log\frac{p_u}{a_{u,v}}+(1-p_u)\log\frac{1-p_u}{1-a_{u,v}}\\
 &\overset{\text{(b)}}{\ge}p_u\log\frac1{a_{u,v}}-h_2(p_u)\\
 &\overset{\text{(c)}}{\ge}(1-\delta)\log\frac1{a_{u,v}}-h_2(\delta).
\end{aligned}
\]
Step~(a) is data processing under the binary test $E_u$. Step~(b) drops the nonnegative term $-(1-p_u)\log(1-a_{u,v})$. Step~(c) uses $p_u\ge1-\delta$ and the fact that $h_2$ decreases on $[1/2,1]$.

It remains to show that the $a_{u,v}$ are small on average. Fix an extension $v$. The events $E_u$ for its $d$ neighbors are disjoint wrong outputs under $P_v$, so
\[
 \sum_{u\sim v}a_{u,v}\le\delta.
\]
There are $|E|=d|\mathcal V|$ edges, so the average of $a_{u,v}$ over edges is at most $\delta/d$. Jensen's inequality for the convex function $-\log$ then gives
\[
 \frac1{|E|}\sum_{u\sim v}\log\frac1{a_{u,v}}\ge\log\frac d\delta,
\]
which proves~\eqref{eq:deletion-endpoint}. At $\delta=1/3$ the right side of~\eqref{eq:deletion-endpoint} is $\frac23\log d$ plus $\frac23\log3-h_2(\frac13)\approx0.732-0.637>0$.
\end{proof}

The reverse orientation is useful because all extensions of one base share the first argument of the divergence. Fix a base state
\[
 \rho_u=\gamma_u\otimes\tau_r,
\]
where $\gamma_u$ lives on the occupied modes and $\tau_r=I/D$ is maximally mixed on the $2r$ free modes. Every neighbor has the form
\[
 \rho_v=\gamma_u\otimes\tau_r(I+\theta G_{u,v}),
\]
with $G_{u,v}$ a cross observable on the free modes. We absorb the preparation of $\gamma_u$ into the instrument. This leaves channels $\mathcal N_0$ (source $\tau_r$) and $\mathcal N_j$ (source $\tau_r(I+\theta G_j)$) that act on a common register state. The next theorem bounds the reverse drift of such a pair, with no condition on that register.

\begin{theorem}[Matrix-logarithm drift at rank $K^2$]
\label{thm:compressed-log}
Let $\mathcal N_0,\mathcal N_j$ be the channels, to the next record and register, of one instrument with input and output register dimensions at most $K$, fed with the sources $I_D/D$ and $(I_D+\theta G_j)/D$, $0<\theta<1$. For every positive semidefinite register matrix $A$ and positive definite tests $T_j$ on the output,
\begin{equation}
 \sum_jp_j\Tr\Bigl(A\bigl[\mathcal N_0^*(\log T_j)-\log(\mathcal N_j^*T_j)\bigr]\Bigr)
 \le\frac{\theta^2\mathcal R_p(K^2)}{2(1-\theta)}\Tr A.
 \label{eq:compressed-log}
\end{equation}
Consequently, for any $N$-copy adaptive protocol with a persistent register of dimension $K$ and label-independent initialization, the transcript laws satisfy
\begin{equation}
 \sum_jp_jD(P_0\|P_j)\le\frac{N\theta^2}{2(1-\theta)}\mathcal R_p(K^2).
 \label{eq:compressed-log-sequential}
\end{equation}
\end{theorem}

\begin{proof}
\emph{Step 1: operator Jensen.} Refine the instrument to one Kraus operator $M_a$ per outcome $a$; this only adds classical information to the outputs. Diagonalize each block of the test,
\[
 T_{j,a}=\sum_it_{a,i}\ket{v_{a,i}}\bra{v_{a,i}},
\]
and let $E_{0,a,i}$ and $E_{j,a,i}$ be the register effects obtained by pulling $\ket a\bra a\otimes\ket{v_{a,i}}\bra{v_{a,i}}$ back through $\mathcal N_0^*$ and $\mathcal N_j^*$. Each family sums to $I$. Because $(1-\theta)I\preceq I+\theta G_j\preceq(1+\theta)I$, the two families are also comparable:
\[
 (1-\theta)E_{0,a,i}\preceq E_{j,a,i}\preceq(1+\theta)E_{0,a,i}.
\]
We measure $E_j$ against $E_0$ through the ratio operators
\[
 R_{a,i}=E_{0,a,i}^{-1/2}\,E_{j,a,i}\,E_{0,a,i}^{-1/2},
\]
defined on the support of $E_{0,a,i}$. They satisfy $(1-\theta)\Pi\preceq R_{a,i}\preceq(1+\theta)\Pi$, where $\Pi$ is the support projection. Now apply the operator Jensen inequality for the operator convex function $-\log$, with weights $C_{a,i}=E_{0,a,i}^{1/2}$ (which satisfy $\sum_{a,i}C_{a,i}^*C_{a,i}=I$) and arguments $t_{a,i}R_{a,i}$:
\begin{equation}
\begin{aligned}
 \mathcal N_0^*(\log T_j)-\log(\mathcal N_j^*T_j)
 &\overset{\text{(a)}}{=}\sum_{a,i}\log t_{a,i}\,E_{0,a,i}-\log\Bigl(\sum_{a,i}C_{a,i}^*\,t_{a,i}R_{a,i}\,C_{a,i}\Bigr)\\
 &\overset{\text{(b)}}{\preceq}\sum_{a,i}\log t_{a,i}\,E_{0,a,i}-\sum_{a,i}C_{a,i}^*\log\bigl(t_{a,i}R_{a,i}\bigr)C_{a,i}\\
 &\overset{\text{(c)}}{=}-\sum_{a,i}E_{0,a,i}^{1/2}\log(R_{a,i})\,E_{0,a,i}^{1/2}.
\end{aligned}
\label{eq:compressed-jensen}
\end{equation}
Step~(a) writes both terms through the effects, using $\mathcal N_j^*T_j=\sum_{a,i}t_{a,i}E_{j,a,i}$. Step~(b) is operator Jensen. In step~(c), $\log(t_{a,i}R_{a,i})=\log t_{a,i}\,\Pi+\log R_{a,i}$, and the terms with $\log t_{a,i}$ cancel. This cancellation is why the bound does not depend on the tests.

\emph{Step 2: quadratic expansion.} For $|x|\le\theta$ we have the scalar inequality
\[
 -\log(1+x)\le-x+\frac{x^2}{2(1-\theta)}.
\]
Indeed, the difference of the two sides vanishes at $x=0$, decreases for $x>0$ and increases for $x<0$. Applying it to $R_{a,i}-\Pi$ by functional calculus gives
\[
\begin{aligned}
 -\sum_{a,i}E_{0,a,i}^{1/2}\log(R_{a,i})E_{0,a,i}^{1/2}
 \preceq{}&-\sum_{a,i}(E_{j,a,i}-E_{0,a,i})\\
 &+\frac1{2(1-\theta)}\sum_{a,i}(E_{j,a,i}-E_{0,a,i})\,E_{0,a,i}^+\,(E_{j,a,i}-E_{0,a,i}).
\end{aligned}
\]
The linear sum vanishes because both families of effects sum to $I$. For the quadratic term, reshape $\bra{v_{a,i}}M_a$ into a matrix $W_{a,i}:\mathbb C^D\to\mathbb C^{K_{\rm in}}$. Then
\[
\begin{aligned}
 E_{0,a,i}&=\frac1D\,W_{a,i}W_{a,i}^*,\\
 E_{j,a,i}-E_{0,a,i}&=\frac\theta D\,W_{a,i}G_j^{\mathsf T}W_{a,i}^*,
\end{aligned}
\]
and hence, dropping the indices $a,i$ on the left,
\[
 (E_j-E_0)E_0^+(E_j-E_0)=\frac{\theta^2}D\,W_{a,i}G_j^{\mathsf T}\Pi_{a,i}G_j^{\mathsf T}W_{a,i}^*.
\]
Here $\Pi_{a,i}=W_{a,i}^*(W_{a,i}W_{a,i}^*)^+W_{a,i}$ projects onto the row space of $W_{a,i}$ in the source space.

\emph{Step 3: a receiving space of rank $K^2$.} The projection $\Pi_{a,i}$ depends on $j$ through the test vector $v_{a,i}$, so we enlarge it to one that does not. Since $W_{a,i}$ is linear in $\bra{v_{a,i}}$, its row space lies in the span $\Pi_a$ of the row spaces of $W_{a,e_l}$, for a fixed orthonormal basis $\{e_l\}$ of the output register. Each $W_{a,e_l}$ has at most $K_{\rm in}$ rows, so
\[
 \Pi_{a,i}\preceq\Pi_a,\qquad\rank\Pi_a\le K_{\rm in}K_{\rm out}\le K^2.
\]
The positive matrix
\[
 P_a(A):=\sum_iW_{a,i}^*AW_{a,i}
\]
does not depend on the basis $\{v_{a,i}\}$ and is supported in $\Pi_a$. Its total weight is $\sum_a\Tr P_a(A)/D=\sum_{a,i}\Tr(AE_{0,a,i})=\Tr A$. Pairing the quadratic term with $A$ and averaging over $j$ gives at most
\[
\begin{aligned}
 &\frac{\theta^2}{2(1-\theta)}\sum_a\frac{\Tr P_a(A)}D\cdot\sum_jp_j\,\frac{\Tr\bigl(P_a(A)\,G_j^{\mathsf T}\Pi_aG_j^{\mathsf T}\bigr)}{\Tr P_a(A)}\\
 &\qquad\le\frac{\theta^2}{2(1-\theta)}\,\mathcal R_p(K^2)\,\Tr A.
\end{aligned}
\]
The last step holds because, for each unit vector $u$ in the range of $\Pi_a$,
\[
 \sum_jp_j\langle u,G_j^{\mathsf T}\Pi_aG_j^{\mathsf T}u\rangle=\sum_jp_j\|\Pi_aG_j^{\mathsf T}u\|^2\le\mathcal R_p(K^2),
\]
where we used that complex conjugation gives the transposed family the same receiving profile. This proves~\eqref{eq:compressed-log}.

\emph{Step 4: summing over rounds.} We use the variational formula for classical laws~\cite{berta-variational},
\[
 D(P_0\|P_j)=\sup_{t>0}\Bigl\{\sum_hP_0(h)\log t(h)+1-\sum_hP_j(h)t(h)\Bigr\},
\]
which is attained at $t=P_0/P_j$. Fix positive terminal scores $t_j(h)$ and pull them back through the protocol:
\[
 T_{j,N}=t_j(h)\,I,\qquad T_{j,s}=\mathcal N_{j,h}^*(T_{j,s+1})\quad\text{at each record $h$ of length $s$.}
\]
These tests stay positive since $\mathcal N_j^*(I)=I$. Let $A_{s,h}$ be the subnormalized register of the flat process at record $h$, so that $\Tr(A_{s,h}\mathcal N_0^*Y)$ summed over the next outcome equals $\Tr(A_{s+1}Y)$. Then
\begin{multline*}
 \sum_hP_0(h)\log t_j(h)+1-\sum_hP_j(h)t_j(h)\\
 \overset{\text{(a)}}{=}\sum_{s=0}^{N-1}\sum_h\Tr\Bigl(A_{s,h}\bigl[\mathcal N_0^*(\log T_{j,s+1})-\log(\mathcal N_j^*T_{j,s+1})\bigr]\Bigr)\\
 +\Tr\bigl(A_0\bigl[\log T_{j,0}+I-T_{j,0}\bigr]\bigr).
\end{multline*}
Step~(a) telescopes $\Tr(A_s\log T_{j,s})$ along the flat process, and uses $\sum_hP_j(h)t_j(h)=\Tr(A_0T_{j,0})$, which holds because the initial register does not depend on the label. The last term is nonpositive because $\log x+1-x\le0$. Now average over $j$ and apply~\eqref{eq:compressed-log} at each record. Since $\sum_s\sum_h\Tr A_{s,h}=N$, taking the supremum over the scores gives~\eqref{eq:compressed-log-sequential}.
\end{proof}

\subsection{From the receiving profile to the 4-RDM}
\label{subsec:twirl}
We now reduce the receiving profile of the cross family on the $N=2r$ free modes to the 4-RDM. We use the following notation.
\begin{itemize}
\item $c_1,\ldots,c_{2N}$ are the Majorana operators of the $N$ modes, and $c_{\mathcal S}$ is the ordered product over a set $\mathcal S$ with $|\mathcal S|=4$.
\item $\mathcal Q\cong\mathbb C^{\binom{2N}4}$ is the coefficient space of quartic Majorana operators $X_x=\sum_{\mathcal S}x_{\mathcal S}c_{\mathcal S}$, with the standard inner product.
\item For a sorted 4-tuple $I$ of modes, $a_I$ is the product of the four annihilators
\[
 a_i=\tfrac12(c_{2i-1}+ic_{2i}),\qquad i\in I.
\]
\end{itemize}
Expanding $a_I$ gives $16$ Majorana words with coefficients of modulus $1/16$. So the coefficient vector of $4a_I$ is a unit vector, and vectors for different $I$ are orthogonal because their words use different modes. Let $Q$ be the orthogonal projection of $\mathcal Q$ onto the span of these vectors.

\begin{lemma}[Rank-preserving twirl]
\label{lem:majorana-twirl}
Let $B_4(\psi)_{\mathcal S,\mathcal S'}=\langle c_{\mathcal S}\psi,c_{\mathcal S'}\psi\rangle$ be the Gram matrix of quartic responses, and put
\[
 F_N(k)=\sup_{\|\psi\|=1}s_k\bigl(B_4(\psi)\bigr).
\]
Let $A_N(k)$ be the supremum of $s_k(\Gamma_4(\rho))$ over states $\rho$ of fixed particle number. Then
\begin{equation}
 F_N(k)\le16\,\alpha_N^{-2}A_N(k),
 \label{eq:twirl-reduction-general}
\end{equation}
where
\[
 \alpha_N=\frac{\binom N4}{\binom{2N}4}=\frac{(N-1)(N-2)(N-3)}{2(2N-1)(2N-2)(2N-3)}\ge\frac1{26}\qquad(N\ge8).
\]
Consequently, for the cross family on $r$ free modes per subsystem, with $N=2r\ge8$ and $M_r=r^2(2r-1)^2$ observables,
\begin{equation}
 \mathcal R_{{\rm cross},r}(k)\le\frac{16\,\alpha_N^{-2}A_N(k)}{M_r}\le\frac{16\cdot26^2\,A_N(k)}{r^2(2r-1)^2}.
 \label{eq:twirl-reduction}
\end{equation}
\end{lemma}

\begin{proof}
\emph{The group average.} Let $G$ be the group of signed permutations of the Majorana operators, $c_s\mapsto\epsilon_sc_{\pi(s)}$. Each $g\in G$ preserves the anticommutation relations, so it extends to an automorphism of the full Clifford algebra. That algebra is a full matrix algebra on Fock space, so the automorphism is inner (Skolem--Noether): it is implemented by a unitary $U_g$. On $\mathcal Q$, $g$ acts by a signed permutation matrix $R_g$, with
\[
 U_gX_xU_g^*=X_{R_gx}.
\]
Put $Q_g=R_gQR_g^*$, and let $\bar Q=\E_gQ_g$ be the average over the finite group. It commutes with every $R_g$, and this pins it down:
\begin{itemize}
\item the sign changes act diagonally on the basis $\{c_{\mathcal S}\}$ with distinct characters $\epsilon\mapsto\prod_{s\in\mathcal S}\epsilon_s$, so $\bar Q$ is diagonal;
\item the permutations act transitively on 4-sets, so its diagonal is constant.
\end{itemize}
Taking traces, $\bar Q=\alpha_NI$ with $\alpha_N=\Tr Q/\binom{2N}4=\binom N4/\binom{2N}4$. Each factor $(N-l)/(2N-l)$ of $\alpha_N$ increases with $N$, and at $N=8$,
\[
 \alpha_8=\frac{7\cdot6\cdot5}{2\cdot15\cdot14\cdot13}=\frac1{26}.
\]

\emph{Vector Jensen.} Let $T_\psi:\mathcal Q\to\mathcal H$ be the response map $T_\psi x=X_x\psi$, so that $B_4(\psi)=T_\psi^*T_\psi$. Since $\bar Q=\alpha_NI$, we can write $T_\psi=\alpha_N^{-1}\E_gT_\psi Q_g$. The map $Y\mapsto Y^*Y$ is operator convex, so
\[
 B_4(\psi)=\alpha_N^{-2}\Bigl(\E_gT_\psi Q_g\Bigr)^*\Bigl(\E_gT_\psi Q_g\Bigr)
 \preceq\alpha_N^{-2}\,\E_g\,Q_gB_4(\psi)Q_g.
\]
For a projection $\Pi$ of rank $k$, $Q_g\Pi Q_g$ is a positive contraction of trace at most $k$, supported in the range of $Q_g$. Ky Fan's maximum principle therefore gives
\[
\begin{aligned}
 \Tr\bigl(\Pi B_4(\psi)\bigr)
 &\le\alpha_N^{-2}\,\E_g\Tr\bigl((Q_g\Pi Q_g)\,Q_gB_4(\psi)Q_g\bigr)\\
 &\le\alpha_N^{-2}\,\E_g\,s_k\bigl(Q_gB_4(\psi)Q_g\bigr).
\end{aligned}
\]
Taking the supremum over $\Pi$ bounds $s_k(B_4(\psi))$.

\emph{Identification with the 4-RDM.} The range of $Q_g$ has the orthonormal basis $R_g(4a_I)$. In this basis, with $\psi_g=U_g^*\psi$, the compression $Q_gB_4(\psi)Q_g$ has entries
\[
\begin{aligned}
 \bigl\langle X_{R_g4a_I}\psi,X_{R_g4a_J}\psi\bigr\rangle
 &=16\,\bigl\langle U_ga_IU_g^*\psi,U_ga_JU_g^*\psi\bigr\rangle\\
 &=16\,\langle a_I\psi_g,a_J\psi_g\rangle,
\end{aligned}
\]
which is $16\,\Gamma_4(\psi_g)$ up to transposition. The operators $a_J^*a_I$ conserve particle number, so $\Gamma_4(\psi_g)=\sum_\ell w_\ell\Gamma_4(\rho_\ell)$, where the $\rho_\ell$ are the fixed-number states obtained by projecting $\psi_g$ onto number sectors and the weights $w_\ell$ sum to one. Since $s_k$ is convex, $s_k(Q_gB_4(\psi)Q_g)\le16A_N(k)$, which proves~\eqref{eq:twirl-reduction-general}.

\emph{The cross family.} After the Jordan--Wigner embedding of both subsystems, each cross observable~\eqref{eq:cross-family-def} on the free modes is, up to a phase, a quartic Majorana word, and distinct observables give distinct words. For a projection $\Pi$ of rank $k$ and a unit vector $\psi$ in its range,
\[
 \sum_j\|\Pi G_j\psi\|^2\le\sum_{\mathcal S}\|\Pi c_{\mathcal S}\psi\|^2=\Tr\bigl(\Pi T_\psi T_\psi^*\bigr)\le s_k\bigl(B_4(\psi)\bigr).
\]
Dividing by $M_r$ gives~\eqref{eq:twirl-reduction}. The averages over $g$ are only a device of the proof; the protocol performs none of these unitaries.
\end{proof}

\subsection{Wedge decomposition and the one-high-pair transfer}
\label{subsec:wedge-transfer}
Lemma~\ref{lem:majorana-twirl} reduces the Majorana bound to the top eigenvalues $s_k(\Gamma_4(\rho))$ of the 4-RDM of an $\ell$-particle state on $N$ modes. We bound these through pairs. For a pair vector $u\in W:=\Lambda^2\mathbb C^N$, let $U$ be its skew coefficient matrix ($U_{ij}=u_{ij}$ for $i<j$), and let
\[
 A_u=\sum_{i<j}\overline{u_{ij}}\,a_ja_i
\]
be its pair annihilator. For a pair subspace $H$ with orthonormal basis $\{u_a\}$, set
\[
 S_H:=\sum_aU_aU_a^*,\qquad\eta(H):=\|S_H\|_{\rm op}.
\]
The overlap $\eta(H)$ measures how much the pairs in $H$ share modes. Parekh's quadratic bound~\cite[Eq.~(4.5)]{parekh}, applied to the rank-$r_H$ pair projection onto $H$, controls the pair-number operator:
\[
 Z_H:=\sum_aA_{u_a}^*A_{u_a}\preceq\Bigl(\frac N2+2r_H\Bigr)I\qquad\text{on Fock space.}
\]
Two consequences follow. First, $\Tr(\Gamma_2(\rho)-2I)_+\le N/2$. Second, the high-pair subspace $H=\operatorname{ran}\mathbf 1_{(t,\infty)}(\Gamma_2(\rho))$ at a threshold $t\ge4$ is small:
\[
 r_H\le\frac N{2(t-2)}\le\frac N4.
\]

\begin{lemma}[One-high-pair wedge transfer]
\label{lem:one-high-transfer}
Fix an $\ell$-particle state $\rho$ on $N\ge4$ modes, let $H=\operatorname{ran}\mathbf 1_{(t,\infty)}(\Gamma_2(\rho))$ for some $t\ge4$, and suppose $\eta(H)\le\eta_0<1/2$. With $g=1-2\eta_0$,
\begin{equation}
 s_k\bigl(\Gamma_4(\rho)\bigr)\le\frac{3N^2}g+\Bigl(\frac{15t}{4g}+\frac{3(1+3t)}4\Bigr)Nk.
 \label{eq:one-high-transfer}
\end{equation}
\end{lemma}

\begin{proof}
We first bound the 4-RDM in a single direction, then build a well-conditioned map from pair products to quartic vectors, and then split the quartic vectors into three pieces. If $\ell<4$ then $\Gamma_4(\rho)=0$, so assume $\ell\ge4$. For a mixed state, work with a purification.

\emph{Step 1: a canonical envelope.} For a three-particle vector $h\in\Lambda^3\mathbb C^N$, normal ordering of $\{A_h,A_h^*\}$ by the anticommutation relations cancels the degree-six terms. One, two and three contractions give the two-body, one-body and scalar terms:
\[
 \{A_h,A_h^*\}=\|h\|^2I-d\Gamma_1\bigl(\Gamma_1(\ket h\bra h)\bigr)+d\Gamma_2\bigl(\Gamma_2(\ket h\bra h)\bigr),
\]
where $d\Gamma_q(C)=\sum_{I,J}C_{I,J}a_I^*a_J$. For a four-particle vector $f$, put $h_i=\iota_{e_i}f$. Counting the removed index gives the four identities
\[
\begin{aligned}
 \sum_ia_iA_{h_i}&=-4A_f, &\qquad \sum_i\|h_i\|^2&=4\|f\|^2,\\
 \sum_i\Gamma_1(h_i)&=3\Gamma_1(f), &\qquad \sum_i\Gamma_2(h_i)&=2\Gamma_2(f).
\end{aligned}
\]
Then
\begin{equation}
\begin{aligned}
 \langle f,\Gamma_4(\rho)f\rangle
 &=\frac1{16}\Bigl\|\sum_ia_iA_{h_i}\psi\Bigr\|^2\\
 &\overset{\text{(a)}}{\le}\frac{N-\ell+4}{16}\sum_i\|A_{h_i}\psi\|^2\\
 &\overset{\text{(b)}}{\le}\frac{N-\ell+4}{16}\Bigl[4\|f\|^2-3\Tr\bigl(\Gamma_1(f)\Gamma_1(\rho)\bigr)+2\Tr\bigl(\Gamma_2(f)\Gamma_2(\rho)\bigr)\Bigr].
\end{aligned}
 \label{eq:linear-canonical-envelope}
\end{equation}
Step~(a) uses that the row $(a_1,\ldots,a_N)$, acting into the $(\ell-4)$-particle space, has squared norm $N-\ell+4$. Step~(b) uses $\|A_h\psi\|^2\le\langle\psi,\{A_h,A_h^*\}\psi\rangle$, the anticommutator identity above, and the three sums.

\emph{Step 2: conditioning the wedge map.} Split $W=H\oplus L_0$ into high and low pairs, and consider the wedge map
\[
 T:\mathcal D:=\operatorname{Sym}^2H\oplus(H\otimes L_0)\longrightarrow\Lambda^4\mathbb C^N,\qquad T(u\otimes v)=u\wedge v,
\]
with range $\mathcal S$. On $H\otimes W$, the pair commutator gives the block Gram matrix
\[
 (T^*T)_{ab}=\delta_{ab}I_W+\ket{u_b}\bra{u_a}-d\Gamma_1(U_bU_a^*)\big|_W.
\]
We bound the last two blocks.
\begin{itemize}
\item The block matrix $(U_bU_a^*)_{ab}$ has norm at most $\eta(H)$, since
\[
 \Bigl|\sum_{a,b}\langle U_b^*x_a,U_a^*x_b\rangle\Bigr|\le\sum_{a,b}\|U_b^*x_a\|^2\le\eta(H)\sum_a\|x_a\|^2.
\]
The map $C\mapsto d\Gamma_1(C)|_W$ is completely positive and sends $I$ to $2I$, so the last block has norm at most $2\eta(H)\le2\eta_0$.
\item The middle block is the tensor flip. It is positive on $\operatorname{Sym}^2H$ and zero on $H\otimes L_0$.
\end{itemize}
Hence $T^*T\succeq gI_{\mathcal D}$. The left inverse $V_1=(T^*T)^{-1}T^*$, set to zero on $\mathcal S^\perp$, therefore satisfies $V_1V_1^*\preceq g^{-1}I$.

\emph{Step 3: three pieces.} Decompose $k$ orthonormal quartic vectors as
\[
 f_i=Th_i+Tl_i+z_i,
\]
where $V_1f_i=h_i\oplus l_i$ and $z_i=(I-P_{\mathcal S})f_i$. Then
\[
 \sum_i\bigl(\|h_i\|^2+\|l_i\|^2\bigr)\le\frac kg,\qquad\sum_i\|z_i\|^2\le k.
\]
We bound the response of each piece.
\begin{enumerate}
\item \emph{Low--low part.} Since $z_i\perp\operatorname{ran}T$, we have $A_{u_a}z_i=0$ for every $u_a\in H$. So $\Gamma_2(z_i)$ lives on $L_0$, where $\Gamma_2(\rho)\preceq tI$, and $\Tr(\Gamma_2(z_i)\Gamma_2(\rho))\le6t\|z_i\|^2$. Dropping the $\Gamma_1$ term in~\eqref{eq:linear-canonical-envelope} gives
\[
 \langle z_i,\Gamma_4(\rho)z_i\rangle\le\frac N{16}(4+12t)\|z_i\|^2=\frac{N(1+3t)}4\|z_i\|^2.
\]
\item \emph{High--high part.} Since $Z_H\preceq(N/2+2r_H)I\preceq NI$,
\[
 \sum_{a,b}\Tr\bigl[\rho\,(A_{u_a}A_{u_b})^*A_{u_a}A_{u_b}\bigr]=\Tr(\rho Z_H^2)\le N^2.
\]
The frame bound $V_1V_1^*\preceq g^{-1}I$ then bounds the total response of the $h_i$ by $N^2/g$. Here the trace over symmetric tensors equals the full tensor trace, because $T$ kills antisymmetric tensors.
\item \emph{High--low part.} The identity
\[
 \sum_aA_{u_a}A_{u_a}^*=Z_H+r_HI-d\Gamma_1(S_H)\preceq\tfrac54NI,
\]
together with $\Gamma_2(\rho)\preceq tI$ on $L_0$, gives $\|A_{Tc}\psi\|^2\le\frac{5Nt}4\|c\|^2$ for $c\in H\otimes L_0$: apply the low pair first, whose response is at most $t$. Summing with $\sum_i\|l_i\|^2\le k/g$ bounds the total by $\frac{5Ntk}{4g}$.
\end{enumerate}
Finally, apply $\|x+y+z\|^2\le3(\|x\|^2+\|y\|^2+\|z\|^2)$ to
\[
 A_{f_i}\psi=A_{Th_i}\psi+A_{Tl_i}\psi+A_{z_i}\psi
\]
and sum over $i$. This gives
\[
 s_k\bigl(\Gamma_4(\rho)\bigr)\le3\Bigl[\frac{N^2}g+\frac{5Ntk}{4g}+\frac{N(1+3t)k}4\Bigr],
\]
which is~\eqref{eq:one-high-transfer}.
\end{proof}

\subsection{The mixed cubic identity and the remaining proofs}
\label{subsec:mixed-cubic-proof}
To apply Lemma~\ref{lem:one-high-transfer} at the constant threshold $t=8$, we need the pair-overlap bound of Theorem~\ref{thm:universal-pair-overlap}, which we prove now. Fix a pair subspace $H$ with orthonormal basis $\{u_a\}$, skew matrices $\{U_a\}$ and overlap $\eta=\|\sum_aU_aU_a^*\|_{\rm op}$. For a unit mode vector $v\in\mathbb C^N$, define the one-mode contractions
\[
\begin{gathered}
 f_a:=-U_a\overline v,\qquad B_a:=A_{u_a},\\
 b_a:=a(f_a)=[B_a,a(v)^*],
\end{gathered}
\]
and their overlap matrix and weight
\[
 S_v:=\sum_af_af_a^*,\qquad\eta_v:=\Tr S_v=\langle\overline v,S_H\overline v\rangle\le\eta.
\]
We also need a row of one-body matrices and their quadratic operators,
\begin{equation}
\begin{aligned}
 T_l&:=\sum_af_a(U_ae_l)^*, &\qquad R_l&:=d\Gamma(T_l)=\sum_{i,j}(T_l)_{ij}a_i^*a_j,\\
 c_l&:=\tfrac12\Tr T_l, &\qquad R_l^0&:=R_l-c_lI.
\end{aligned}
 \label{eq:overlap-quadratic-row}
\end{equation}
Since $\Tr(U_a^*U_b)=2\delta_{ab}$, these satisfy
\[
 \sum_lT_lT_l^*=2S_v,\qquad\sum_l\|T_l\|_F^2=2\eta_v.
\]
For a one-particle RDM $0\preceq\gamma\preceq I$, the vector $(\Tr(\gamma T_l))_l=-\sum_aU_a^*\gamma U_a\overline v$ is the image of $\gamma$ under a positive map of norm $\eta$. Hence
\[
 \|c\|_2\le\frac\eta2,\qquad\bigl\|(\Tr(\gamma T_l)-c_l)_l\bigr\|_2\le\frac\eta2.
\]

\begin{lemma}[Quadratic row bound via Gaussian mixtures]
\label{lem:overlap-quadratic-row}
For the operators $R_l$ of~\eqref{eq:overlap-quadratic-row}, on all of Fock space,
\begin{equation}
 \sum_{l=1}^NR_lR_l^*\preceq(2\eta^2+4\eta_v)I.
 \label{eq:overlap-quadratic-response}
\end{equation}
\end{lemma}

\begin{proof}
Split $T_l=h_l+ij_l$ with $h_l,j_l$ Hermitian, and put $H_l=d\Gamma(h_l)$ and $J_l=d\Gamma(j_l)$. Their centered versions are
\[
 H_l^0=H_l-\tfrac12\Tr(h_l)I,\qquad J_l^0=J_l-\tfrac12\Tr(j_l)I.
\]
A centered Hermitian quadratic operator $d\Gamma(h)-\frac12\Tr(h)I$ is a Majorana quadratic form $Q_x$ with $\|x\|_2^2=\frac14\|h\|_F^2$. So the coefficient vectors satisfy
\[
 \sum_l\bigl(\|x_{h_l}\|_2^2+\|x_{j_l}\|_2^2\bigr)=\frac14\sum_l\|T_l\|_F^2=\frac{\eta_v}2.
\]

We bound $\sum_l[(H_l^0)^2+(J_l^0)^2]$ in an arbitrary state $\sigma$, by first treating Gaussian states. In a pure Gaussian state $g$, rotating to the vacuum shows that $\Var_g(d\Gamma(h))\le\frac12\|h\|_F^2$. So the variances sum to at most $\eta_v$, and the squared means sum to at most $\eta^2/4$ by the 1-RDM bound above. A general state is close to a Gaussian mixture at the level of second moments: by Parekh's theorem~\cite[Proposition~3.3]{parekh}, there is a convex mixture $\omega$ of pure Gaussian states whose degree-two Majorana moment matrix satisfies $\|M_2(\sigma)-M_2(\omega)\|_{\rm op}\le2$. Since $\langle Q_x^2\rangle=x^*M_2x$,
\[
\begin{aligned}
 \Bigl\langle\sum_l\bigl[(H_l^0)^2+(J_l^0)^2\bigr]\Bigr\rangle_\sigma
 &\le\Bigl\langle\sum_l\bigl[(H_l^0)^2+(J_l^0)^2\bigr]\Bigr\rangle_\omega+2\cdot\frac{\eta_v}2\\
 &\le\frac{\eta^2}4+2\eta_v.
\end{aligned}
\]
Restoring the scalar shifts adds
\[
 2\Rea\bigl\langle c,\langle R^0\rangle_\sigma\bigr\rangle+\|c\|_2^2\le2\Bigl(\frac\eta2\Bigr)^2+\frac{\eta^2}4=\frac34\eta^2,
\]
so $\langle\sum_l(H_l^2+J_l^2)\rangle_\sigma\le\eta^2+2\eta_v$ for every $\sigma$. Finally, $R_lR_l^*+R_l^*R_l=2(H_l^2+J_l^2)$ and $R_l^*R_l\succeq0$ give~\eqref{eq:overlap-quadratic-response}.
\end{proof}

Now form the mixed cubic operator
\[
 C_v:=\sum_ab_a^*B_a.
\]
The relevant commutation relations are
\[
 \{b_a,b_b^*\}=\langle f_a,f_b\rangle=:K_{ab},\qquad[B_a,B_b^*]=\delta_{ab}I-d\Gamma(U_bU_a^*).
\]
With these, the six-fermion terms of $\{C_v,C_v^*\}$ cancel, and
\[
 \{C_v,C_v^*\}=Z_K+d\Gamma(S_v)-Q,
\]
where
\[
 Z_K:=\sum_{a,b}K_{ab}B_a^*B_b,\qquad Q:=\sum_{a,b}b_a^*\,d\Gamma(U_bU_a^*)\,b_b.
\]
Normal ordering $\sum_lR_lR_l^*$ gives
\[
 Q=d\Gamma\Bigl(\sum_lT_lT_l^*\Bigr)-\sum_lR_lR_l^*=2\,d\Gamma(S_v)-\sum_lR_lR_l^*,
\]
and therefore the \emph{mixed cubic identity}
\begin{equation}
 \{C_v,C_v^*\}=Z_K-d\Gamma(S_v)+\sum_{l=1}^NR_lR_l^*.
 \label{eq:overlap-reduced-CAR}
\end{equation}

\begin{proof}[Proof of Theorem~\ref{thm:universal-pair-overlap}]
Let $\{u_a\}$ be an orthonormal eigenbasis of $H$ for $G=\Gamma_2(\rho)$, with eigenvalues $\lambda_a>t$. Choose a unit $v$ with $\eta_v=\eta(H)=:\eta$, and put
\[
 \tau:=\sum_a\lambda_a\|f_a\|^2\ge t\eta.
\]
Because $\{u_a\}$ diagonalizes $\Gamma_2(\rho)$, the cubic operator has two simple expectation values:
\[
\begin{aligned}
 \Tr(\rho Z_K)&=\sum_{a,b}\langle f_a,f_b\rangle\,\delta_{ab}\lambda_a=\tau,\\
 \Tr\bigl(\rho\,a(v)^*C_v\bigr)&=\sum_a\Tr\bigl(\rho B_a^*b_aa(v)\bigr)=\sum_a\lambda_a\|f_a\|^2=\tau.
\end{aligned}
\]
Then
\begin{equation}
\begin{aligned}
 \tau^2
 &\overset{\text{(a)}}{=}\bigl|\Tr(\rho\,a(v)^*C_v)\bigr|^2\\
 &\overset{\text{(b)}}{\le}\Tr\bigl(\rho\,a(v)^*a(v)\bigr)\,\Tr(\rho\,C_v^*C_v)\\
 &\overset{\text{(c)}}{\le}\Tr\bigl(\rho\{C_v,C_v^*\}\bigr)\\
 &\overset{\text{(d)}}{\le}\tau+2\eta^2+4\eta.
\end{aligned}
 \label{eq:overlap-scalar-constraint}
\end{equation}
Step~(a) is the second expectation value above, and step~(b) is Cauchy--Schwarz in the state. Step~(c) uses $a(v)^*a(v)\preceq I$ and $C_v^*C_v\preceq\{C_v,C_v^*\}$. Step~(d) uses~\eqref{eq:overlap-reduced-CAR}, $\Tr(\rho Z_K)=\tau$, $d\Gamma(S_v)\succeq0$, and Lemma~\ref{lem:overlap-quadratic-row} with $\eta_v=\eta$.

It remains to solve~\eqref{eq:overlap-scalar-constraint} for $\eta$. If $t\eta<1/2$, then $\eta<\frac1{2t}<\frac{t+4}{t^2-2}$ for $t>\sqrt2$. Otherwise $\tau\ge t\eta\ge1/2$. Since $x\mapsto x^2-x$ increases on $[1/2,\infty)$, \eqref{eq:overlap-scalar-constraint} gives
\[
 (t\eta)^2-t\eta\le\tau^2-\tau\le2\eta^2+4\eta,
\]
that is, $(t^2-2)\eta^2\le(t+4)\eta$. Dividing by $\eta>0$ proves~\eqref{eq:universal-pair-overlap}. At $t=8$ the bound is $(8+4)/(64-2)=6/31$.
\end{proof}

\begin{proof}[Proof of Theorem~\ref{thm:universal-quartic-rank}]
By Theorem~\ref{thm:universal-pair-overlap} at $t=8$, every state has $\eta(H)\le6/31\le1/4$. Lemma~\ref{lem:one-high-transfer} with $\eta_0=1/4$, $g=1/2$ and $t=8$ gives
\[
\begin{aligned}
 s_k\bigl(\Gamma_4(\rho)\bigr)
 &\le\frac{3N^2}{1/2}+\Bigl(\frac{15\cdot8}{4\cdot\frac12}+\frac{3(1+24)}4\Bigr)Nk\\
 &=6N^2+\Bigl(60+\frac{75}4\Bigr)Nk\\
 &=6N^2+\frac{315}4Nk,
\end{aligned}
\]
which is~\eqref{eq:universal-quartic-rank}. For~\eqref{eq:universal-quartic-excess}, let $k$ be the number of eigenvalues of $\Gamma_4(\rho)$ above $\frac{315}4N$. Then
\[
 \Tr\Bigl(\Gamma_4(\rho)-\frac{315}4NI\Bigr)_+=s_k\bigl(\Gamma_4(\rho)\bigr)-\frac{315}4Nk\le6N^2.
\]
At $k=N$ the bound is $6N^2+\frac{315}4N^2=\frac{339}4N^2$.
\end{proof}

\begin{proof}[Proof of Theorem~\ref{thm:full-cross-memory}]
\emph{The graph.} Take $\theta=3\epsilon\le1/2$ and split the modes as
\[
 q=\lfloor n/2\rfloor,\qquad r=n-q=\lceil n/2\rceil\ge n/2.
\]
A base label $U$ is a \emph{signed partial cross frame}: $q$ disjoint pairs of Majorana operators on each side, a bijection matching the pairs on side $A$ with those on side $B$, and a sign $z_e$ for each matched edge $e$. Its state is
\[
 \rho_U=2^{-2n}\prod_{e\in U}(I+\theta z_eC_e).
\]
The generators $C_e$ use disjoint Majoranas on each side and are even on each side, so they commute. Hence $\rho_U$ is positive, and its only nonzero requested means are $\theta z_e$. An extension $V$ adds one signed generator on unused Majoranas. Since $\theta>2\epsilon$, an estimator with error $\epsilon$ identifies every label with probability $2/3$.

An extension has $d=q+1$ base neighbors, one for each generator that can be deleted, and $d\ge(n+1)/2\ge\sqrt n$. Lemma~\ref{lem:deletion-graph} therefore gives a mean reverse divergence of at least
\[
 \tfrac23\log(q+1)\ge\tfrac13\log n.
\]
For a fixed base, permute the Majoranas so that the occupied ones come first. The $2r$ unused Majoranas on each side then form $r$ free modes, and
\[
 \rho_U=\gamma_U\otimes\tau_r,\qquad\rho_V=\gamma_U\otimes\tau_r(I+\theta zC_j),
\]
where $C_j$ ranges uniformly over the cross family on the free modes.

\emph{The drift.} On the $N_f=2r\ge8$ free modes, the receiving rank is $k=K^2\le n\le N_f$. Theorem~\ref{thm:universal-quartic-rank} gives $A_{N_f}(k)\le\frac{339}4(2r)^2$, and Lemma~\ref{lem:majorana-twirl} with $(2r-1)^2\ge r^2$ gives
\[
 \mathcal R_{{\rm cross},r}(K^2)\le\frac{16\cdot26^2\cdot\frac{339}4\cdot4r^2}{r^2(2r-1)^2}\le\frac{43264\cdot\frac{339}4}{r^2}.
\]
Now apply Theorem~\ref{thm:compressed-log}, with the common base state absorbed into the instrument. Using $\frac1{2(1-\theta)}\le1$, $\theta^2=9\epsilon^2$ and $r\ge n/2$,
\[
\begin{aligned}
 \frac13\log n
 &\le\frac{N\theta^2}{2(1-\theta)}\,\mathcal R_{{\rm cross},r}(K^2)\\
 &\le9\epsilon^2N\cdot\frac4{n^2}\cdot43264\cdot\frac{339}4.
\end{aligned}
\]
Rearranging,
\[
 N\ge\frac{n^2\log n}{108\cdot43264\cdot\frac{339}4\,\epsilon^2}=\frac{n^2\log n}{395995392\,\epsilon^2},
\]
which is~\eqref{eq:full-cross-memory}. For $K\le c_0\sqrt n$ with $c_0\ge1$, use $k\le c_0^2N_f$ in Theorem~\ref{thm:universal-quartic-rank}. This replaces $\frac{339}4$ by $6+\frac{315}4c_0^2$ and gives the constant
\[
 108\cdot43264\,\Bigl(6+\frac{315}4c_0^2\Bigr)=4672512\,\Bigl(6+\frac{315}4c_0^2\Bigr).
\]

\emph{Upper bound.} Take $K=1$. The $n(2n-1)$ local quadratic Majoranas on each subsystem split into $2n-1$ perfect matchings of commuting pairs~\cite{bonet2020,zhao2021}. For each of the $(2n-1)^2$ pairs of matchings, measure all its commuting cross products jointly on
\[
 r_0=\bigl\lceil2\epsilon^{-2}\log(6M)\bigr\rceil
\]
copies. Each product is a $\pm1$ variable, so Hoeffding's inequality bounds each failure probability by $2e^{-r_0\epsilon^2/2}\le1/(3M)$. A union bound over the $M$ products gives success probability $2/3$ on every state, entangled or not, with $(2n-1)^2r_0$ copies.
\end{proof}

\section{Discussion}
\label{sec:discussion}
Earlier work~\cite{structural} showed that a modest persistent register, used adaptively for the whole experiment, gains at most polylogarithmic factors over memoryless measurement on logarithmic-weight Paulis and Majorana cross correlations. This paper removes those factors. For weight-$w$ Paulis with $w\le C\log n$ and any polynomial memory, and for Majorana cross correlations with $K=O(\sqrt n)$, the copy complexity equals that of classical shadows and commuting matching schedules up to a constant factor, once $n$ is large. In these regimes, keeping $O(\log n)$ qubits coherent forever does not change the order of the copy count.

The main new ingredient is the forward-tangent inequality~\eqref{eq:intro-forward-tangent}. It compares an actual register $B$ with a reference register $A$ by pushing both through the signal channel. This keeps the two properties that earlier methods could not have together: the unbounded logarithm that Fano's inequality needs, and a per-copy charge at the rank-$K$ profile rather than at a rank-$K^2$ receiving space. The exact signed charge on stopped hypotheses is what allows likelihood stopping without leaking label information. We expect the inequality to apply to other adaptive problems with memory where one-sided expansions lose a factor.

The two families need different evaluations of the same budget. For Paulis, fresh address parities hide the data word from the register, and a matrix martingale transports the quadratic charge to a label-independent reference. For Majoranas, a deletion graph allows the reverse orientation, and the per-copy charge reduces to the spectrum of the four-particle RDM. The resulting bound $s_k(\Gamma_4(\rho))\le6N^2+\frac{315}{4}Nk$ holds for every fermionic state and may be of independent use, for instance as an $N$-representability constraint~\cite{mazziotti2012}.

\paragraph*{Broader implications.}
The results are statements about learning, but their form is general: an observer receives a stream of quantum signals, keeps a small coherent register and unlimited classical notes, adapts every step, and still learns no more about many hidden parameters than a memoryless observer would. This form reaches beyond property estimation in three directions.
\begin{itemize}
\item \emph{Quantum communication and cryptography.} Cryptographic security with bounded quantum storage~\cite{dfss2008}, with noisy quantum storage~\cite{wst2008,kww2012} and in quantum data locking~\cite{divincenzo2004,lupolloyd2014} rests on an eavesdropper who cannot keep all transmitted signals coherent. In these models the storage bound applies at designated waiting times, between which the adversary may process the signals freely. Our bounds address a complementary regime: a register that is small at all times but persists across all rounds and is used adaptively. They also quantify information about many hidden labels at once. They are therefore natural building blocks for protocols that encode many secret parameters in product states and must stay secure against adaptive, memory-limited eavesdroppers. The classical analogue of this route, from memory-sample lower bounds~\cite{raz2019} to key agreement and bit commitment, was developed for hybrid classical-quantum learners with classical data~\cite{lrz2023}; the present tools supply the corresponding lower bounds for quantum data.
\item \emph{Certifying quantum memory.} Proposition~\ref{prop:sign-two-copy-obstruction} shows that a receiver able to hold one data packet decodes the hard Pauli family with far fewer copies, while Theorem~\ref{thm:sharp-persistent-pauli} shows that polynomial memory gives no gain. A gap of this kind can serve as a statistical test of whether a remote device really holds coherent quantum storage, without computational assumptions.
\item \emph{Testing and monitoring.} Finite-key quantum key distribution~\cite{tlgr2012}, device certification~\cite{eisert2020} and the monitoring of links in a quantum network~\cite{weh2018} all spend part of the signals on estimating many parameters. For observables of the two families studied here, a receiver-side register of logarithmic size does not reduce the number of test rounds, so test budgets can be set with memoryless protocols without loss.
\end{itemize}
Turning these lower bounds into security proofs requires further work. The hard instances are specific packings, the separation from large-memory receivers is polynomial in $n$ rather than exponential, and the constants are not yet practical.

\paragraph*{Limits and open problems.}
The results are asymptotic, or explicit with a large constant (Section~\ref{subsec:scope}). The most direct open problem is to make the Pauli constant explicit and to bring both constants close to those of the explicit single-event bounds, so that the $\log M$ factor appears at practical sizes. Three further questions remain.
\begin{enumerate}
\item \textbf{Extensive weight.} Corollary~\ref{cor:forward-other-weights} gives $\Theta(3^w\log M/\epsilon^2)$ for $w\le C\log n$ and shows that this rate fails at $w=n$, where random Clifford measurements use $O(2^n\log M/\epsilon^2)$ copies. The copy complexity at $w=\alpha n$, $0<\alpha<1$, and the transition from local Pauli shadows ($3^w$) to global Clifford shadows ($2^n$) are open.
\item \textbf{Larger memory.} Theorem~\ref{thm:sharp-persistent-pauli} rules out any gain at polynomial memory. Once the register can hold a full data packet, Bell measurements on pairs of copies decode the hard family with $O(\log M/\epsilon^4)$ copies (Proposition~\ref{prop:sign-two-copy-obstruction}). Where between $K=n^{O(1)}$ and $K=2^{\Theta(n)}$ the $3^w$ barrier breaks is open. For Majoranas, the range $\sqrt n\ll K\le n^{O(1)}$ is also open.
\item \textbf{Higher fermionic RDMs.} Theorems~\ref{thm:universal-pair-overlap} and~\ref{thm:universal-quartic-rank} control the two- and four-particle RDMs through a mixed cubic identity. Extending this to $\Gamma_q(\rho)$ with $q\ge3$ would give constraints for higher-order fermionic correlations and lower bounds for estimating them with memory.
\end{enumerate}

\section{Conclusion}
\label{sec:conclusion}
We have given a many-label lower-bound method for quantum property estimation with indefinitely persistent quantum memory. The method tracks ordinary relative entropy along directed comparisons, bounds each copy with a forward-tangent inequality at the actual register states, and keeps the charge at the rank-$K$ profile of the observables. For logarithmic-weight Pauli observables and Majorana cross correlations, it shows that the memoryless protocols already in use are optimal up to a constant factor against adaptive receivers with polynomial or square-root memory. Together with the explicit single-event bounds of Ref.~\cite{structural}, this determines how much a small coherent register can help on these two families. More broadly, it gives a quantitative limit on what small, long-lived quantum memories can extract from quantum signals, a limit that matters both for planning quantum experiments and for the security of quantum communication against memory-bounded eavesdroppers.

\begin{acks}
This work was supported by the Department of Environment and Science of Queensland State Government under Quantum 2032 Challenge Program (Project \#Q2032001).
\end{acks}
\section*{AI methodology statement}
\label{sec:ai-methodology}
\addcontentsline{toc}{section}{AI methodology statement}
Google Gemini 3.8, GPT6.1 and Anthropic Claude Opus 5.5, including language-model subagents, were used to assist with proof checks and manuscript revision. The human authors are responsible for the submission, including the correctness and originality of the mathematical arguments.
\bibliographystyle{alphaurl}
\phantomsection
\addcontentsline{toc}{section}{References}
\bibliography{references}
\addtocontents{toc}{\protect\setcounter{tocdepth}{1}}
\clearpage
\appendix
\allowdisplaybreaks
\appendix

\section{Address-sign transport, stopping and a one-copy Choi bound}
\label{app:address-sign}
This appendix proves the two tools behind Theorem~\ref{thm:forward-tangent-fano}: the transport lemma, which moves a label statistic from the stopped experiment to the flat one, and the stopping lemma, which shows that the address stays hidden. It also proves a one-copy Choi bound, used for the grouped estimate in Appendix~\ref{app:grouped-pauli}.

\paragraph*{Setup.} Recall the address-sign packing of Section~\ref{subsec:pauli-results}. The $n$ qubits contain
\begin{itemize}
\item $b$ disjoint address pools of $d$ qubits each;
\item a data register of $m$ qubits;
\item the remaining qubits, which are maximally mixed.
\end{itemize}
An address $a=(i_1,\ldots,i_b)$ picks one qubit per pool, so there are $A_0=d^b$ addresses. The data word $P_j$ ranges over the $L=3^v\binom mv$ Pauli strings of weight $v=w-b\ge1$ on the data register, and $z\in\{\pm1\}$ is a sign. The label $\ell=(a,j,z)$ is uniform over $2A_0L=e^H$ values, and the source is
\[
 \rho_{a,j,z}=\frac{I+z\theta\,Z_a\otimes P_j}{2^n},\qquad Z_a=Z_{i_1}\cdots Z_{i_b},
\]
with $0<\theta=3\epsilon\le\frac12$.

At the start of each round, measure the $bd$ address qubits in the $Z$ basis. Since $P_j$ is traceless, the outcome $x\in\{\pm1\}^{bd}$ consists of independent fair signs under every hypothesis. Given $x$, the data register is in the state
\[
 \rho^{\rm data}_{a,j,z\mid x}=\frac{I+z\theta\chi_a(x)P_j}{2^m},\qquad \chi_a(x)=\prod_{h=1}^bx_{h,i_h}\in\{\pm1\}.
\]
We hand $x$ to the receiver. This can only help it, so a lower bound for the new receiver also holds for the original one.

\paragraph*{Stopping rules.} For a record $h$ at some time, let $p_h$ be the probability of $h$ under the flat source $I/2^n$ (the \emph{flat protocol}). Let $R_{\ell,h}$ be the subnormalized register of label $\ell$, so that $\Tr R_{\ell,h}$ is the probability of $h$ under label $\ell$. We cut the rounds into consecutive \emph{blocks}. At each block boundary a label is either \emph{active}, and receives its true copies during the next block, or \emph{stopped}, and receives flat copies. The decision is made at the boundary, from the laws up to that boundary, by two rules.
\begin{itemize}
\item \emph{Individual stop.} Stop label $\ell$ for good once its likelihood ratio $\Tr R_{\ell,h}/p_h$ reaches $D_*>1$.
\item \emph{Global stop.} For each address $a$, the mixture of the labels with address $a$ has likelihood ratio
\[
 \Lambda_a(h)=\sum_{j,z}\frac{\Tr R_{(a,j,z),h}}{2Lp_h}.
\]
Stop all labels for good once some $\Lambda_a(h)$ reaches $2$.
\end{itemize}
Before the global stop, every address satisfies
\begin{equation}
 \sum_{\ell\ \text{active}:\ a(\ell)=a}\frac{\Tr R_{\ell,h}}{2A_0Lp_h}\le\frac{\Lambda_a(h)}{A_0}\le\frac2{A_0}
 \label{eq:address-spread-cap}
\end{equation}
at every block start; after it, the left side is $0$. For standard Borel outcome spaces, sums over records become integrals against the trace of the Choi operator measure, and all identities below hold under integration.

\subsection{Transport of a label statistic}
We must control the mean of a register test whose payoff depends on the label, for example the quadratic charge $\Tr(B_{\ell,h}U_j)$ in Theorem~\ref{thm:forward-tangent-fano}. Under the flat protocol the register carries no information about the label, so such means are easy to evaluate. The lemma below shows that the stopped protocol is close to the flat one for every such test. The idea is to telescope over blocks. Within a block, the difference between true and flat copies is a matrix martingale in the fresh address signs, and the $b$ independent pools make each increment small.

\begin{lemma}[Transport of a label statistic]
\label{lem:sign-block-transport}
Let $p\ge2$ be an even integer and $k=\max\{1,\lfloor1/(p\theta^2)\rfloor\}$. Use blocks of length at most $k$, and assume~\eqref{eq:address-spread-cap} at every block start. At some time $t\le N$, let the receiver apply a measurement $\{E_{f,h}\}_{f\in\mathcal F}$ to its register, chosen from its record $h$, and receive payoff $V_f(\ell)$ with $|V_f(\ell)|\le1$. Let $\Delta$ be the absolute difference between two mean payoffs: in the stopped experiment, and in the flat protocol with $\ell$ drawn independently.
\begin{enumerate}
\item If all blocks have length $1$, then
\[
 \Delta\le\Delta_1:=2K|\mathcal F|^{1/p}N\theta(p/d)^{b/2}.
\]
\item If all blocks except the last have length at least $k/2$, then
\begin{equation}
 \Delta\le\Delta(\mathcal F):=CK|\mathcal F|^{1/p}p^{3/2}(1+N\theta^2)(p/d)^{b/2},\qquad C=8\sqrt e.
 \label{eq:sign-transport-bound}
\end{equation}
\end{enumerate}
\end{lemma}

\begin{proof}
For $i=0,1,\ldots$, let $\mathsf E_i$ be the experiment that follows the stopped experiment up to the $i$-th block boundary (or up to time $t$, if that comes first) and feeds flat copies afterwards. Then $\mathsf E_0$ is the flat protocol, whose register and record do not depend on $\ell$, and the last $\mathsf E_i$ is the stopped experiment. So $\Delta$ is at most the sum, over blocks, of the payoff differences between consecutive experiments. We bound one block.

\emph{Step 1: one block as a martingale.} Fix the $i$-th block boundary and a record $h$ there, and let $q\le k$ be the number of rounds of the block before time $t$. Condition on the address outcomes $X=(X_1,\ldots,X_q)$ of these rounds; they are fair signs in both experiments. The instruments of the block, the flat rounds after it and the final measurement together form one measurement $\{E_{f,X}\}_f$ on the register and the $q$ data packets. We use the following notation:
\begin{itemize}
\item $\overline{\Tr}$ is the normalized trace on these $K2^{mq}$ dimensions, and $\|\cdot\|_p$ the normalized Schatten norm;
\item $B_\ell=R_{\ell,h}/(2A_0Lp_h)$ is the rescaled register of label $\ell$.
\end{itemize}
The two experiments differ only in the data of the active labels. So the payoff difference at $h$ is $Kp_h\,\E_X\sum_f\overline{\Tr}(E_{f,X}S_f(X))$, where
\[
 S_f(X)=\sum_{\ell\ \rm active}V_f(\ell)\,B_\ell\otimes\Bigl[\bigotimes_{s=1}^q\bigl(I+z\theta\chi_a(X_s)P_j\bigr)-I\Bigr].
\]
Let $M_s$ be the same expression with the product truncated after $s$ factors and padded with identities. Then $M_0=0$, $M_q=S_f$, and the increment is
\[
\begin{aligned}
 M_s-M_{s-1}&=\theta\sum_a\chi_a(X_s)B_{a,s},\\
 B_{a,s}&=\sum_{\substack{\ell\ \rm active\\ a(\ell)=a}}zV_f(\ell)\,B_\ell\otimes\bigotimes_{r<s}\bigl(I+z\theta\chi_a(X_r)P_j\bigr)\otimes P_j^{(s)}.
\end{aligned}
\]
The increment has conditional mean zero, because $\chi_a(X_s)$ is a fair sign independent of $X_{<s}$. So $(M_s)$ is a Hermitian matrix martingale.

\emph{Step 2: the size of one increment.} For every $X_{<s}$,
\[
\begin{aligned}
 \|B_{a,s}\|_p
 &\overset{\text{(a)}}{\le}\sum_{\substack{\ell\ \rm active\\ a(\ell)=a}}\|B_\ell\|_p\prod_{r<s}\bigl\|I+z\theta\chi_a(X_r)P_j\bigr\|_p\\
 &\overset{\text{(b)}}{\le}\sum_{\substack{\ell\ \rm active\\ a(\ell)=a}}\Tr B_\ell\cdot e^{(s-1)p\theta^2/2}\\
 &\overset{\text{(c)}}{\le}\frac{2\sqrt e}{A_0}.
\end{aligned}
\]
Step~(a) is the triangle inequality, multiplicativity of normalized Schatten norms under tensor products, and $\|P_j\|_p=1$. Step~(b) uses $\|B\|_p\le\Tr B$ for $B\succeq0$. It also uses that $I\pm\theta P_j$ has eigenvalues $1\pm\theta$ with equal multiplicity, so
\[
 \|I\pm\theta P_j\|_p^p=\tfrac12\bigl[(1+\theta)^p+(1-\theta)^p\bigr]\le\cosh(p\theta)\le e^{p^2\theta^2/2}.
\]
Step~(c) is~\eqref{eq:address-spread-cap} together with $(s-1)p\theta^2\le1$, which holds since $s\le k$. When $q=1$ there is no product and the bound is $2/A_0$.

Now fix $X_{<s}$ and write $D_a=\theta B_{a,s}$. For even $p$ we expand the moment and use H\"older's inequality for the normalized trace:
\begin{align*}
 \E_{X_s}\overline{\Tr}\Bigl(\sum_a\chi_aD_a\Bigr)^p
 &\overset{\text{(d)}}{=}\sum_{a_1,\ldots,a_p}\E[\chi_{a_1}\cdots\chi_{a_p}]\,\overline{\Tr}(D_{a_1}\cdots D_{a_p})\\
 &\overset{\text{(e)}}{\le}\E\Bigl(\sum_a\chi_a\|D_a\|_p\Bigr)^p\\
 &\overset{\text{(f)}}{\le}\Bigl(p^{b/2}\Bigl(\sum_a\|D_a\|_p^2\Bigr)^{1/2}\Bigr)^p.
\end{align*}
The steps are as follows.
\begin{itemize}
\item[(d)] We expand the power.
\item[(e)] Each $\E[\chi_{a_1}\cdots\chi_{a_p}]$ is $0$ or $1$; it is $1$ exactly when every sign occurs an even number of times. Also $|\overline{\Tr}(D_{a_1}\cdots D_{a_p})|\le\prod_r\|D_{a_r}\|_p$.
\item[(f)] This is a scalar bound for $c_a\ge0$. Write $\sum_ac_a\chi_a=\sum_ix_{1,i}Y_i$ with $Y_i$ independent of pool~$1$. Khintchine's inequality $\|\sum_ic_ix_i\|_{L^p}\le\sqrt p\,\|c\|_2$ in pool~$1$ and the triangle inequality in $L^{p/2}$ give
\[
 \Bigl\|\sum_ix_{1,i}Y_i\Bigr\|_{L^p}\le\sqrt p\,\Bigl(\sum_i\|Y_i\|_{L^p}^2\Bigr)^{1/2},
\]
and induction over the $b$ pools gives the factor $p^{b/2}$.
\end{itemize}
Since there are $A_0=d^b$ addresses, each increment is bounded in the conditional $L^p(\|\cdot\|_p)$ norm by
\[
 u:=p^{b/2}\sqrt{A_0}\cdot\frac{2\sqrt e\,\theta}{A_0}=2\sqrt e\,\theta\,(p/d)^{b/2},
\]
and by $2\theta(p/d)^{b/2}$ when $q=1$.

\emph{Step 3: the martingale bound.} Write $\|M\|_{L^p}=(\E\,\overline{\Tr}|M|^p)^{1/p}$. We claim that
\[
 \|M_s\|_{L^p}\le2p\sqrt s\,u.
\]
For $s=1$ this follows from $\|M_1\|_{L^p}\le u$. For the induction step, write $M_{s+1}=M+D$ and expand $\overline{\Tr}(M+D)^p$ into words.
\begin{itemize}
\item Words with exactly one factor $D$ have conditional mean zero.
\item A word with $j\ge2$ factors $D$ has absolute value at most $\|M\|_p^{p-j}\|D\|_p^j$ by H\"older, and its expectation is at most $\|M\|_{L^p}^{p-j}u^j$ by H\"older again.
\end{itemize}
With $A=2p\sqrt s\,u$, this gives
\[
\begin{aligned}
 \E\,\overline{\Tr}\,M_{s+1}^p
 &\le A^p\Bigl[1+\sum_{j\ge2}\binom pj\Bigl(\frac uA\Bigr)^j\Bigr]\\
 &\le A^p\Bigl[1+\sum_{j\ge2}\frac{(2\sqrt s)^{-j}}{j!}\Bigr]\\
 &\le A^p\Bigl(1+\frac1s\Bigr)\\
 &\le\bigl(2p\sqrt{s+1}\,u\bigr)^p.
\end{aligned}
\]
Thus $\|S_f\|_{L^p}\le2p\sqrt q\,u$, and $\|S_f\|_{L^p}\le u$ if $q=1$.

\emph{Step 4: from the martingale to the payoff.} Since $0\preceq E_{f,X}\preceq I$ and $\sum_fE_{f,X}=I$,
\begin{align*}
 \Bigl|\E_X\sum_f\overline{\Tr}(E_{f,X}S_f)\Bigr|
 &\overset{\text{(g)}}{\le}\E_X\sum_f\overline{\Tr}(E_{f,X})^{1-\frac1p}\,\overline{\Tr}(E_{f,X}|S_f|^p)^{\frac1p}\\
 &\overset{\text{(h)}}{\le}\Bigl(\sum_f\E_X\overline{\Tr}|S_f|^p\Bigr)^{1/p}\\
 &\le|\mathcal F|^{1/p}\max_f\|S_f\|_{L^p}.
\end{align*}
Step~(g) uses $-|S|\preceq S\preceq|S|$ and Jensen's inequality in the state $E^{1/2}(\cdot)E^{1/2}/\overline{\Tr}E$. Step~(h) is H\"older's inequality over $(f,X)$, together with $\sum_fE_{f,X}=I$ and $E_{f,X}\preceq I$. Multiplying by $Kp_h$ and summing over $h$, the payoff difference of the block is at most
\[
 K|\mathcal F|^{1/p}\cdot2p\sqrt q\,u,
\]
or $K|\mathcal F|^{1/p}\cdot2\theta(p/d)^{b/2}$ if $q=1$.

\emph{Step 5: summing over blocks.} With unit blocks, summing over at most $N$ blocks gives $\Delta_1$. In the second case, we show that the block lengths $q_i$ satisfy
\[
 \sum_i\theta\sqrt{q_i}\le2\sqrt p\,(1+N\theta^2).
\]
\begin{itemize}
\item If $k=1$, then $p\theta^2>\frac12$, so $\sum_i\theta\sqrt{q_i}=N\theta\le\sqrt{2p}\,N\theta^2$.
\item If $k\ge2$, then $k\ge1/(2p\theta^2)$. Every block but the last has $q_i\ge k/2\ge1/(4p\theta^2)$, so $\theta\sqrt{q_i}=q_i\theta/\sqrt{q_i}\le2\sqrt p\,q_i\theta^2$. The last block has $\theta\sqrt{q_i}\le\theta\sqrt k\le1/\sqrt p$.
\end{itemize}
Summing $K|\mathcal F|^{1/p}\cdot2p\sqrt{q_i}\cdot2\sqrt e\,\theta(p/d)^{b/2}$ over the blocks gives~\eqref{eq:sign-transport-bound}.
\end{proof}

\subsection{Stopping keeps the address unknown}
The transport lemma assumes~\eqref{eq:address-spread-cap}, which the global stop enforces. We now show that the global stop is rarely triggered. Each address mixture averages over $L$ orthogonal data words, and a register of dimension $K$ can align with at most $K$ of them at a time. So the divergence of an address mixture from the flat law grows only like $N\theta^2KD_*/L$.

\begin{lemma}[Stopping]
\label{lem:sign-address-cap}
Use blocks of lengths $q_i$ with $q_i\theta^2\le1$, and apply the two stopping rules. Then~\eqref{eq:address-spread-cap} holds at every block start. Moreover, in the stopped experiment with a uniform label, the probability that the global stop is triggered within $N$ rounds is at most
\begin{equation}
 \frac{A_0u}{2\log2-1}+\sqrt{u/2},\qquad u=\frac{2N\theta^2KD_*}L.
 \label{eq:global-address-crossing}
\end{equation}
\end{lemma}

\begin{proof}
The first claim was shown in~\eqref{eq:address-spread-cap}. For the second, fix an address $a$. Let $P^{(a)}$ be the classical-quantum output (record and register) of the stopped experiment averaged over the $2L$ labels with address $a$, and let $Q$ be that of the flat protocol. We first show that $D(P^{(a)}\|Q)\le u$ at every block boundary, and then turn this into a bound on the crossing probability.

\emph{Step 1: setting up one block.} Fix a block boundary with record $h$, block length $q$, and the address outcomes $X$ of the block. Write $R_{jz}=R_{(a,j,z),h}$ and
\[
 \bar R=\frac1{2L}\sum_{j,z}R_{jz};
\]
the register of $Q$ at $h$ is $p_hA_h$. The block applies the same channel to both inputs, so by data processing the divergence at the next boundary is at most the divergence of the inputs. With $F=I/2^{mq}$, the input of $P^{(a)}$ is
\[
\begin{aligned}
 \Omega&=\frac1{2L}\sum_{j,z}R_{jz}\otimes F(I+Y_{jz}),\\
 Y_{jz}&=\bigotimes_{s=1}^q\bigl(I+z\theta\chi_a(X_s)P_j\bigr)-I
\end{aligned}
\]
for active labels, and $Y_{jz}=0$ for stopped ones. Its register marginal is $\bar R$. Expanding the logarithms gives the chain rule
\[
 D(\Omega\|p_hA_h\otimes F)=D(\bar R\|p_hA_h)+D(\Omega\|\bar R\otimes F).
\]
Summed over $h$, the first term is the divergence at the current boundary. It remains to bound the second term, the divergence added by the block.

\emph{Step 2: the added divergence.} Both arguments of $D(\Omega\|\bar R\otimes F)$ have trace $\Tr\bar R$. For equal traces,
\[
 D(\rho\|\sigma)\le\Tr\bigl(\rho\sigma^{-1/2}\rho\sigma^{-1/2}\bigr)-\Tr\rho,
\]
because the sandwiched R\'enyi-$2$ divergence dominates $D$ and $\log x\le x-1$. Let
\[
 \|X\|_{\bar R}^2=\Tr\bigl(X\bar R^{-1/2}X\bar R^{-1/2}\bigr),
\]
a squared norm with an inner product. Then
\[
\begin{aligned}
 D(\Omega\|\bar R\otimes F)
 &\overset{\text{(a)}}{\le}\frac1{4L^2}\sum_{j,j',z,z'}\Tr\bigl(R_{jz}\bar R^{-\frac12}R_{j'z'}\bar R^{-\frac12}\bigr)\,\frac{\Tr(Y_{jz}Y_{j'z'})}{2^{mq}}\\
 &\overset{\text{(b)}}{\le}\frac{2q\theta^2}{4L^2}\sum_j\Bigl(\sum_{z:\,(a,j,z)\ \rm active}\|R_{jz}\|_{\bar R}\Bigr)^2.
\end{aligned}
\]
Step~(a) expands $\Omega$ around $\bar R\otimes F$; the linear terms vanish because $\Tr(FY_{jz})=0$. Step~(b) uses three facts:
\[
 2^{-mq}\Tr(Y_{jz}Y_{j'z'})=\begin{cases}(1+zz'\theta^2)^q-1, & j=j',\\ 0, & j\ne j',\end{cases}
\]
the bound $|(1+zz'\theta^2)^q-1|\le e^{q\theta^2}-1\le2q\theta^2$, and Cauchy--Schwarz.

Next, $(\sum_z\|R_{jz}\|_{\bar R})^2\le2\sum_z\|R_{jz}\|_{\bar R}^2$. For an active label,
\[
 \|R\|_{\bar R}^2\le\Tr(R^2\bar R^{-1})\le\|R\|_{\rm op}\Tr(R\bar R^{-1})\le D_*p_h\Tr(R\bar R^{-1}),
\]
by $\Tr(XYXY)\le\Tr(X^2Y^2)$ for positive $X,Y$ and the individual stop. Finally, the register has rank at most $K$:
\[
 \sum_{j,z}\Tr(R_{jz}\bar R^{-1})=2L\rank\bar R\le2LK.
\]
So the divergence added at $h$ is at most $2q\theta^2KD_*p_h/L$. Summing over $h$ and over blocks gives $D(P^{(a)}\|Q)\le u$.

\emph{Step 3: the crossing probability.} Under $Q$, the likelihood ratio $\Lambda_a$ of the records at block boundaries is a nonnegative martingale with mean $1$. The function $\phi(x)=x\log x-x+1$ is convex, so $\phi(\Lambda_a)$ is a nonnegative submartingale, and $\Lambda_a\ge2$ implies $\phi(\Lambda_a)\ge\phi(2)=2\log2-1$. Doob's maximal inequality and data processing give
\[
\begin{aligned}
 Q\bigl(\max\Lambda_a\ge2\bigr)
 &\le\frac{\E_Q\phi(\Lambda_a)}{2\log2-1}\\
 &=\frac{D(P^{(a)}_{\rm record}\|Q_{\rm record})}{2\log2-1}\\
 &\le\frac u{2\log2-1}.
\end{aligned}
\]
A union bound over the $A_0$ addresses bounds the probability of the global stop under $Q$. Finally, the stopped experiment with a uniform label has output $\frac1{A_0}\sum_aP^{(a)}$. Its divergence to $Q$ is at most $u$ by convexity, and Pinsker's inequality moves the event to this experiment at cost $\sqrt{u/2}$.
\end{proof}

\subsection{A one-copy Choi bound}
The next bound charges one round of a protocol by a quadratic form in the source perturbation. Unlike the forward-tangent inequality, it needs no lower bound on the reference register. The price is that it merges the incoming and outgoing registers into one subspace of rank $K^2$, so the resulting charge is the receiving profile~\eqref{eq:def-receiving}. For one copy this charge is too large for the Pauli rate (Section~\ref{subsec:obstructions-overview}); for groups of copies it is what we need in Appendix~\ref{app:grouped-pauli}.

\begin{lemma}[Choi-likelihood bound]
\label{lem:choi-likelihood}
Let $\Phi$ be an instrument that takes a register of dimension $K_{\rm in}$ and a source of dimension $D$ to a classical outcome and a register of dimension $K_{\rm out}$. For Hermitian $\Delta$ with $\Tr\Delta=0$ and $I+\Delta\succeq0$, let
\[
 \mathcal N_0(B)=\Phi(B\otimes I/D),\qquad\mathcal N_\Delta(B)=\Phi\bigl(B\otimes(I+\Delta)/D\bigr).
\]
Write $\Phi$ with Kraus operators $\{M_y\}$, where $y$ includes the outcome, and let
\[
 V_y=\sum_{k,\mu}\bigl(\ket k\otimes M_y\ket{k,\mu}\bigr)\bra\mu,
\]
a map from $\mathbb C^D$ to $\mathbb C^{K_{\rm in}}\otimes\mathbb C^{K_{\rm out}}$. Put
\[
 \Pi_y=\supp(V_y^*V_y),\qquad \xi_y^B=\frac{V_y^*(B^{\mathsf T}\otimes I)V_y}D.
\]
Then $\rank\Pi_y\le K_{\rm in}K_{\rm out}$, each $\xi_y^B\succeq0$ is supported in $\Pi_y$, and $\sum_y\Tr\xi_y^B=1$. Moreover, for all register states $A,B$ with $D(B\|A)<\infty$,
\begin{equation}
 D(\mathcal N_\Delta B\,\|\,\mathcal N_0A)-D(B\|A)\le\kappa\sum_y\Tr\bigl(\xi_y^B\,\Delta\Pi_y\Delta\bigr),
 \label{eq:choi-likelihood}
\end{equation}
with $\kappa=1$, and with $\kappa=1/(2(1-\delta))$ if $\|\Delta\|_{\rm op}\le\delta<1$.
\end{lemma}

\begin{proof}
The map $B\mapsto M_y(B\otimes\sigma)M_y^*$ has Choi operator $V_y\sigma V_y^*$, and a map with Choi operator $J$ acts as $B\mapsto\Tr_{\rm in}[(B^{\mathsf T}\otimes I)J]$. This gives the first three claims; in particular $\sum_y\Tr\xi_y^B=\Tr\mathcal N_0(B)=1$.

For~\eqref{eq:choi-likelihood}, the idea is to refine each Kraus branch along the eigenvectors of the perturbation, so that $\mathcal N_\Delta$ becomes $\mathcal N_0$ reweighted blockwise. For each $y$, let $\{e_{y,i}\}_i$ be an orthonormal eigenbasis of $\Pi_y\Delta\Pi_y$ on the range of $\Pi_y$, with eigenvalues $\lambda_{y,i}-1$. Then $\lambda_{y,i}\ge0$ and $|\lambda_{y,i}-1|\le\|\Delta\|_{\rm op}$. Let $G_{y,i}$ be the operator whose Choi vector $\sum_k\ket k\otimes G_{y,i}\ket k$ is $V_ye_{y,i}/\sqrt D$, and define the refined channels
\[
\begin{aligned}
 \mathcal F(B)&=\sum_{y,i}\ket{y,i}\bra{y,i}\otimes G_{y,i}BG_{y,i}^*,\\
 \widehat{\mathcal F}(B)&=\sum_{y,i}\lambda_{y,i}\ket{y,i}\bra{y,i}\otimes G_{y,i}BG_{y,i}^*.
\end{aligned}
\]
We use three facts:
\[
 \sum_i\ket{e_{y,i}}\bra{e_{y,i}}=\Pi_y,\qquad\sum_i\lambda_{y,i}\ket{e_{y,i}}\bra{e_{y,i}}=\Pi_y(I+\Delta)\Pi_y,\qquad V_y\Pi_y=V_y.
\]
So forgetting $i$ (and the Kraus part of $y$) turns $\mathcal F$ into $\mathcal N_0$ and $\widehat{\mathcal F}$ into $\mathcal N_\Delta$; in particular both are trace preserving. The weights
\[
 w_{y,i}=\Tr(G_{y,i}BG_{y,i}^*)=\bra{e_{y,i}}\xi_y^B\ket{e_{y,i}}
\]
satisfy $\sum w_{y,i}=\sum\lambda_{y,i}w_{y,i}=1$. With $\phi(x)=x\log x-x+1$,
\begin{align*}
 D(\mathcal N_\Delta B\|\mathcal N_0A)
 &\overset{\text{(a)}}{\le}D(\widehat{\mathcal F}B\|\mathcal FA)\\
 &\overset{\text{(b)}}{=}D(\widehat{\mathcal F}B\|\widehat{\mathcal F}A)+\sum_{y,i}\lambda_{y,i}w_{y,i}\log\lambda_{y,i}\\
 &\overset{\text{(c)}}{\le}D(B\|A)+\sum_{y,i}w_{y,i}\,\phi(\lambda_{y,i})\\
 &\overset{\text{(d)}}{\le}D(B\|A)+\kappa\sum_{y,i}w_{y,i}(\lambda_{y,i}-1)^2\\
 &\overset{\text{(e)}}{=}D(B\|A)+\kappa\sum_y\Tr\bigl(\xi_y^B\Delta\Pi_y\Delta\bigr).
\end{align*}
The steps are as follows.
\begin{itemize}
\item[(a)] Data processing under forgetting $i$.
\item[(b)] $\widehat{\mathcal F}A$ and $\mathcal FA$ differ by the factor $\lambda_{y,i}$ on block $(y,i)$; blocks with $\lambda_{y,i}=0$ carry no weight in $\widehat{\mathcal F}B$.
\item[(c)] Data processing under $\widehat{\mathcal F}$, together with $\sum\lambda w=\sum w$.
\item[(d)] $\phi(1)=\phi'(1)=0$ and $\phi''(x)=1/x$. Hence $\phi(x)\le(x-1)^2$ for all $x\ge0$, and $\phi(x)\le(x-1)^2/(2(1-\delta))$ for $|x-1|\le\delta$.
\item[(e)] Since $w_{y,i}=\bra{e_{y,i}}\xi_y^B\ket{e_{y,i}}$ and $\xi_y^B$ is supported in $\Pi_y$, we have $\sum_iw_{y,i}(\lambda_{y,i}-1)^2=\Tr\bigl(\xi_y^B(\Pi_y\Delta\Pi_y)^2\bigr)$.
\end{itemize}
\end{proof}

\section{The Pauli moment bound and the grouped estimate}
\label{app:grouped-pauli}
This appendix gives three results for Paulis: the moment bound on the positive profile, a receiving bound for Paulis spread over several copies, and the grouped multi-copy estimate that handles small $\epsilon$ in Theorem~\ref{thm:sharp-persistent-pauli}.

\subsection{Moment bound for Pauli strings}
\label{app:pauli-moments}
The two lemmas in this subsection are from Ref.~\cite{structural}. We include their proofs so that the Pauli results of this paper are self-contained. Both use the superoperator generated by single-qubit conjugations,
\[
 \mathcal A=\sum_{i=1}^n\sum_{\sigma\in\{X,Y,Z\}}\operatorname{Ad}_{\sigma_i},\qquad\operatorname{Ad}_U(V)=UVU^\dagger.
\]
Each summand is self-adjoint for the Hilbert--Schmidt inner product, and all summands commute. On a Pauli string of weight $k$, $\mathcal A$ has eigenvalue $3n-4k$; in particular $\mathcal A\succeq-n$.

\begin{lemma}[Uniform even moments~\cite{structural}]
\label{lem:pauli-moment}
For every integer $h\ge1$ and every pure state $\rho$ on $n$ qubits,
\[
 \langle\rho,\mathcal A^{2h}(\rho)\rangle_{\rm HS}\le(n+\sqrt{8nh})^{2h}.
\]
\end{lemma}

\begin{proof}
We bound the moment generating function by relating $\mathcal A$ to local depolarizing noise. For $t\ge0$ let $\eta=e^{-4t}$ and
\[
 \mathcal D_\eta(V)=\eta V+(1-\eta)\Tr(V)\,I/2.
\]
The local generator $Q_i=\operatorname{Ad}_{X_i}+\operatorname{Ad}_{Y_i}+\operatorname{Ad}_{Z_i}$ has eigenvalue $3$ on $I_i$ and $-1$ on each nonidentity Pauli, so $e^{tQ_i}=e^{3t}\mathcal D_\eta^{(i)}$. For $S\subseteq[n]$ let $\rho_S$ be the marginal of $\rho$ on $S$. Then
\begin{align*}
 \bigl\langle\rho,e^{t\mathcal A}(\rho)\bigr\rangle_{\rm HS}
 &\overset{\text{(a)}}{=}e^{3nt}\Bigl\langle\rho,\Bigl(\bigotimes_{i=1}^n\mathcal D_\eta^{(i)}\Bigr)(\rho)\Bigr\rangle_{\rm HS}\\
 &\overset{\text{(b)}}{=}e^{3nt}\sum_{S\subseteq[n]}\eta^{|S|}\Bigl(\frac{1-\eta}2\Bigr)^{n-|S|}\Tr\bigl(\rho_S^2\bigr)\\
 &\overset{\text{(c)}}{\le}e^{3nt}\Bigl(\eta+\frac{1-\eta}2\Bigr)^n\\
 &\overset{\text{(d)}}{=}e^{nt}\cosh(2t)^n\\
 &\overset{\text{(e)}}{\le}e^{nt+2nt^2}.
\end{align*}
Step~(a) uses that the $Q_i$ commute. Step~(b) expands each factor $\eta\,{\rm id}_i+\frac{1-\eta}2I_i\Tr_i$ and uses $\Tr[\rho(\rho_S\otimes I_{S^c})]=\Tr\rho_S^2$. Step~(c) uses $\Tr\rho_S^2\le1$, which holds for every state, entangled or not, and sums the binomial series. Step~(d) inserts $\eta=e^{-4t}$, and step~(e) is $\cosh x\le e^{x^2/2}$.

It remains to turn this exponential moment into a polynomial one. Since $\|\rho\|_{\rm HS}=1$, the spectral measure of $\mathcal A$ in $\rho$ is a probability measure; let $\lambda$ be distributed according to it. Then $\E e^{t\lambda}\le e^{nt+2nt^2}$, and Markov's inequality with $t=s/(4n)$ gives
\[
 \Pr\{\lambda\ge n+s\}\le e^{-s^2/(8n)}.
\]
Let $Y=(\lambda-n)_+$. Because $\lambda\ge-n$, we have $|\lambda|\le n+Y$. Substituting $x=s^2/(8n)$,
\[
\begin{aligned}
 \E Y^{2h}
 &=\int_0^\infty2h\,s^{2h-1}\Pr\{Y>s\}\,ds\\
 &\le\int_0^\infty2h\,s^{2h-1}e^{-s^2/(8n)}\,ds\\
 &=(8n)^h\,h!\le(8nh)^h.
\end{aligned}
\]
Minkowski's inequality in $L^{2h}$ gives $(\E|\lambda|^{2h})^{1/(2h)}\le n+\sqrt{8nh}$.
\end{proof}

\begin{lemma}[Rank interpolation~\cite{structural}]
\label{lem:pauli-rank}
Let $\zeta_{n,w}(K)$ be the profile~\eqref{eq:def-zeta} of the uniform family $\mathcal P_{n,w}$, with $M=3^w\binom nw$. For every integer $h\ge1$ with $2h\ge w$,
\begin{equation}
 \zeta_{n,w}(K)\le\frac{K^{w/(2h)}(n+\sqrt{8nh})^w}{M\,w!}.
 \label{eq:pauli-rank}
\end{equation}
In particular,
\[
 B_{n,w}:=\sup_\rho\sum_{P\in\mathcal P_{n,w}}\Tr(\rho P)^2\le\frac{(n+\sqrt{8nh})^w}{w!}.
\]
\end{lemma}

\begin{proof}
Let $\Phi_w=\sum_{P\in\mathcal P_{n,w}}\operatorname{Ad}_P$. Expand $\mathcal A^w$ into words of single-site conjugations. The words that visit $w$ distinct sites give each term of $\Phi_w$ exactly $w!$ times, and every other word is also a Pauli conjugation. So $\mathcal A^w-w!\,\Phi_w$ is completely positive.

Let $T\succeq0$ with $\Tr T^2=1$ and $\rank T=r\le K$, and let $\mu_T$ be the spectral measure of $\mathcal A$ in $T$, a probability measure. Then
\[
\begin{aligned}
 \langle T,\Phi_w(T)\rangle_{\rm HS}
 &\overset{\text{(a)}}{\le}\frac{\langle T,\mathcal A^w(T)\rangle_{\rm HS}}{w!}\\
 &\overset{\text{(b)}}{\le}\frac1{w!}\Bigl(\int|\lambda|^{2h}d\mu_T\Bigr)^{\frac w{2h}}\\
 &\overset{\text{(c)}}{=}\frac{\bigl\||\mathcal A|^h(T)\bigr\|_{\rm HS}^{w/h}}{w!}\\
 &\overset{\text{(d)}}{\le}\frac{\bigl(\sqrt r\,(n+\sqrt{8nh})^h\bigr)^{w/h}}{w!}.
\end{aligned}
\]
Step~(a) holds because a completely positive map sends $T$ to a positive operator. Step~(b) uses $\lambda^w\le|\lambda|^w$ and H\"older's inequality. Step~(c) is the definition of $\mu_T$. For step~(d), write $T=\sum_{a=1}^rt_a\ket{v_a}\bra{v_a}$ with $\sum_at_a^2=1$. The triangle inequality, Lemma~\ref{lem:pauli-moment} and Cauchy--Schwarz give
\[
 \bigl\||\mathcal A|^hT\bigr\|_{\rm HS}\le\sum_at_a(n+\sqrt{8nh})^h\le\sqrt r\,(n+\sqrt{8nh})^h.
\]
Dividing by $M$ and taking the supremum over $T$ gives~\eqref{eq:pauli-rank}. For a pure state, $\langle\rho,\Phi_w(\rho)\rangle_{\rm HS}=\sum_P\Tr(\rho P)^2$, which gives the bound on $B_{n,w}$; convexity extends it to mixed states.
\end{proof}

\subsection{A receiving bound for Paulis spread over several copies}
For one copy, the receiving profile at rank $K^2$ is too large, because a rank-$K^2$ subspace can contain the data vacuum and all its single flips. When $q$ copies are taken together and the Pauli may act on any one of them, the same rank must cover $q$ times as many flips. The following lemma makes this precise. Its proof uses a fictitious local measurement, the \emph{pointer}, which reads out all weight-$v$ Paulis at once with small error while barely disturbing the state.

\begin{lemma}[Receiving bound for a Pauli at a uniform time]
\label{lem:time-pauli-receiving}
Consider $q$ packets of $m$ qubits, and the uniform family of the $qL$ operators $P_j^{(t)}$, where a weight-$v$ Pauli string $P_j$ acts on packet $t\in[q]$. Let $\mathcal R^{(q)}_{m,v}(r)$ be its receiving profile~\eqref{eq:def-receiving} at rank $r$; the vector and the projection may be entangled across packets. If $m\ge12v^3$, then
\begin{equation}
 \mathcal R^{(q)}_{m,v}(r)\le3^{-v}\Bigl(300+1800\,\frac{rv^3}{qm}\Bigr).
 \label{eq:time-pauli-receiving}
\end{equation}
\end{lemma}

\begin{proof}
Let $f=\binom mv$ and
\[
 C=\max_{0\le l\le v}\frac{B_{m-l,v-l}}{\binom{m-l}{v-l}},
\]
with $B$ as in Lemma~\ref{lem:pauli-rank} on $m-l$ qubits. Lemma~\ref{lem:pauli-rank} with $h=v$ gives, for $m\ge12v^3$,
\[
 \log\frac{B_{m-l,v-l}}{\binom{m-l}{v-l}}\le v\sqrt{\frac{8v}{m-v}}+\frac{v^2}{m-v}\le1,
\]
so $C\le e$.

\emph{Step 1: the pointer.} At each of the $qm$ sites independently, with probability $\eta=1/v$, measure a uniformly random axis $X$, $Y$ or $Z$ and record the outcome $y\in\{\pm1\}$; otherwise do nothing. Keep both the record and the qubits, and let $V$ be the resulting isometry. The pointer produces two kinds of objects.
\begin{itemize}
\item \emph{Readouts.} At a site, the readout of axis $\sigma$ is $3y/\eta$ if axis $\sigma$ was measured and $0$ otherwise. For a Pauli string $P$, $X_P$ is the product of the readouts of its letters. For a coefficient row $c$, put $H=\sum_Pc_PP$ and $X_H=\sum_Pc_PX_P$.
\item \emph{Disturbed operators.} $H'$ is $H$ acting on the output qubits.
\end{itemize}
Sites are touched independently. The one-site identities $V^*(\text{readout of }\sigma)V=\sigma$ and $V^*\sigma'V=\lambda\sigma$, with $\lambda=1-2\eta/3$, therefore give
\[
 V^*X_HV=H,\qquad V^*H'V=\lambda^vH.
\]

\emph{Step 2: the pointer errors.} Since $V^*V=I$, the two errors are
\[
\begin{aligned}
 \|X_HV-VH\|_{\rm op}^2&=\|V^*X_H^*X_HV-H^*H\|_{\rm op},\\
 \|\lambda^{-v}H'V-VH\|_{\rm op}^2&=\|\lambda^{-2v}V^*(H^*H)'V-H^*H\|_{\rm op}.
\end{aligned}
\]
Consider first one packet and a unit row $c$. In $V^*X_P^*X_QV$, a site shared by $P$ and $Q$ multiplies the term $P^*Q$ by $3/\eta$ if the letters agree and by $0$ if they differ; other sites leave it unchanged. In $\lambda^{-2v}V^*(P^*Q)'V$, the multipliers are $\lambda^{-2}$ and $\lambda^{-1}$. Write each multiplier as $1+\delta(\sigma,\sigma')$, and expand the product over nonempty sets $U$ of shared sites.

Fix $U$ with $|U|=l$ and letters $\alpha$ on $U$. Let $H_{U,\alpha}$ be the weight-$(v-l)$ row on the other $m-l$ qubits formed by the terms of $H$ that carry $\alpha$ on $U$. For real coefficients, $\|\sum_Pc_PP\|_{\rm op}=\sup_\rho|\sum_Pc_P\Tr(\rho P)|$; applied to the real and imaginary parts, this gives
\[
 \|H_{U,\alpha}\|_{\rm op}\le\sqrt{2B_{m-l,v-l}}\,\|c_{U,\alpha}\|_2.
\]
The term for $U$ is $\mathcal C^*(\Delta^{\otimes l}\otimes I)\mathcal C$, where
\[
 \mathcal C=\sum_\alpha\ket\alpha\otimes(\sigma_\alpha)_U\otimes H_{U,\alpha}
\]
and $\Delta$ is the $3\times3$ matrix $\delta(\sigma,\sigma')$. Its norm is at most $\beta^l\sum_\alpha\|H_{U,\alpha}\|_{\rm op}^2$, where $\beta$ is the largest absolute row sum of $\Delta$:
\[
 \beta_1=\frac3\eta+1\ \ \text{(readout)},\qquad\beta_2=\lambda^{-2}+2\lambda^{-1}-3\ \ \text{(disturbance)}.
\]
Each coefficient of $c$ appears in $\binom vl$ rows $c_{U,\alpha}$ with $|U|=l$, and $B_{m-l,v-l}\le Cf\,(v)_l/(m)_l\le Cf(v/m)^l$. Hence the squared error is at most
\[
\begin{aligned}
 E(\beta)&=2\sum_{l=1}^v\binom vl\beta^lCf\Bigl(\frac vm\Bigr)^l\\
 &=2Cf\Bigl[\Bigl(1+\frac{\beta v}m\Bigr)^v-1\Bigr]\\
 &\le2eCf\,\frac{\beta v^2}m\qquad\text{if }\beta v^2\le m.
\end{aligned}
\]
With $\eta=1/v$ we have
\[
 \beta_1\le4v,\qquad\lambda\ge\tfrac13,\qquad\lambda^{-1}-1\le\frac2v,\qquad\beta_2=(\lambda^{-1}-1)(\lambda^{-1}+3)\le\frac{12}v.
\]
Since $m\ge12v^3$, this gives
\[
 E(\beta_1)\le8eCf\,\frac{v^3}m,\qquad E(\beta_2)\le24eCf\,\frac{v^3}m.
\]

For $q$ packets, write a unit row as $H=\sum_tH_t$, with $H_t$ supported on packet $t$ and $\sum_t\|c_t\|_2^2=1$. The pointer acts independently on disjoint packets, so for $t\ne u$ the cross terms are reproduced exactly:
\[
 V^*X_{H_t}^*X_{H_u}V=H_t^*H_u,\qquad\lambda^{-2v}V^*(H_t^*H_u)'V=H_t^*H_u.
\]
The cross terms therefore vanish from the errors, and the squared errors are at most $\sum_t\|c_t\|_2^2E(\beta)=E(\beta)$.

\emph{Step 3: comparing $r$ rows.} If $W$ has columns $P_j^{(t)}v$ and $\Pi$ has rank $r$, then $\sum_{t,j}\|\Pi P_j^{(t)}v\|^2=\Tr(W^*\Pi W)$. By Ky Fan's principle, this is at most the sum of the $r$ largest eigenvalues of $W^*W$, which equals $\sup\sum_{i=1}^r\|H_iv\|^2$ over orthonormal rows $c_1,\ldots,c_r$. Fix such rows and a unit vector $v$, and write $Vv=\sum_\pi\ket\pi\otimes\varphi_\pi$ over pointer records $\pi$. On each record we use:
\begin{itemize}
\item the readout $x_i(\pi)$ of $H_i$, and the normalized mean
\[
 a_i(\pi)=\frac{\langle\varphi_\pi,H_i'\varphi_\pi\rangle}{\|\varphi_\pi\|^2};
\]
\item Bessel's inequality for the orthonormal rows,
\[
 \sum_i|a_i(\pi)|^2\le\sum_{t,j}\Tr(\rho_tP_j)^2\le qB_{m,v}\le qCf,
\]
where $\rho_t$ is the packet-$t$ marginal of $\varphi_\pi/\|\varphi_\pi\|$;
\item Cauchy--Schwarz, $|x_i(\pi)-\lambda^{-v}a_i(\pi)|\,\|\varphi_\pi\|\le\|(x_i(\pi)-\lambda^{-v}H_i')\varphi_\pi\|$.
\end{itemize}
Therefore
\begin{align*}
 \Bigl(\sum_i\|H_iv\|^2\Bigr)^{\frac12}
 &\overset{\text{(a)}}{\le}\Bigl(\sum_i\|X_{H_i}Vv\|^2\Bigr)^{\frac12}+\sqrt{rE(\beta_1)}\\
 &\overset{\text{(b)}}{\le}\lambda^{-v}\sqrt{qCf}+\Bigl(\sum_i\bigl\|(X_{H_i}-\lambda^{-v}H_i')Vv\bigr\|^2\Bigr)^{\frac12}+\sqrt{rE(\beta_1)}\\
 &\overset{\text{(c)}}{\le}\lambda^{-v}\sqrt{qCf}+2\sqrt{rE(\beta_1)}+\sqrt{rE(\beta_2)}\\
 &\overset{\text{(d)}}{\le}\sqrt{Cf}\Bigl(e^2\sqrt q+18\sqrt{rv^3/m}\Bigr).
\end{align*}
Step~(a) uses $\|H_iv\|=\|VH_iv\|$ and Step~2. Step~(b) writes $x_i=\lambda^{-v}a_i+(x_i-\lambda^{-v}a_i)$ on each record and uses the last two bullets. Step~(c) splits
\[
 X_{H_i}V-\lambda^{-v}H_i'V=(X_{H_i}V-VH_i)-(\lambda^{-v}H_i'V-VH_i).
\]
Step~(d) uses $\lambda^{-v}\le e^2$ and the bounds on $E(\beta_1)$ and $E(\beta_2)$. Squaring, using $C\le e$, and dividing by $qL=q3^vf$ gives~\eqref{eq:time-pauli-receiving}.
\end{proof}

\subsection{The grouped estimate}
For very small $\theta$, the linear term of Theorem~\ref{thm:forward-tangent-fano} would dominate. We then treat $q$ consecutive copies as one round, with an instrument that may act on all of them and on the register. The perturbation of a group is $\theta T$ with
\[
 T=\sum_t\chi_a(x_t)P_j^{(t)},
\]
plus terms of order $q^2\theta^2$. Three tools combine:
\begin{itemize}
\item the Choi bound charges $\theta^2T\Pi T$ at rank $K^2$;
\item Lemma~\ref{lem:time-pauli-receiving} controls this charge on the flat protocol;
\item the transport lemma moves it to the actual registers.
\end{itemize}

\begin{theorem}[Grouped estimate]
\label{thm:sign-grouped-drift}
On the address-sign packing, let $p\ge2$ be even, $k=\max\{1,\lfloor1/(p\theta^2)\rfloor\}$, and let $q\le k$ with $q\theta\le1$. Group the rounds into groups of $q$ copies, extend the horizon to a multiple $N'$ of $q$ with $N\le N'<N+q$, and use stopping and transport blocks of length $q\lfloor k/q\rfloor$. Let $D_{\rm stop}$ be the mean relative entropy of the stopped output, register included, to the flat output, and let $r=K^2$. Then
\begin{equation}
 D_{\rm stop}\le2N'\theta^2\Bigl[\bigl(1+qd^{-b/2}\bigr)\mathcal R^{(q)}_{m,v}(r)+2K^2\sqrt r\,q\,\Delta\bigl(2q^24^m+1\bigr)+q^3\theta^2\Bigr],
 \label{eq:grouped-drift-bound}
\end{equation}
with $\Delta(\cdot)$ from~\eqref{eq:sign-transport-bound} at horizon $N'$. Moreover, for every decoder of the label,
\begin{equation}
 \Pr\nolimits_{\rm true}(\text{decode})\le(D_{\rm stop}+\log2)\Bigl(\frac1H+\frac1{\log D_*}\Bigr)+\frac{A_0u}{2\log2-1}+\sqrt{u/2},
 \label{eq:receiving-fano-decode}
\end{equation}
with $u=2N'\theta^2KD_*/L$.
\end{theorem}

\begin{proof}
The blocks have length between $k/2$ and $k$, so Lemmas~\ref{lem:sign-block-transport} and~\ref{lem:sign-address-cap} apply, and every group lies inside one block. Since $\rho_\ell\preceq(1+\theta)I/2^n$, the stopped output is at most $(1+\theta)^{N'}$ times the flat output, so all divergences are finite. We apply Proposition~\ref{prop:forward-edge-master} with one edge per label $\ell$, the stopped experiment as $P_\ell$ and the flat protocol as $Q_\ell$; then $\mathcal D_0=0$.

\emph{Step 1: one group.} Condition on the record $h$ at the start of a group and on the address outcomes $x=(x_1,\ldots,x_q)$ of the group, which are fresh fair signs. Give all $q$ data packets to the receiver at once; this can only help it. The group is then one instrument from the register and $2^{mq}$ data dimensions to a record and a register of dimension $K$, so Lemma~\ref{lem:choi-likelihood} applies with $\rank\Pi_y\le r$. For an active label the data density ratio is
\[
\begin{aligned}
 \bigotimes_{t=1}^q\bigl(I+z\theta\chi_a(x_t)P_j^{(t)}\bigr)&=I+z\theta T_{a,j}+U,\\
 T_{a,j}&=\sum_{t=1}^q\chi_a(x_t)P_j^{(t)},
\end{aligned}
\]
with $\|U\|_{\rm op}\le(1+\theta)^q-1-q\theta\le(q\theta)^2$ for $q\theta\le1$. Lemma~\ref{lem:choi-likelihood} with $\kappa=1$ and the bound $(X+Y)\Pi(X+Y)\preceq2X\Pi X+2Y\Pi Y$ show that the drift at register $B$ is at most $2\theta^2c_x(a,j;B)+2q^4\theta^4$, where
\[
 c_x(a,j;B)=\sum_y\Tr\bigl(\xi_y^BT_{a,j}\Pi_yT_{a,j}\bigr)\ge0.
\]
A stopped label receives flat copies, so its drift is at most $0$ by data processing, and the same bound holds for all labels.

\emph{Step 2: the charge on the flat protocol.} On the flat protocol the register $A_h$ does not depend on the label. For a uniform address, the address signs have the Gram matrix
\[
 \E_a\chi_a(x_t)\chi_a(x_u)=\Gamma_{tu}(x):=\prod_{h'=1}^b\frac1d\sum_{i=1}^dx_{t,h',i}x_{u,h',i}.
\]
Write $\xi_y^{A_h}=\sum_ks_k\ket{\varphi_k}\bra{\varphi_k}$ with $\varphi_k$ in the range of $\Pi_y$, and let
\[
 G^{(k)}_{tu}=\bigl\langle\Pi_yP_j^{(t)}\varphi_k,\Pi_yP_j^{(u)}\varphi_k\bigr\rangle,
\]
a positive semidefinite matrix. Then
\[
\begin{aligned}
 \E_ac_x(a,j;A_h)
 &=\sum_{y,k}s_k\sum_{t,u}\Gamma_{tu}G^{(k)}_{tu}\\
 &\le\|\Gamma(x)\|_{\rm op}\sum_{y,k}s_k\sum_{t=1}^q\bigl\|\Pi_yP_j^{(t)}\varphi_k\bigr\|^2.
\end{aligned}
\]
Averaging over $j$ and using $\sum_{y,k}s_k=1$ gives, for every $x$,
\[
 \E_{a,j}c_x(a,j;A_h)\le\|\Gamma(x)\|_{\rm op}\,q\,\mathcal R^{(q)}_{m,v}(r).
\]
Since $\Gamma_{tt}=1$ and $\E\Gamma_{tu}^2=d^{-b}$ for $t\ne u$,
\[
 \E_x\|\Gamma(x)\|_{\rm op}\le1+\bigl(\E\|\Gamma-I\|_{\rm HS}^2\bigr)^{1/2}\le1+qd^{-b/2}.
\]

\emph{Step 3: transport.} We write the charge as the mean payoff of a register measurement, so that Lemma~\ref{lem:sign-block-transport} applies. Fix $x$ and an ordered pair $(t,u)$. Let $S$ be the swap of packets $t$ and $u$ ($S=I$ if $t=u$), so that $P_j^{(t)}=SP_j^{(u)}S$. Expand
\[
 S\Pi_y=\sum_gP_g^{(u)}\otimes X_{y,g}
\]
in the Pauli basis of packet $u$. Conjugation by $P_j^{(u)}$ multiplies the $g$-th component by the commutation sign $\omega_g(j)\in\{\pm1\}$, so
\[
 \sum_y\Tr\bigl(\xi_y^BP_j^{(t)}\Pi_yP_j^{(u)}\bigr)=\sum_g\omega_g(j)\,\gamma_g^{tu}(B).
\]
By orthogonality of the components and Cauchy--Schwarz, with $\|\xi_y^B\|_{\rm HS}\le\Tr\xi_y^B$ and $\|\Pi_y\|_{\rm HS}\le\sqrt r$,
\[
 \sum_g|\gamma_g^{tu}(B)|\le\sum_y\|S\xi_y^B\|_{\rm HS}\|S\Pi_y\|_{\rm HS}\le\sqrt r
\]
for every state $B$. Each $\gamma_g^{tu}$ is linear in $B$, and $c_x$ is real, so we may keep real parts: $\Re\gamma_g^{tu}(B)=\Tr(BO_g^{tu})$ for Hermitian $O_g^{tu}$. Polarizing in a basis of the register, with the vectors $(e_k+se_l)/\sqrt2$ for $s\in\{\pm1,\pm i\}$, bounds the sum over $g$ of each matrix entry by $2\sqrt r$, so $\sum_g\|O_g^{tu}\|_{\rm op}\le2K^2\sqrt r$. Hence
\[
\begin{gathered}
 c_x(a,j;B)=\sum_{t,u,g}\chi_a(x_t)\chi_a(x_u)\,\omega_g(j)\Tr\bigl(BO_g^{tu}\bigr),\\
 \sum_{t,u,g}\|O_g^{tu}\|_{\rm op}\le\Lambda:=2K^2\sqrt r\,q^2.
\end{gathered}
\]
The positive and negative parts of $O_g^{tu}/\Lambda$, together with a remainder effect, form a measurement with at most $2q^24^m+1$ outcomes. Give outcome $(t,u,g,\pm)$ the payoff $\pm\chi_a(x_t)\chi_a(x_u)\omega_g(j)$ and the remainder the payoff $0$; then the mean payoff times $\Lambda$ is $c_x(a,j;B)$. The measurement depends on $h$ and on the fixed value $x$. Apply Lemma~\ref{lem:sign-block-transport} for each fixed $x$ and average over $x$, which has the same law in both experiments. The stopped mean of the charge exceeds its flat mean with an independent label by at most $\Lambda\Delta(2q^24^m+1)$.

\emph{Step 4: summation and decoding.} Each group contributes at most
\[
 2\theta^2\bigl[q(1+qd^{-b/2})\mathcal R^{(q)}_{m,v}(r)+\Lambda\Delta\bigr]+2q^4\theta^4,
\]
and there are $N'/q$ groups. This gives~\eqref{eq:grouped-drift-bound}. For decoding we bound three events.
\begin{itemize}
\item \emph{Decoding.} Apply Proposition~\ref{prop:forward-edge-master} to the event that the decoder outputs $\ell$. Under the flat protocol this event has mean probability $e^{-H}$, so its stopped probability is at most $(D_{\rm stop}+\log2)/H$.
\item \emph{Individual stops.} A label's likelihood ratio against the flat law is a nonnegative martingale with mean $1$, so by Doob's inequality it reaches $D_*$ with flat probability at most $1/D_*$. The same argument bounds the stopped probability of an individual stop by $(D_{\rm stop}+\log2)/\log D_*$.
\item \emph{Global stop.} By Lemma~\ref{lem:sign-address-cap}, it has probability at most $\frac{A_0u}{2\log2-1}+\sqrt{u/2}$.
\end{itemize}
The true and stopped experiments agree until the first stop, which proves~\eqref{eq:receiving-fano-decode}.
\end{proof}

\subsection{Two coherent copies break the hard family}
The memory bound in Theorem~\ref{thm:sharp-persistent-pauli} is essential. A receiver that can hold a full data packet decodes the packing with a quadratically worse dependence on $\epsilon$, but without the factor $3^w$.

\begin{proposition}[Two-copy decoding]
\label{prop:sign-two-copy-obstruction}
A protocol that measures consecutive pairs of copies jointly (for instance, with $K\ge2^m$, storing the data packet of one copy until the next) identifies $(a,j,z)$ on the address-sign packing with probability at least $2/3$ from $O(H/\theta^4+1/\theta^2)$ copies.
\end{proposition}

\begin{proof}
On a pair of copies, record both address strings $x_1,x_2$, and measure each pair of corresponding qubits of the two data packets in the Bell basis. The Bell basis diagonalizes $X\otimes X$, $Y\otimes Y$ and $Z\otimes Z$ at once, so this single measurement gives the eigenvalue $e_{j'}\in\{\pm1\}$ of $P_{j'}\otimes P_{j'}$ for every data word $j'$. Given $x_1,x_2$, its mean is
\[
 \Tr(\rho_1P_{j'})\Tr(\rho_2P_{j'})=\theta^2\chi_a(x_1)\chi_a(x_2)\delta_{jj'},
\]
because $z^2=1$. For a candidate $(a',j')$, the statistic $e_{j'}\chi_{a'}(x_1)\chi_{a'}(x_2)\in\{\pm1\}$ therefore has mean
\[
 \theta^2\delta_{jj'}\bigl(\E\chi_a\chi_{a'}\bigr)^2=\theta^2\delta_{jj'}\delta_{aa'}.
\]
By Hoeffding's inequality and a union bound over the $A_0L$ candidates,
\[
 T=\bigl\lceil8\theta^{-4}\log(12A_0L)\bigr\rceil
\]
pairs make every empirical mean $\theta^2/2$-accurate with probability at least $5/6$, and the largest one identifies $(a,j)$. Measuring the now known observable $Z_a\otimes P_j$ on $\lceil2\theta^{-2}\log6\rceil$ further copies determines $z$ with error at most $1/6$.
\end{proof}

\section{Four obstructions}
\label{app:obstructions}
This appendix proves the obstructions discussed in Section~\ref{subsec:obstructions-overview}. Throughout, $\rho_j=(I+\theta G_j)/D$ for traceless reflections $G_j$.

\subsection{Bounded resolvents have constant terminal score}
\label{app:subsec-resolvent}
The single-event proof of Ref.~\cite{structural} uses the backward resolvent
\[
 f_\alpha(H)=\alpha H(\alpha I-H)^{-1},\qquad\alpha>1,
\]
which satisfies $0\preceq f_\alpha(H)\preceq\frac\alpha{\alpha-1}H$ for $0\preceq H\preceq I$. A lower bound from such a potential compares a terminal score with the sum of one-round drifts. The point of the next proposition is that this terminal score does not grow with $M$.

\begin{proposition}[Resolvent score]
\label{prop:resolvent-obstruction}
Let $\{F_j\}_{j=1}^M$ be a decoding measurement, $B_j$ the terminal register states under label $j$, and $A$ any common reference state. If the decoder has average error at most $\delta$, the terminal score
\[
 \mathcal S=\frac1M\sum_j\Tr\bigl[B_jF_j-Af_\alpha(F_j)\bigr]
\]
satisfies
\[
 1-\delta-\frac{\alpha}{(\alpha-1)M}\le\mathcal S\le1.
\]
\end{proposition}

\begin{proof}
The upper bound follows from $f_\alpha(F_j)\succeq0$ and $\Tr(B_jF_j)\le1$. For the lower bound, the decoder succeeds on average, $\frac1M\sum_j\Tr(B_jF_j)\ge1-\delta$, and the resolvent terms are small:
\[
 \sum_j\Tr\bigl(Af_\alpha(F_j)\bigr)\le\frac\alpha{\alpha-1}\Tr\Bigl(A\sum_jF_j\Bigr)=\frac\alpha{\alpha-1}.
\]
\end{proof}

A bound of the form ``$N$ times the largest drift is at least the terminal score'' therefore gives $N\gtrsim1/(\text{drift})$, with no factor $\log M$. Multiplying the potential by $\log M$ multiplies the drift by the same factor.

\subsection{Adaptive posteriors and non-commuting registers}
\label{app:subsec-posterior}
For fixed memoryless measurements, each copy reveals at most $\frac{\theta^2}{2(1-\theta)}\zeta_p(1)$ nats about the label. With adaptivity this fails, even without memory.

\begin{proposition}[Posterior concentration]
\label{prop:posterior}
Let $G_1,\ldots,G_M$ $(M\ge3)$ be pairwise anticommuting traceless reflections, so that $\zeta_{\rm unif}(1)=1/M$, and let $0<\theta\le1/2$. Under the uniform prior there is a memoryless adaptive protocol and a record $h$ of positive probability after which the next copy satisfies
\[
 I(J;Y_{R+1}\mid H_R=h)\ge\frac{\theta^2}9.
\]
\end{proposition}

\begin{proof}
\emph{The profile.} For a unit vector $v$ and real $c_j=\langle v,G_jv\rangle$, anticommutation gives $(\sum_jc_jG_j)^2=(\sum_jc_j^2)I$. Hence
\[
 \sum_jc_j^2=\Bigl\langle v,\sum_jc_jG_jv\Bigr\rangle\le\Bigl(\sum_jc_j^2\Bigr)^{1/2},
\]
so $\sum_jc_j^2\le1$ and $\zeta_{\rm unif}(1)=1/M$.

\emph{The protocol.} Measure $G_1$ on each of the first $R=\lceil\log(M-1)/\log(1+\theta)\rceil$ copies, and let $h$ be the record in which all outcomes are $+1$. Each outcome is $+1$ with probability $(1+\theta)/2$ under $J=1$, and with probability $1/2$ under $J\ne1$, since $\Tr(G_1G_j)=0$. By Bayes' rule the posterior of $J=1$ at $h$ is
\[
 a=\frac{(1+\theta)^R}{(1+\theta)^R+M-1}\in\Bigl[\frac12,\frac{1+\theta}{2+\theta}\Bigr]\subseteq\Bigl[\frac12,\frac35\Bigr].
\]
Now measure $G_1$ once more, and let $\bar Y\sim{\rm Bern}(\frac12+\frac{a\theta}2)$ be its outcome law at $h$. Data processing to the indicator $\mathbf 1[J=1]$ and Pinsker's inequality give
\begin{align*}
 I(J;Y_{R+1}\mid h)
 &\ge a\,D\bigl({\rm Bern}(\tfrac{1+\theta}2)\big\|\bar Y\bigr)+(1-a)\,D\bigl({\rm Bern}(\tfrac12)\big\|\bar Y\bigr)\\
 &\ge2\Bigl[a\frac{(1-a)^2\theta^2}4+(1-a)\frac{a^2\theta^2}4\Bigr]\\
 &=\frac{a(1-a)\theta^2}2,
\end{align*}
which is at least $0.12\,\theta^2\ge\theta^2/9$.
\end{proof}

With a register, the conditional register states also need not commute. Store one copy of $\rho_1=(I+\theta X)/2$ or $\rho_2=(I+\theta Z)/2$ in a qubit register. Then
\[
 [\rho_1,\rho_2]=\frac{\theta^2}4[X,Z]=-\frac{i\theta^2}2Y\ne0,
\]
so the register states cannot be diagonalized together, and a classical posterior argument does not apply.

\subsection{No general law in the positive profile}
In classical statistics, Assouad's lemma handles adaptive posteriors by perturbing many coordinates at once. Positivity prevents this here. Suppose that
\[
 \rho_v=\frac{I+\alpha\sum_{j=1}^sv_jG_j}D\succeq0\qquad\text{for all }v\in\{\pm1\}^s,
\]
with orthogonal reflections $G_j$. Then $A_v=\sum_jv_jG_j$ has $\Tr(A_v^2)/D=s$, so $\|A_v\|_{\rm op}\ge\sqrt s$, and positivity at $\pm v$ forces $\alpha\le s^{-1/2}$. Decoding needs $\alpha>\epsilon$, so $s<\epsilon^{-2}$. In fact no general bound of the form $N\ge c\log M/(\epsilon^2\zeta(K))$ holds.

\begin{theorem}[Adaptive elimination]
\label{thm:screening}
Let $G_1,\ldots,G_M$ $(M\ge2)$ be pairwise anticommuting reflections and $0<\epsilon\le1/8$. There is a memoryless $(K=1)$ adaptive protocol that, for every state $\rho$, estimates all $\mu_j=\Tr(\rho G_j)$ to error $\epsilon$ with probability at least $2/3$ using $O_\epsilon(M)$ copies. Since $\zeta_{\rm unif}(1)=1/M$, a bound $N\ge c\log M/(\epsilon^2\zeta(K))$ would require $\Omega_\epsilon(M\log M)$ copies.
\end{theorem}

\begin{proof}
As in the proof of Proposition~\ref{prop:posterior}, $\sum_j\mu_j^2\le1$. So few coordinates can be large:
\begin{itemize}
\item at most $\epsilon^{-2}$ coordinates have $|\mu_j|>\epsilon$; call them \emph{large};
\item at most $16\epsilon^{-2}$ have $|\mu_j|>\epsilon/4$; call the rest \emph{small}.
\end{itemize}
Let $\eta=1/12$ and $L=\lceil\log_4M\rceil$. The protocol eliminates small coordinates in stages:
\begin{itemize}
\item in stage $s=1,\ldots,L$, measure each active $G_j$ on
\[
 r_s=\bigl\lceil8\epsilon^{-2}\log\bigl(2^{s+2}/(\eta\epsilon^2)\bigr)\bigr\rceil
\]
fresh copies, and deactivate it, with output $0$, if its empirical mean is at most $\epsilon/2$ in absolute value;
\item after stage $L$, measure each active $G_j$ on $r_f=\lceil2\epsilon^{-2}\log(4M/\eta)\rceil$ copies and output the empirical mean.
\end{itemize}

\emph{Correctness.} A deactivated coordinate with $|\mu_j|\le\epsilon$ is correct. By Hoeffding's inequality, a large coordinate is deactivated in stage $s$ with probability at most
\[
 2e^{-r_s\epsilon^2/8}\le\frac{\eta\epsilon^2}{2^{s+1}}.
\]
Summing over at most $\epsilon^{-2}$ large coordinates and all stages gives at most $\eta/2$. A final estimate errs by more than $\epsilon$ with probability at most $2e^{-r_f\epsilon^2/2}\le\eta/(2M)$, and there are at most $M$ of them.

\emph{Cost.} A small coordinate survives a stage with probability at most $2e^{-r_s\epsilon^2/32}\le\frac14$, because
\[
 r_s\ge8\epsilon^{-2}\log\bigl(8/(\eta\epsilon^2)\bigr)\ge32\epsilon^{-2}\log8\qquad\text{for }\epsilon\le1/8.
\]
Stages use fresh copies, so a small coordinate is active in stage $s$ with probability at most $4^{-(s-1)}$. The expected number of copies is therefore at most
\[
 \bar N=\sum_{s=1}^L\bigl(M4^{-(s-1)}+16\epsilon^{-2}\bigr)r_s+\bigl(1+16\epsilon^{-2}\bigr)r_f,
\]
uniformly in $\rho$. Since $r_s=O(\epsilon^{-2}(s+\log(1/\epsilon)))$ and $L=O(\log M)$, we get $\bar N=O_\epsilon(M)$. Stopping the protocol after $4\bar N$ copies adds failure probability at most $1/4$ by Markov's inequality, for a total of at most $1/12+1/4=1/3$.
\end{proof}

\end{document}